\documentclass[pdftex,twocolumn,epjc3]{svjour3}

\RequirePackage[T1]{fontenc}
\usepackage{lineno}

\smartqed
\usepackage{amssymb}
\usepackage{amsmath}
\usepackage{booktabs}
\usepackage{graphicx}
\usepackage{caption}
\usepackage{subcaption}
\usepackage{tabularx}
\usepackage{multirow}
\RequirePackage{mathptmx}
\RequirePackage[numbers,sort&compress]{natbib}
\RequirePackage[colorlinks,citecolor=blue,urlcolor=blue,linkcolor=blue]{hyperref}

\journalname{Eur. Phys. J. C}
\usepackage{xcolor}

\newcommand{\appendixtocnumber}{\renewcommand*{\numberline}[1]{##1\enspace}}

\begin{document}

\title{Neural-Network Parametrisations of the $\texorpdfstring{e^{+}e^{-} \to {\rm Hadrons}}{e+e- -> Hadrons}$ Cross-Sections for Data-Driven Evaluations of the Hadronic Vacuum Polarization}

\author{Andr\'{e}s Pinto\thanksref{e1,addr1}
        \and
        Bogdan Malaescu\thanksref{e2,addr1}
}

\thankstext{e1}{e-mail: andres.eloy.pinto.pinoargote@cern.ch}
\thankstext{e2}{e-mail: malaescu@in2p3.fr}

\institute{LPNHE, Sorbonne Universit\'{e}, Universit\'{e} Paris Cit\'{e}, CNRS/IN2P3, Paris, France, 75252\label{addr1}}

% \date{Received: date / Accepted: date}
\date{}

\maketitle

\begin{abstract}
Precise knowledge of the $e^+e^- \to {\rm Hadrons}$ cross-sections, and especially the $\pi^+\pi^-$ channel that dominates in the low-energy region, is required for data-driven evaluations of the Hadronic-Vacuum-Polarization (HVP) contribution to the muon anomalous magnetic moment. 
We present a Neural Network parametrisation for hadronic cross-sections (NNxsec), a flexible data-driven description of scan and binned measurements that retains their published covariance information, and apply it to the $\pi^+\pi^-$ channel.
A three-level closure programme validates the method: repeated pseudo-experiments give a $(-0.03\pm0.02)\%$ mean integral bias with a $0.21\%$ standard deviation, and the NN-replica uncertainties are statistically calibrated. 
The NN is trained on each data set independently, as well as in a global fit to all measurements. 
As an example, in the energy range between $0.3$ and $1.8\,\mathrm{GeV}$, rescaling the uncertainties to account for local tensions among data sets, the leading-order contribution $a_\mu^{\pi\pi,\mathrm{LO}}$ is determined with an uncertainty of $1.53\times10^{-10}$ by the global fit and of $2.67\times10^{-10}$ by a combination of the single-experiment fits, performed locally in energy.
The two results differ by $(1.40\pm2.51)\times10^{-10}$, where the uncertainty of the difference accounts for their correlations.
Removing the CMD-3 or the KLOE data shifts the result by $-11.5$ and $+4.6\times10^{-10}$ for the global fit, and by $-5.6$ and $+3.2\times10^{-10}$ for the combination of the single-experiment fits, respectively.
\end{abstract}

\tableofcontents

\section{Introduction}
\label{sec:introduction}

The anomalous magnetic moment of the muon, $a_\mu=(g_\mu-2)/2$, is one of the most sensitive precision probes of the Standard Model. 
Its interpretation requires a precise control of HVP contributions, which can be evaluated through a data-driven dispersion relation or through lattice QCD approaches. 
In the low-energy region, the dominant exclusive channel contributing to the leading-order HVP is $e^+e^-\to\pi^+\pi^-(\gamma)$, making the accurate determination of this cross-section a central ingredient for the dispersive evaluations of $a_\mu^{\rm LO,HVP}$ and of the running electromagnetic coupling~(see Refs.~\cite{Davier:2010fmf,Davier:2010rnx,Davier:2010nc,Davier:2017zfy,Davier:2019can,Davier:2023fpl,Hagiwara:2011af,Keshavarzi:2018mgv,Keshavarzi:2019abf,Colangelo:2018mtw,Hoferichter:2019gzf,Benayoun:2015gxa,Benayoun:2019zwh,Leplumey:2025kvv,Aoyama:2020ynm,Aliberti:2025beg,Dong:2026dup} and references therein).~\footnote{Comparisons of dispersive and lattice QCD calculations are presented in Refs.~\cite{Crivellin:2020zul,Keshavarzi:2020bfy,deRafael:2020uif,Malaescu:2020zuc,ExtendedTwistedMassCollaborationETMC:2022sta,Colangelo:2020lcg,Colangelo:2022vok,Boito:2022njs,Davier:2023cyp,Conigli:2025qvh} and references therein, while a combination of these two approaches is performed in Ref.~\cite{Boccaletti:2024guq}.}

The experimental information entering this determination originates from various measurements with diverse energy coverage, resolution and covariance structure. 
Measurements are provided as cross-sections with variable point-spacing or binning and, in some regions, exhibit visible tensions among data sets. 
A global description must therefore interpolate the measured spectra, propagate uncertainties with their correlations, and avoid introducing artificial structures in poorly constrained regions, while still retaining enough flexibility to describe rapidly varying structures present in the measurements, including the $\rho-\omega$ interference region and higher-mass features.

Existing approaches for combining such experimental spectra involve spline-based interpolations among data points~(or bins) of a given experiment~\cite{Davier:2010fmf,Davier:2010rnx,Davier:2010nc,Davier:2017zfy,Davier:2019can,Davier:2023fpl},~\footnote{The accuracy of this approach~(including the spline-based interpolation, the averaging and the integration) has been successfully checked through a closure test~\cite{Davier:2010rnx}, employing a Gounaris-Sakurai model~\cite{Gounaris:1968mw} that allows to faithfully describe the $\pi^+\pi^-$ data. Independent tests based on treed Gaussian processes have also confirmed the good quality of the R-ratio modeling in the spline-based approach~\cite{Fowlie:2023cta}.} or an interpolation among clusters of points~\cite{Hagiwara:2011af,Keshavarzi:2018mgv,Keshavarzi:2019abf}, or a mix of the two~\cite{Dong:2026dup}, and/or fits based on physics-motivate functional forms~\cite{Davier:2019can, Colangelo:2018mtw, Hoferichter:2019gzf, Benayoun:2015gxa, Benayoun:2019zwh, Leplumey:2025kvv,Dong:2026dup}.
The combinations are based either on a local $\chi^2$ minimisation performed separately in a series of fine bins~\cite{Davier:2010fmf,Davier:2010rnx,Davier:2010nc,Davier:2017zfy,Davier:2019can,Davier:2023fpl}, or on global $\chi^2$ definitions for the full mass range of interest.
The latter can either involve only the diagonal uncertainties in the $\chi^2$ definition, together with a full propagation of the uncertainties and their correlations through pseudo-experiments~\cite{Davier:2019can}, or they employ a $\chi^2$ computed globally including correlations across all the experimental data points and bins~\cite{Hagiwara:2011af,Keshavarzi:2018mgv,Keshavarzi:2019abf,Anastasi:2017eio, Colangelo:2018mtw, Hoferichter:2019gzf, Benayoun:2015gxa, Benayoun:2019zwh, Leplumey:2025kvv}.
Further discussions on comparisons among these combination methods and their sensitivity to the uncertainties on uncertainties and on correlations can be found in Refs.~\cite{Davier:2019can,Aoyama:2020ynm}.
More recently, tests with specific models of uncertainty de-correlations were reported in Refs.~\cite{Leplumey:2025kvv,Keshavarzi:2026xwi}.

Tensions between some measurements can occur because most experiments are dominated by systematic uncertainties, which are difficult to estimate.
In particular, a source of tension can originate from the fact that the emissions of extra photons in the events are not well described in some Monte Carlo simulations, while various physics analyses are either designed to be robust or have different degrees of sensitivity to the specific features of the event generators~\cite{BaBar:2023xiy,Davier:2023fpl,Belle-II:2024msd}.
Local inconsistencies among measurements are typically taken into account by rescaling the uncertainties of the bin-wise average in fine energy ranges, by the corresponding $\sqrt{\chi^2/{n_\text{dof}}}$, whenever this value is larger than unity~(see approach discussed in Refs.~\cite{Davier:2010fmf,Davier:2010rnx,Davier:2010nc,Davier:2017zfy,Davier:2019can,Davier:2023fpl}, a similar version of which has also been adopted in Refs.~\cite{Hagiwara:2011af,Keshavarzi:2018mgv,Keshavarzi:2019abf}).
The presence of coherent tensions among precise measurements, across a wide range of the spectrum, has motivated the inclusion of another dominant systematic uncertainty, since the studies reported in Ref.~\cite{Davier:2019can}.
It was derived by comparing the combination results~(and their integrals) obtained when removing either of these precise input measurements, BABAR or KLOE, from the combination.

In this work we use a Neural Network for parametrising the hadronic cross-sections~(NNxsec), exemplified for the description of the $e^+e^-\to\pi^+\pi^-$ cross-section.~\footnote{A methodology based on physics-informed neural networks (PINNs) has recently been applied to the pion form factor, yielding also estimates of the pion charge radius and resonance pole parameters~\cite{Goel:2026evy}.} 
The approach is inspired by the data-driven philosophy developed in Neural Network Parton Distribution Functions~(NNPDF) analyses~(see Refs.~\cite{NNPDF:2021uiq, NNPDF:2014otw} and references therein), in particular the use of flexible parametrizations trained on experimental data and on Monte Carlo replicas to propagate uncertainties.
Actually, the latter is coherent with the approach based on pseudo-experiments for the propagation of uncertainties and correlations through combination fits, employed in Refs.~\cite{Davier:2010fmf,Davier:2010rnx,Davier:2010nc,Davier:2017zfy,Davier:2019can,Davier:2023fpl} and applied here too.
In the current study the neural network~(NN) learns the energy dependence of hadronic cross-section directly from the measurements. 
Positivity, the experimentally reported observable~(point or bin average), and the available covariance information are retained, while no resonance line shape is imposed.

The model is trained through a standardized logarithmic cross-section target, so the predicted cross-section is positive by construction. 
Its input combines global energy coordinates with a smooth spline basis that locally increases the functional resolution in regions where the rapidly varying cross-section measurements require it. 
The basis is a coordinate system, not a fitted spline model: the cross-section shape is learned by a Multi Layer Perceptron~(MLP). 
The full experimental covariance matrix can be employed in the training. 
The uncertainties are propagated to the cross-section and to derived observables with NN replicas, each trained on a data replica drawn from the experimental covariance, employing the HVPTools framework~\cite{Davier:2010fmf,Davier:2010rnx,Davier:2010nc,Davier:2017zfy,Davier:2019can,Davier:2023fpl}.
The interpolation, uncertainty propagation, and combination described in this paper are obtained entirely with the NNxsec neural-network methodology, no local averaging weights or combination procedure from other evaluations being employed here.

The present work follows a data-driven approach, applied to the $e^+e^-\to\pi^+\pi^-$ cross-section used as an example.
It is directly generalisable to all the hadronic channels relevant for HVP applications. 
The developed methodology features quantitative checks for possible systematic biases and replica-based uncertainty propagation of the full covariance information. 
The aim is a flexible, reproducible, and systematically validated interpolation and combination method without a prescribed analytic line shape.~\footnote{This avoids the need to include constraint-related hyperparameters in the definition of the loss function in our approach, as well as the corresponding induced systematic uncertainties, which is one of the important differences w.r.t. the methodology of Ref.~\cite{Goel:2026evy}.}

The paper is organized as follows. Section~\ref{sec:input_data} summarizes the experimental input data and covariance information used for training. Section~\ref{sec:architecture} describes the NNxsec parametrization, input features, architecture, and loss function. Section~\ref{sec:closure_test} presents closure tests used to validate the training and uncertainty propagation. Section~\ref{sec:fits_per_experiment} discusses fits to individual experimental spectra. Section~\ref{sec:global_fit} presents the global fit and the compatibility of the data sets with it. Section~\ref{sec:blue} describes the combination of the single-experiment fits, performed locally in narrow energy ranges, with the Best Linear Unbiased Estimator~(BLUE)~\cite{Valassi:2003mu, Pinto:2023yob}, and the treatment of tensions among measurements. Section~\ref{sec:results} compares the resulting values of $a_\mu^{\pi\pi,\mathrm{LO}}$, their dependence on the CMD-3 and KLOE data, and their statistical and systematic uncertainty components. Conclusions and perspectives are given in Section~\ref{sec:conclusion}.

\section{Input data}
\label{sec:input_data}

The input to the present study consists of publicly available measurements of the bare $e^+e^-\to\pi^+\pi^-$ cross-section, taken with their published uncertainties and correlations. 
However, the approach is not restricted to the $\pi^+\pi^-$ channel: the same procedure can be applied to the other hadronic channels entering the dispersive evaluations, such as $e^+e^-\to K^+K^-$, $\pi^+\pi^-\pi^0$ and $\pi^0\gamma$, or yet higher multiplicity cross-section measurements.

The data sets used in this study are BABAR 2009~\cite{BaBar:2009wpw,BaBar:2012bdw}, the combined KLOE measurements and their published covariance~\cite{Anastasi:2017eio,KLOE:2008fmq,KLOE:2010qei,KLOE:2012anl}, BESIII~\cite{BESIII:2015equ}, CLEO~\cite{Xiao:2017dqv}, CMD-2 \cite{CMD-2:2003gqi,CMD-2:2006gxt,Aulchenko:2006dxz,CMD-2:2005mvb}, CMD-3~\cite{CMD-3:2023alj}, and SND \cite{Achasov:2006vp,SND:2020nwa}, together with the older scan measurements from CMD~\cite{Barkov:1985ac}, OLYA~\cite{Barkov:1985ac,Vasserman:1979hw}, DM1~\cite{Quenzer:1978qt}, DM2~\cite{DM2:1988xqd}, and TOF~\cite{Vasserman:1981xq}.~\footnote{The available data comprise 1065 inputs: 517 energy bins from the ISR measurements and 548 energy points from the scan measurements. The binned measurements provide 337 entries from BABAR, 85 from KLOE, 60 from BESIII, and 35 from CLEO. 
The energy-scan measurements, represented as points of zero width, provide 118 points from CMD-2, 209 from CMD-3, 45 from SND (2006), 36 from SND (2020), 24 from CMD, 79 from OLYA, 16 from DM1, 17 from DM2, and 4 from TOF.} 
The numerical values of the cross-sections from a recent BABAR measurement~\cite{BaBar:2026jzp,BaBar:2026pic} are not yet publicly available and hence they are not employed in the current study.

Each input measurement for the NN is represented by an energy interval~$(E_i^{\rm min},E_i^{\rm max})$, a nominal cross-section value, an uncertainty, and an experiment label. 
For scan measurements $E_i^{\rm min}=E_i^{\rm max}$, while for binned measurements the finite bin width is retained and used explicitly in the model prediction, as described in Section~\ref{sec:architecture_bins}. 
The fitted observable is the cross-section in units of nb. 
The associated statistical and systematic uncertainty information is used to construct covariance matrices and data replicas. 
These objects are therefore part of the training input, and hence a key ingredient for the posteriori uncertainty assignment too.

A distinction is made throughout the analysis between individual-spectrum fits and the global fit. 
In the former case, only the selected experiment or experimental group is employed. 
In the global case, all the samples listed above are fitted simultaneously by a single function of energy, with no experiment identifier supplied to the NN.
The less precise measurements carry smaller weight in regions covered by multiple experiments, but can provide useful coverage in parts of the spectrum where other datasets are sparse.

The full covariance information is used in the final training stage of the global fit, while the uncertainties are propagated with replicas: data replicas are spectra drawn from the covariance of the measurements and one NN replica is trained on each of them. 
Possible treatments of residual inter-experiment tensions in the global result are discussed separately in Section~\ref{sec:tensions_treatment}.

\section{NN architecture}
\label{sec:architecture}

NNxsec is a fully connected neural-network parametrization of the measured cross-section. 
It does not impose a fixed analytic line shape, resonance amplitude, form-factor relation, or interpolating spline fit. 
The training uses only positivity, the experimental definition of each measurement (bin average or point value), the full covariance likelihood, and a weak local interpolation regularisation. 
No theoretical constraint for the cross-section enters the loss function.

\subsection{Positive neural-network parametrization}
\label{sec:architecture_target}

Let $E=\sqrt{s'}$ denote the centre-of-mass energy of the hadronic final state.
We standardize the logarithmic cross-section using $\mu_y$ and $s_y$, representing respectively the arithmetic mean and standard deviation of $\log \sigma$ over the nominal measurements entering the fit. 
The same values are used for all NN replicas. 
The standardized log cross-section used as the training target is then
\begin{equation}
 z_{\rm target}(E)=\frac{\log\sigma(E)-\mu_y}{s_y}.
 \label{eq:z_target}
\end{equation}
The MLP predicts this quantity through
\begin{align}
 z_{\rm NN}(E)&=f_\theta\bigl(X(E)\bigr),\nonumber\\
 \sigma_{\rm NN}(E)&=\exp\left[s_y \cdot z_{\rm NN}(E)+\mu_y\right].
 \label{eq:z_definition}
\end{align}
Here $X(E)$ is the energy-feature vector defined below, and $f_\theta$ is the scalar function represented by the MLP, with trainable weights and biases collectively denoted by $\theta$. Thus, $z_{\rm target}(E)$ is the dimensionless target, whereas $z_{\rm NN}(E)$ is its NN prediction; they coincide only for a perfect fit. The exponential maps the NN prediction back to the physical cross-section, enforces positivity, and balances the initial optimization across regions with very different cross-section magnitudes.

\subsection{Energy representation and MLP}
\label{sec:architecture_features}

The input combines four rescaled energy coordinates with a fixed set of local cubic-spline basis functions in physical energy,
\begin{equation}
 X(E)=\left(\widetilde E,\widetilde{\log E},\widetilde{E^2},
 \widetilde{1/E},B_1(E),\ldots,B_{N_B}(E)\right),
 \label{eq:full_features}
\end{equation}
where a tilde denotes an affine rescaling to the interval $[0,1]$ over the energy domain of the fit.~\footnote{For example, $\widetilde E=(E-E_{\min})/(E_{\max}-E_{\min})$, and the same construction is applied to $\log E$, $E^2$, and $1/E$ using their corresponding extrema.} 
The rescaling improves numerical conditioning; it does not change the physical energy variable or introduce an additional model assumption.

$N_B$ is the number of basis functions. 
We use the standard B-spline representation of a cubic spline: each $B_j(E)$ is a piecewise cubic function with local support, and the fixed breakpoints determine where it is nonzero. 
This is not a separate cubic-spline interpolation constructed through the measured $(x,y)$ values. 
The functions $B_j(E)$ are fixed input coordinates only; no spline coefficients are fitted.
The nonlinear MLP $f_\theta(X)$ learns the cross-section dependence. 
The reference feature map has enhanced resolution in the energy windows where rapid variations are expected a priori, namely in the $\rho-\omega$ interference region and for the structures present at higher masses; inside these windows the breakpoint spacing follows the local data spacing. 
This fixes only the regions where the network has more resolution, not the shape it must take: the feature map contains neither Breit–Wigner terms~(or other resonance models), nor fitted resonance parameters.

For a network with $L$ hidden layers, this is:
\begin{align}
 h_1&=\phi(W_1X+b_1), \\
 h_\ell&=\phi(W_\ell h_{\ell-1}+b_\ell),\qquad \ell=2,\ldots,L, \\
 f_\theta(X)&=W_{L+1}h_L+b_{L+1}.
 \label{eq:mlp_definition}
\end{align}
Here $h_\ell$ is the vector of neuron activations in hidden layer $\ell$, with $h_0=X$, while $W_\ell$ and $b_\ell$ are its trainable weight matrix and bias vector; $\phi$ denotes the rectified linear unit (ReLU) activation. Here $L=4$, with widths $(128,128,64,32)$.

With 42 input features, the network has about $3.2\times10^4$ parameters, much more than the number of measurements in any fit, from 36 points for SND20 to 1039 for the global fit. 
The fits are therefore in the over-parametrized regime, beyond the interpolation threshold at which the network can reproduce the measurements exactly, where larger networks do not necessarily generalise worse~\cite{Nakkiran:2019hsc, muennighoff2025scalingdataconstrainedlanguagemodels}. 
The interpolation between the measurements is controlled by the validation-based stopping, the local interpolation regularisation and the multistart selection.
The closure tests of Section~\ref{sec:closure_test} show that this approach does not bias the result and that the NN-replica uncertainties are calibrated.

\subsection{Bin averages and data loss}
\label{sec:architecture_bins}

For every experimental measurement $i$, $m_i(\theta)$ denotes the NN prediction for the physical observable reported by that measurement. It is therefore in the same cross-section units as the measured value $y_i$, rather than in logarithmic or standardized coordinates. For a finite energy bin $i=[E_i^{\min},E_i^{\max}]$, it is the bin average
\begin{equation}
 m_i(\theta)=\frac{1}{E_i^{\max}-E_i^{\min}} \int_{E_i^{\min}}^{E_i^{\max}}\sigma_{\rm NN}(E)\,dE.\label{eq:bin_average}
\end{equation}
For a zero-width scan measurement, the same definition reduces to $m_i(\theta)=\sigma_{\rm NN}(E_i)$. 
We evaluate finite-bin integrals with five-node Gauss--Legendre quadrature (GL5), which gives a more stable representation of bin averages in rapidly varying regions than an equal-width midpoint rule. 
In addition to the post-processing inference, the bin averaging is part of the likelihood evaluation itself.

With measured vector $y=(y_1,\ldots,y_n)^T$, total covariance matrix $C$, and model vector $m(\theta)=(m_1(\theta),\ldots,m_n(\theta))^T$, the final contribution of the data to the loss function is
\begin{equation}
 \chi^2_{\rm cov}(\theta)=[y - m(\theta)]^TC^{-1}[y - m(\theta)],
 \label{eq:chi2_cov}
\end{equation}
where $T$ denotes transpose. 
Optimisation proceeds in three Adam stages: a log-space mean-squared-error (MSE) warm-up, a physical-space diagonal-$\chi^2$ stage, and a full-covariance $\chi^2$ stage, which is completed by a deterministic full-batch L-BFGS\footnote{L-BFGS, for limited-memory Broyden--Fletcher--Goldfarb--Shanno, is a numerical optimisation algorithm that uses recent gradient changes to select parameter updates.} refinement of the same full-covariance objective. 
The L-BFGS step improves convergence only; it does not modify the likelihood or add a further modelling constraint. 
The diagonal-$\chi^2$ stage already weights every measurement by its total uncertainty and gives a well-converged description of the data; the full-covariance stage refines this solution by accounting for the correlations between the measurements, including those between experiments in a global fit. 
The training can therefore be concluded after either stage: the single-experiment fits of Section~\ref{sec:fits_per_experiment} use the diagonal stage, while for the global fit of Section~\ref{sec:global_fit} it is interesting to compare the results of the diagonal stage with the full-covariance one.

Training is monitored on a held-out validation set of complete data replicas that are never fitted~\footnote{This procedure allows to avoid a risk of biases in regions of the spectrum featuring fast variations, as observed in early tests involving subsets of data points in the training and validation steps.}: each Adam stage ends when the validation loss stops improving, or after a fixed maximum number of epochs. 
A fixed set of $25$ data replicas, generated from the experimental covariance, forms a validation set common to all NN replicas and is never used in the training. 
Each NN replica is then trained on its own data replica, generated independently of the validation set: 100 NN replicas are trained in the closure tests and 1000 for the real data~(see Section~\ref{sec:fits_per_experiment}).

One positive global scale factor is profiled analytically in physical $\chi^2$ space,
\begin{equation}
 A_\star=\frac{m^TC^{-1}y}{m^TC^{-1}m},
 \label{eq:profiled_normalization}
\end{equation}
where $m$ denotes $m(\theta)$ at the current optimisation step and the loss uses $A_\star m$. 
After training, the corresponding $\log A_\star$ is absorbed into the output bias, so the reported result remains a single NN function while a coherent normalization shift is factorized with respect to the fitted shape of the distribution.

To mitigate the d'Agostini bias~\cite{DAgostini:1993arp} a reweighting of the systematic covariance matrix can be applied as:
\begin{equation}
    C^{\rm total}_{ij}=C^{\rm stat}_{ij}+C^{\rm syst}_{ij}\, r_i\,  r_j,\qquad r_i=\frac{\hat A\,\hat m_i}{y_i},
\end{equation}
where $\hat A\,\hat m_i$ is the average of the NN predictions of a preliminary nominal fit, obtained before the full-covariance stage. The ratios are computed once, held fixed during the covariance stage, and shared by all NN replicas, such that the covariance does not depend on the parameters being optimised. 

\subsection{Local interpolation regularisation}
\label{sec:architecture_shape}

The data loss constrains the measured observables, but does not uniquely determine a continuous curve across a wide bin or a sparsely sampled interval. 
The network has a-priori sufficient freedom to create unsupported excursions in such regions. 
We therefore introduce a weak local interpolation regularisation to suppress fluctuations that are not warranted by the local experimental resolution, while leaving densely sampled regions free to reconstruct their observed structure. 
The chord and reversal terms~(see below) are self-referential, i.e.\ they compare the NN only with its own values between neighbouring measurements, without imposing any resonance model, form-factor relation, or external target. 
For consecutive measurements at energies $E_i$ and $E_{i+1}$ within the same spectrum, we sample the NN at 20 equally spaced energies $E_{ik}$, with $k=0,\ldots,19$, $E_{i0}=E_i$, and $E_{i,19}=E_{i+1}$. 
Writing $\ell_{ik}=\log\sigma_{\rm NN}(E_{ik})$, the chord joining the NN's own endpoints is
\begin{equation}
 c_i(E)=\ell_{i0}+\frac{E-E_i}{E_{i+1}-E_i}(\ell_{i,19}-\ell_{i0}).
 \label{eq:self_chord}
\end{equation}
A Huber penalty (quadratic for small deviations and linear for large ones) controls interior deviations from this chord. The excess variation and endpoint distance are
\begin{equation}
 V_i=\sum_{k=0}^{18}|\ell_{i,k+1}-\ell_{ik}|,\qquad
 D_i=|\ell_{i,19}-\ell_{i0}|,
 \label{eq:reversal}
\end{equation}
and the penalty acts on $V_i-D_i$. Its scale is normalized by neighbouring relative experimental uncertainties, so variations below local precision are weakly penalized whereas unsupported reversals in well-measured intervals are disfavoured. The regularisation strength is chosen to be weak relative to the data term and is applied consistently throughout the fit. No global-curvature, derivative-sign constraint is imposed.

A third term guards against isolated excursions between neighbouring measurements. Within each interval the NN is compared with the envelope of the two measured endpoint values in log space, where the margin grows with the relative uncertainties of the endpoints. Only departures outside this envelope are penalised, with a Huber loss, so any monotonic or moderately curved interpolation between the points is unaffected.

\subsection{Multistart selection and NN replicas}
\label{sec:architecture_multistart}

The nominal prediction is one NN trained on the nominal data spectrum. 
The training of the nominal NN is repeated from five independent random initializations. 
Because iterative NN training from different starting points can settle at different parameter solutions, this procedure reduces dependence on any one initial set of weights.
Candidates are selected primarily by their full data agreement, with a point-level compatibility criterion excluding solutions that have an acceptable global covariance score but a localized lack of agreement. 
One selected NN is then retained as the nominal result.

The uncertainty band is obtained from NN replicas trained on independent data replicas generated from the experimental covariance model. Each NN replica follows the same multistart selection procedure as the nominal NN. The root-mean-square (RMS) displacement of the fitted functions and derived observables defines the propagated uncertainty.

\subsection{Loss function and global fit}
\label{sec:architecture_global}

For every fit, whether it uses one experimental spectrum or all available data sets, the NN parameters $\theta$ are obtained by minimizing the same loss
function,
\begin{equation}
 \begin{aligned}
 \mathcal{L}(\theta)
 &= [y - A_\star(\theta) m(\theta)]^T C^{-1}[y - A_\star(\theta) m(\theta)] \\
 &\quad + \mathcal{R}_{\rm shape},
 \end{aligned}
 \label{eq:fit_loss}
\end{equation} 
where $y$, $m(\theta)$ and $C$ are defined as in Eq.~\eqref{eq:chi2_cov}, adapted to the measurements included in that fit. 
The scale factor $A_\star$ is profiled at each optimization step as in Eq.~\eqref{eq:profiled_normalization}. 
The first term is the full-covariance data loss: the bin averages of the NN are constrained by the corresponding measurements within their uncertainties,~\footnote{In contrast with spline-based interpolations of binned data, in which the interpolating function is shifted bin-by-bin so that its integral over each bin reproduces the measured value exactly~\cite{Davier:2010rnx}, no such adjustment is applied here. Employing the average of the NN in the comparison with the measurement in each bin allows to reproduce on average the corresponding bin-wise integral, while preserving the continuity of the functional parametrisation.} together with all the other measurements of the fit. 
In the full-covariance stage, all supplied correlations among the measurements in a fit are retained in the covariance term; in the diagonal stage, $C$ is replaced by its diagonal.
The term $\mathcal{R}_{\rm shape}$ is the weak local interpolation regularisation described in Section~\ref{sec:architecture_shape}. 
Thus, the shape term is part of the training loss, but it is not an additional data set or a theoretical cross-section constraint. 

A global fit is the particular case in which all experimental measurements are concatenated into one vector, $y=(y_{\rm BABAR},y_{\rm CMD3},\ldots)^T$, with the corresponding averages of the NN predictions $m(\theta)$. 
The covariance is built from the data replicas of the input compilation and therefore includes the correlations between experiments that the compilation provides. 
These cross-experiment blocks are retained in $C$; in addition, all data sets are coupled because they constrain the same NN parameters $\theta$. There is no sequential fit of one experiment after another: every optimization step is determined by all measurements together.

The local interpolation regularisation has a relatively narrow role: it asks whether the NN introduces an unsupported oscillation between neighbouring measurements of the same spectrum. 
It therefore constructs chords between e.g. neighbouring BABAR bins and, separately, between neighbouring CMD-3 points. 
It never joins the final BABAR bin to the first CMD-3 point merely because the spectra are adjacent in the stored concatenated vector. 
Those points are not consecutive measurements of one physical spectrum: their energies can be far apart or overlap differently, and their measurement definitions can differ. 
A cross-spectrum chord would impose an arbitrary constraint that depends on file ordering. 
The fits of BABAR and CMD-3 are already statistically coupled through their common NN prediction employed in the global covariance loss in Eq.~\eqref{eq:fit_loss}. 
The local regularisation only controls interpolation within the measured intervals of each spectrum.

\begin{figure*}[htbp]
 \centering
 \includegraphics[width=0.96\textwidth]{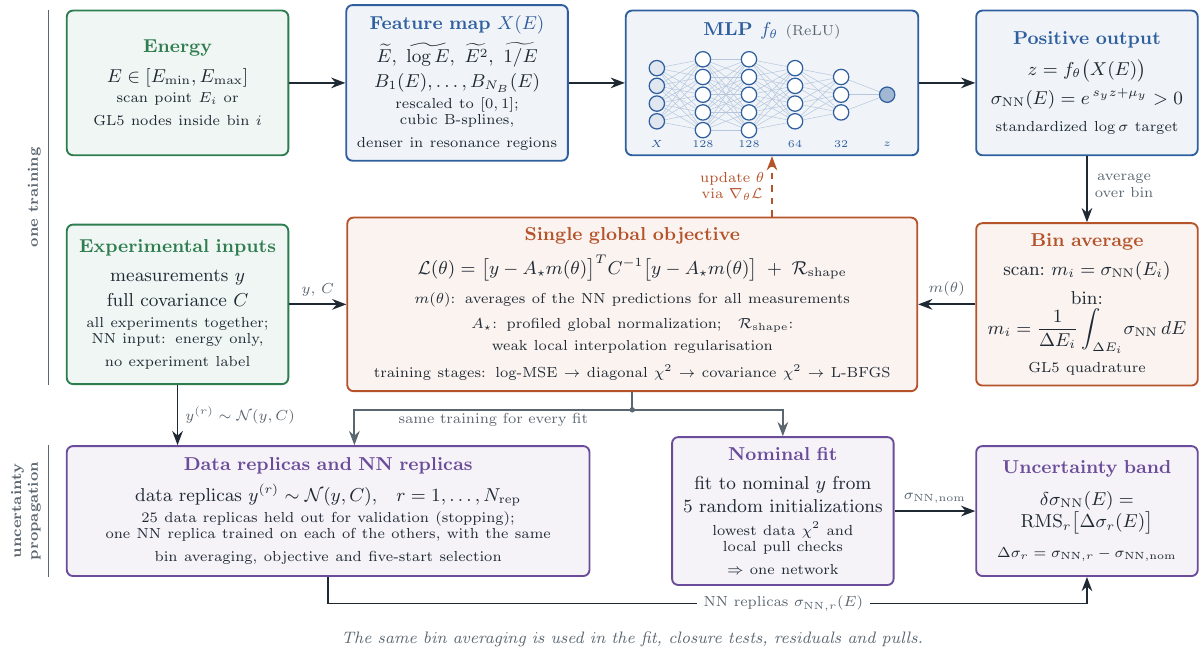}
 \caption{Schematic of NNxsec. Experimental scan points or finite energy bins  are compared with the corresponding point or GL5 bin-averaged prediction of a positive MLP. The energy feature map contains rescaled global coordinates and  local cubic B-spline coordinates. The nominal NN and the NN replicas use the same architecture and bin averaging; their RMS displacement about the  selected nominal network defines the propagated uncertainty band.}
 \label{fig:nnxsec_architecture}
\end{figure*}

Figure~\ref{fig:nnxsec_architecture} summarizes the full chain: from the energy intervals, through the feature map and the network, to the positive cross-section, its comparison with the data through the bin average, and the propagation of uncertainties with NN replicas.

\section{Closure test}
\label{sec:closure_test}

The closure programme follows the methodology employed to test the spline-based interpolation, averaging and integration in Ref.~\cite{Davier:2010rnx}, and the replica-validation philosophy used in data-driven neural-network determinations~\cite{NNPDF:2014otw}. 
A fixed Gounaris--Sakurai vector-dominance-model (GS--VDM)~\cite{Gounaris:1968mw} cross-section is used only as a known ``truth'' for validation. 
Pseudo-data retain the energy intervals and covariance matrices of the experimental inputs, while the nominal cross-section values are replaced by the bin-wise average of the GS--VDM. 
Three levels of tests are performed for the central reconstruction, its repeated-experiment behaviour, and the calibration of its uncertainty.
Tests at each level are performed for the NN obtained after the diagonal-$\chi^2$ stage (Section~\ref{sec:architecture_bins}), as used for the single-experiment fits of Section~\ref{sec:fits_per_experiment}, and after the full-covariance stage, as implemented for the global fit.

For every measured observable $i$, the truth is evaluated as in the fit,
\begin{equation}
 \sigma^{\rm op}_i =
 \begin{cases}
  \displaystyle \frac{1}{E_i^{\rm max}-E_i^{\rm min}}\int_{E_i^{\rm min}}^{E_i^{\rm max}}
  \sigma_{\rm truth}(E)\,dE, & \text{finite bin},\\[6pt]
  \sigma_{\rm truth}(E_i), & \text{energy scan}.
 \end{cases}
 \label{eq:closure_operator}
\end{equation}
Here $\sigma_{\rm truth}(E)$ denotes the fixed GS--VDM truth cross-section. 
We use the pull
\begin{equation}
 p_i = \frac{\sigma^{\rm op}_{{\rm NN},i}-\sigma^{\rm op}_{{\rm truth},i}}{\delta\sigma^{\rm op}_i}
 \label{eq:closure_pull}
\end{equation}
as the local diagnostic. 
Here $\sigma^{\rm op}_{{\rm NN},i}$ and $\sigma^{\rm op}_{{\rm truth},i}$ are respectively the averages of the fitted NN and of the true cross-section, while $\delta\sigma^{\rm op}_i$ is the one-standard-deviation uncertainty of the pseudo-measurement, obtained from the diagonal of its covariance matrix. The full covariance matrix, including correlations, is used to generate the data replicas, in the full-covariance training stage and in all $\chi^2$ calculations employed to evaluate the fit quality.

\subsection{Level 0: central-data closure and propagated uncertainty}
\label{sec:closure_level0}

At Level~0, unfluctuated pseudo-data are the exact GS--VDM predictions of Eq.~\eqref{eq:closure_operator}. 
The complete nominal procedure, including the multistart selection described in Section~\ref{sec:architecture_multistart}, is then applied without any access to the truth-level information. 
The primary requirements are an agreement at the level of the fitted observables and an unbiased dispersive integral $a_\mu^{\pi\pi,\mathrm{LO}}$. 
For the global fit, whose data cover the full interval, the NN and the truth are compared on a uniform grid. For a single-experiment fit, the comparison is carried out over its fitted observables.

\begin{figure*}[htbp]
 \centering
 \subfloat[Full range, $0.30-3.00$~GeV.]{\includegraphics[width=0.39\textwidth]{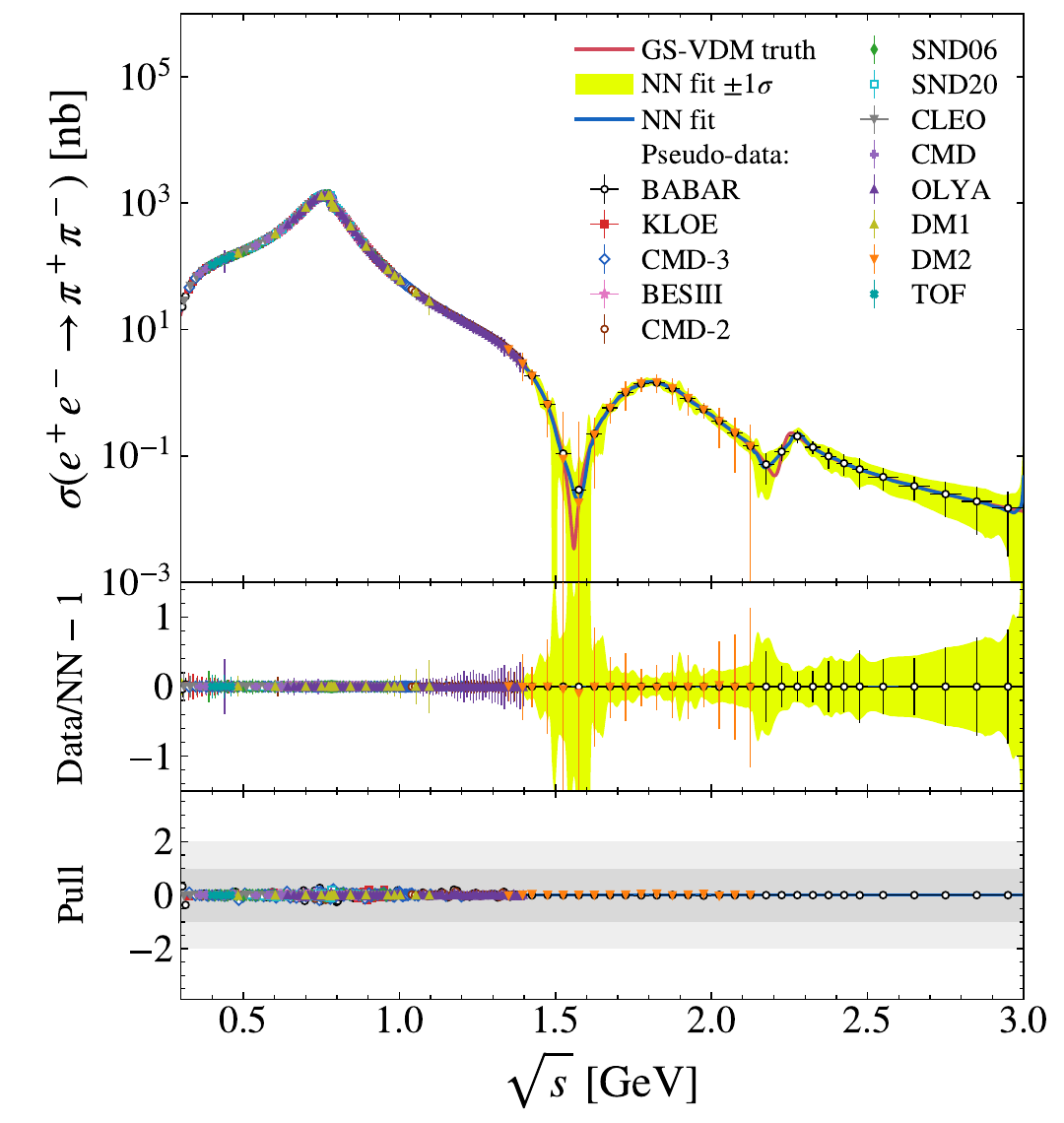}} \\
 \subfloat[Low-mass region, $0.30-0.70$~GeV.]{\includegraphics[width=0.37\textwidth]{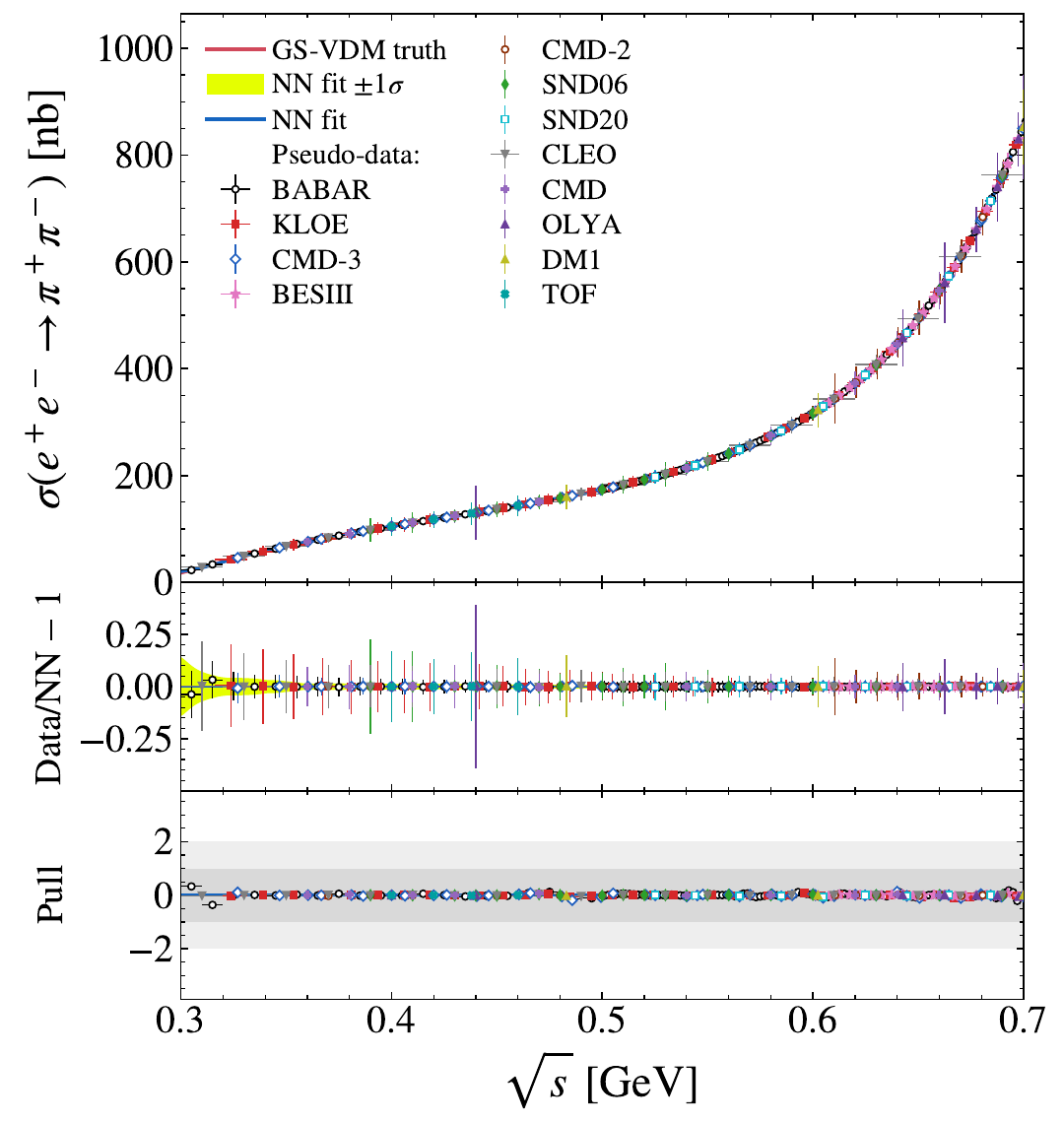}}
 \subfloat[$\rho-\omega$ interference region, $0.70-0.82$~GeV.]{\includegraphics[width=0.37\textwidth]{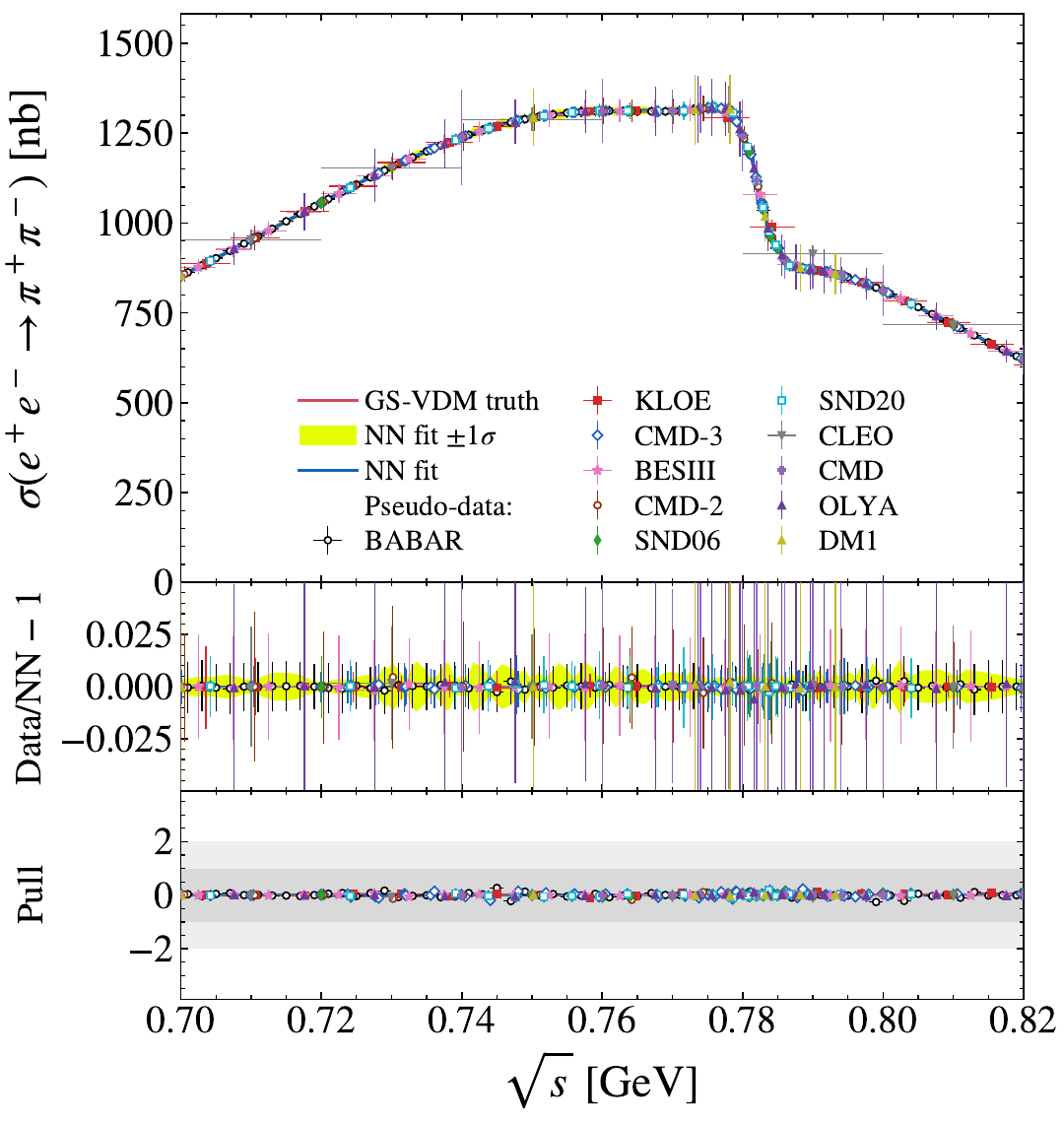}}\\
 \subfloat[Above the $\rho$ peak, $0.82-1.00$~GeV.]{\includegraphics[width=0.37\textwidth]{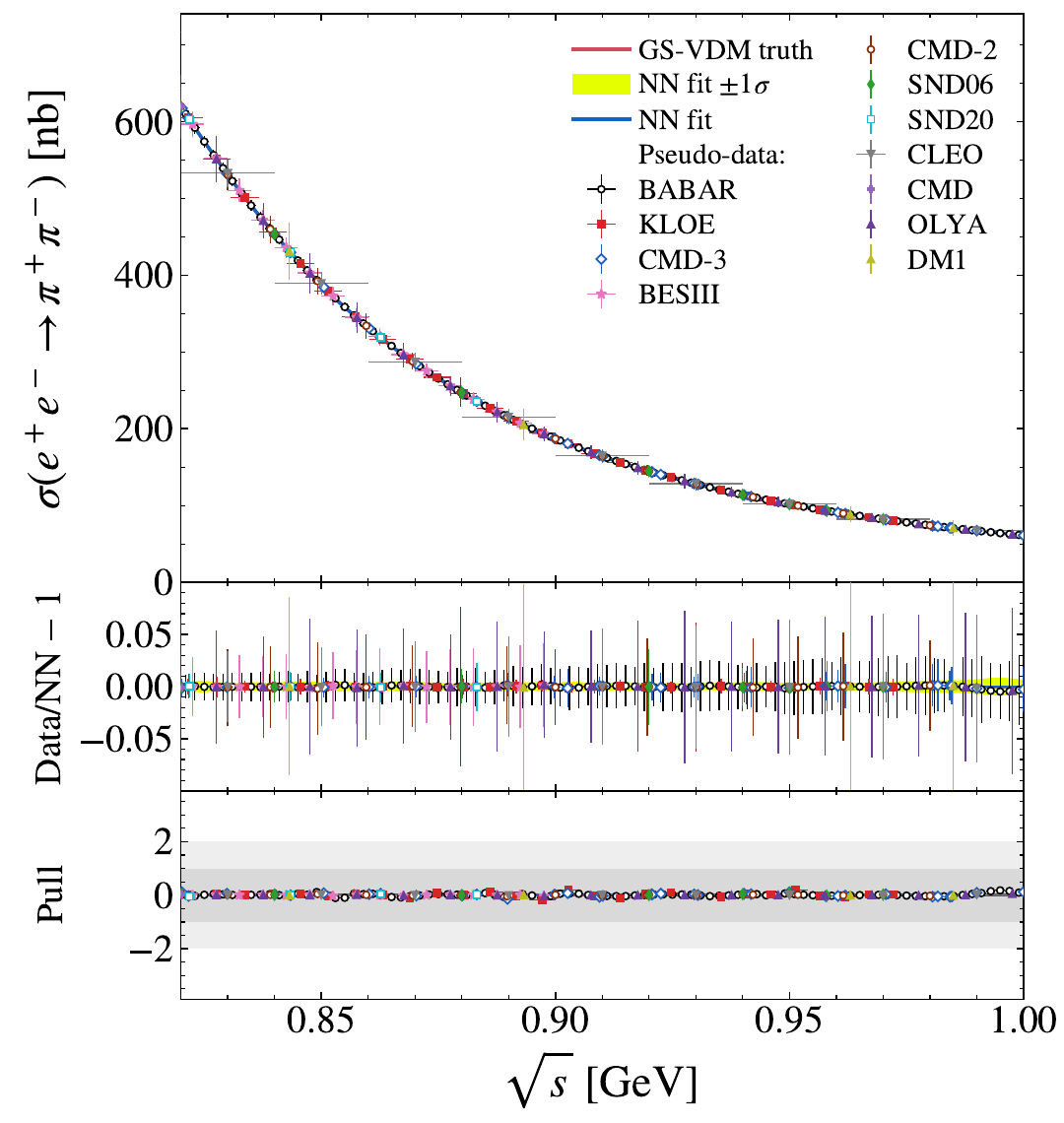}}
 \subfloat[High-mass region, $1.00-3.00$~GeV.]{\includegraphics[width=0.37\textwidth]{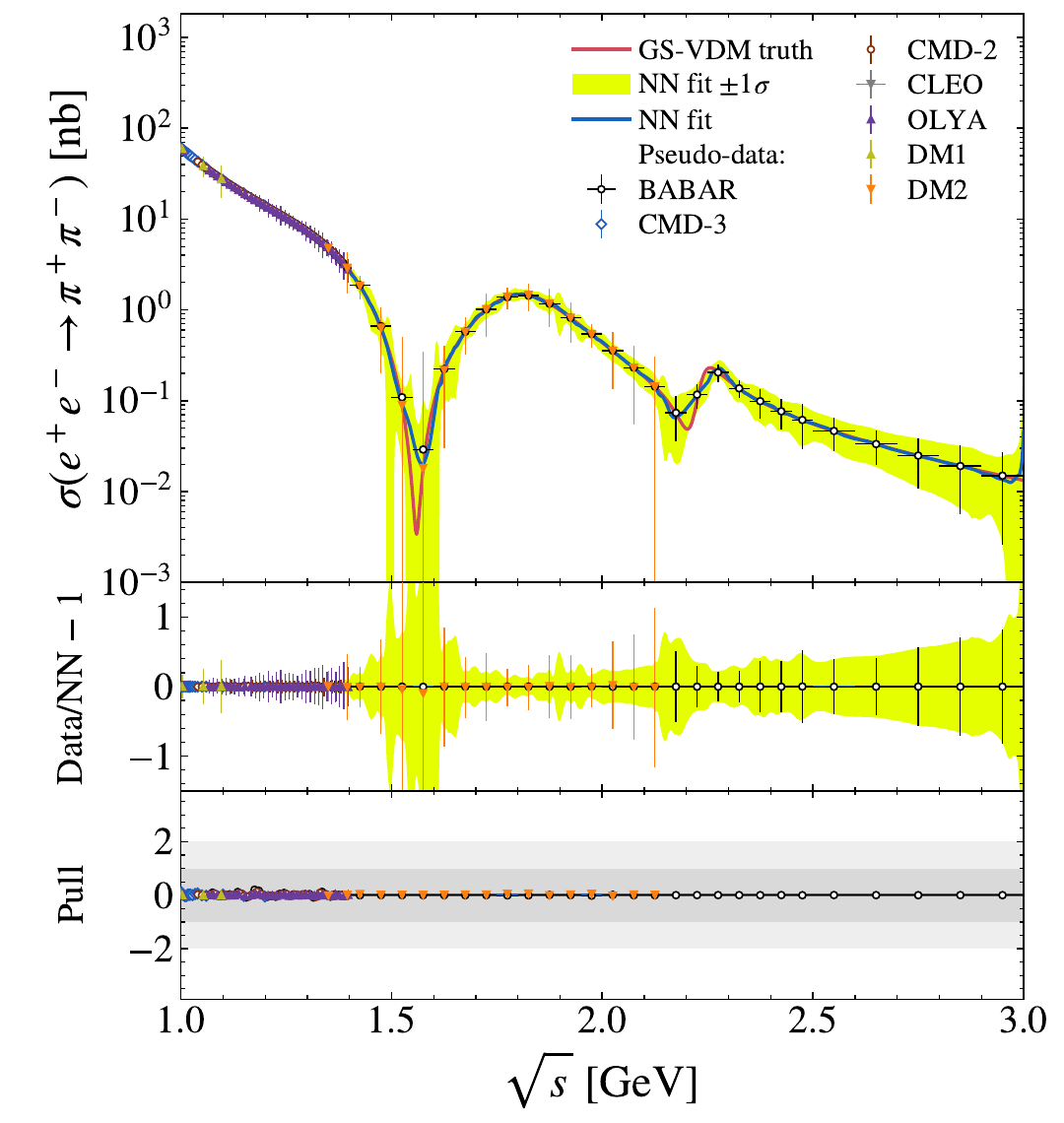}}
 \caption{Level-0 closure for the global NN fit over the full energy range. Upper panel: GS--VDM truth (red), nominal NN prediction (blue) and pseudo-data, given by the GS--VDM truth averaged over every bin, or evaluated at every point, of all experiments, with one marker type per experiment as in the data figures. The yellow region is the one-standard-deviation NN-replica band of the NN prediction, defined in Eq.~\eqref{eq:level0_toy_band}. Middle panel: pseudo-data-to-NN residual with the relative NN band. Lower panel: pull of Eq.~\eqref{eq:closure_pull}; the grey bands mark one and two standard deviations. Binned pseudo-data are compared with the bin-averaged NN, scan pseudo-data with the NN at the measured energy.}
 \label{fig:level0_global}
\end{figure*}

Figure~\ref{fig:level0_global} shows the global fit over the full range and in the low-mass, $\rho-\omega$ resonance, above-$\rho$ and high-mass regions. The points are the pseudo-data, shown separately for each experiment whose energy points, bins and covariance they reproduce. The shaded envelope is the one-standard-deviation NN-replica band about the nominal NN prediction,
\begin{equation}
 \delta\sigma_{\rm NN}^{\rm op}(E)=
 \sqrt{\frac{1}{N_{\rm rep} - 1}\sum_r
 \left[\sigma_{{\rm NN},r}^{\rm op}(E)-
 \sigma_{{\rm NN},\rm nom}^{\rm op}(E)\right]^2}.
 \label{eq:level0_toy_band}
\end{equation}
where $r=1,\ldots,N_{\rm rep}$ labels the NN replicas, each trained on one data replica drawn from the covariance, and $\sigma_{{\rm NN},\rm nom}^{\rm op}$ is the selected nominal NN prediction. The middle panel displays the pseudo-data-to-NN residual with the relative band, and the lower panel the pull of Eq.~\eqref{eq:closure_pull}.

\begin{figure*}[t]
 \centering
  \subfloat[]{\includegraphics[width=0.48\textwidth]{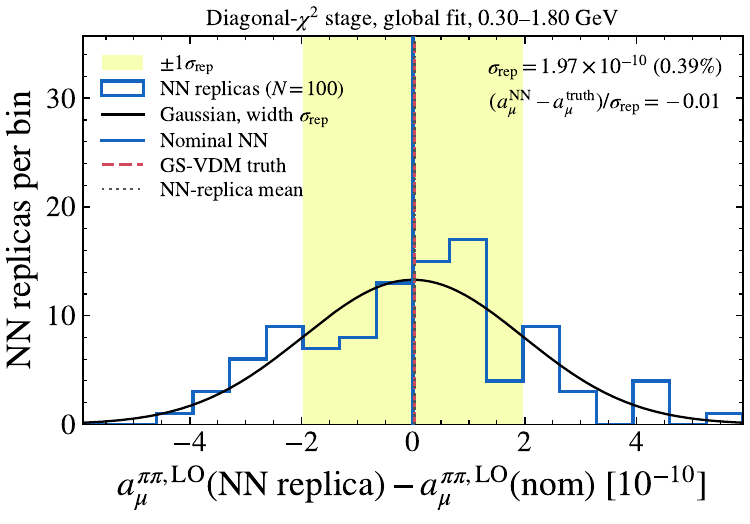}}\hfill
 \subfloat[]{\includegraphics[width=0.48\textwidth]{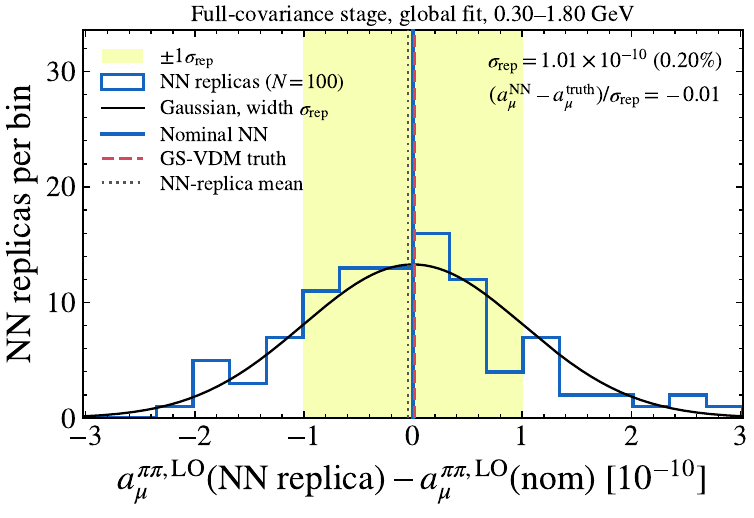}}\\
 \subfloat[]{\includegraphics[width=0.48\textwidth]{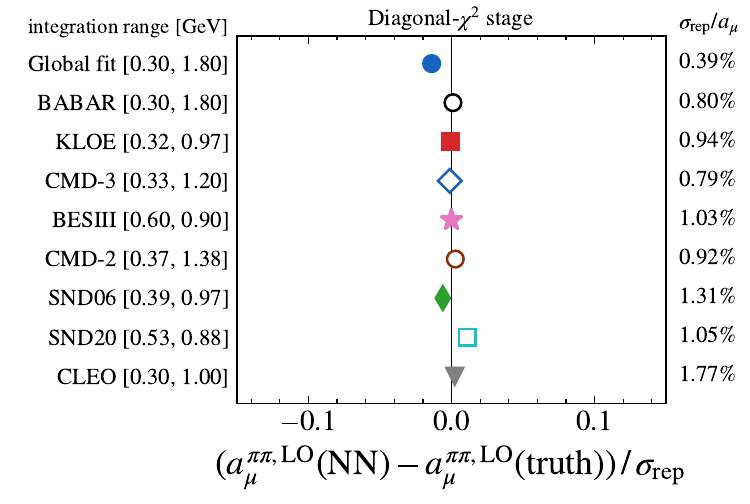}}\hfill
 \subfloat[]{\includegraphics[width=0.48\textwidth]{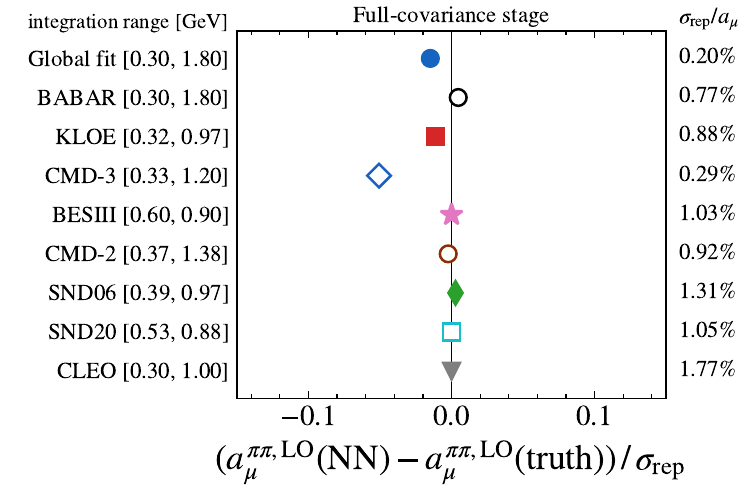}}
 \caption{Level-0 propagation of the covariance to $a_\mu^{\pi\pi,\mathrm{LO}}$, after the diagonal-$\chi^2$ stage (left) and after the full-covariance stage (right). (a, b) Global fit: integrals on the uniform grid for the 100 NN replicas, relative to the nominal NN, with a Gaussian of width $\sigma_{\rm rep}$ and the $\pm1\sigma_{\rm rep}$ band. The nominal NN (solid blue) and the known GS--VDM truth (dashed red) coincide; the dotted line is the NN-replica mean. (c, d) Difference between the nominal NN and the truth integral in units of $\sigma_{\rm rep}$ for the global fit and the eight single-experiment fits; the relative NN-replica uncertainty of each fit is quoted on the right.}
 \label{fig:level0_amu}
\end{figure*}

For the global Level-0 fit, we integrate~\footnote{The lowest-order loop contribution $a_\mu^{\pi\pi,\text{LO}}$ integral is evaluated using the standard dispersive relation~\cite{Bouchiat:1961lbg},
\begin{equation}
 a_\mu^{\pi\pi,\mathrm{LO}}=
 \frac{1}{4\pi^3}\int_{4m_\pi^2}^{\infty} ds\,K(s)\,\sigma^0_{\pi\pi}(s),
 \label{eq:amu_dispersion}
\end{equation}
where $K(s)$ is the QED kernel~\cite{Brodsky:1967sr}, and $\sigma^0_{\pi\pi}(s)$ is the bare two-pion cross-section. The NN uncertainty is the RMS of the NN-replica integral shifts about the nominal NN integral.} the NN and the truth on a uniform grid of 1000 points between $0.3$ and $3.0\,\mathrm{GeV}$, restricted here to $0.3-1.8\,\mathrm{GeV}$, the interval relevant for the physics results. 
The resulting GS--VDM value is $a_\mu^{\pi\pi,\mathrm{LO}}=511.00\times10^{-10}$ and the nominal NN result
is $510.97\times10^{-10}$ after the diagonal-$\chi^2$ stage and $510.98\times10^{-10}$ after the full-covariance stage. 
The differences, $-0.03\times10^{-10}$ and $-0.01\times10^{-10}$ ($-0.005\%$ and $-0.003\%$), are negligible with respect to the NN-replica standard deviations, which are $\sigma_{\rm rep}=1.97\times10^{-10}$ (0.39\%) and $1.01\times10^{-10}$ (0.20\%) respectively.
All closure integrals are evaluated in this interval, or over the native range of a single-experiment fit when it ends below $1.8\,\mathrm{GeV}$; integrating up to $3\,\mathrm{GeV}$ yields the same conclusions concerning the evaluated biases, uncertainties and pulls~(the numerical values are the same at the quoted precision).
Panels (a) and (b) of Fig.~\ref{fig:level0_amu} display the corresponding distributions of the NN-replica integrals after the diagonal-$\chi^2$ and the full-covariance stages.
The uncertainty used for each physical result is provided by the NN-replica spread, while the central prediction corresponds to the selected nominal NN.

The same test applied to the eight single-experiment fits gives an integral of the fitted observables that deviates w.r.t. the truth by only $0.02\,\sigma_{\rm rep}$ after the diagonal-$\chi^2$ stage and $0.06\,\sigma_{\rm rep}$ after the full-covariance stage, as shown in panels (c) and (d) of Fig.~\ref{fig:level0_amu}.
The Level-0 closure of the single-experiment fits to BABAR, CMD-3, KLOE and SND20 is shown in Fig.~\ref{fig:level0_single} (\ref{app:closure_single}). 

\subsection{Level 1: repeated pseudo-experiments}
\label{sec:closure_level1}

At Level~1, the central estimator is tested under repeated pseudo-experiments. 
Independent pseudo-data spectra are drawn from the experimental covariance around the GS--VDM truth, and each spectrum is fitted with the same complete nominal procedure. 
This measures any potential systematic displacement of the reconstructed integral, beyond the statistical spread expected when the procedure is repeated for fluctuated experiments. 

\begin{figure*}[t]
 \centering
 \begin{subfigure}[t]{0.49\textwidth}
  \centering
  \includegraphics[width=\textwidth]{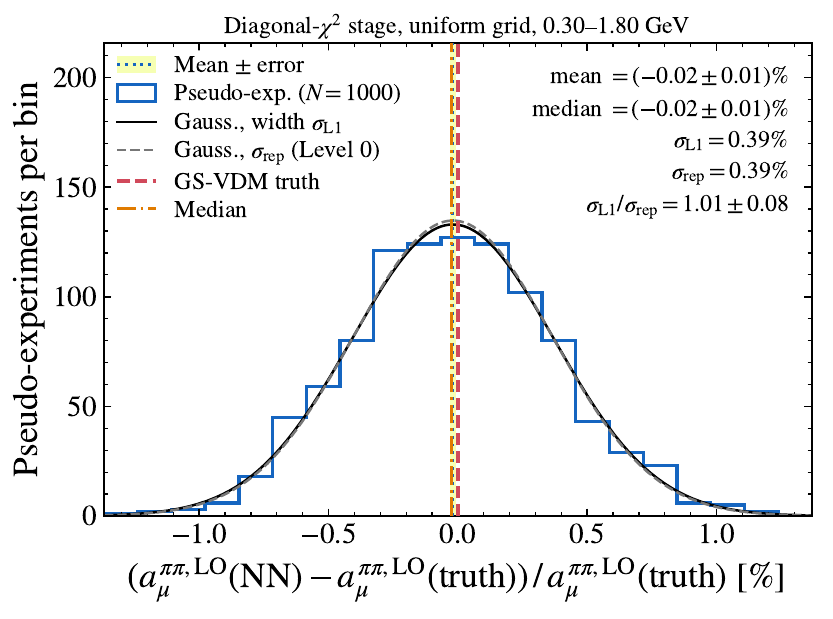}
 \end{subfigure}\hfill
 \begin{subfigure}[t]{0.49\textwidth}
  \centering
  \includegraphics[width=\textwidth]{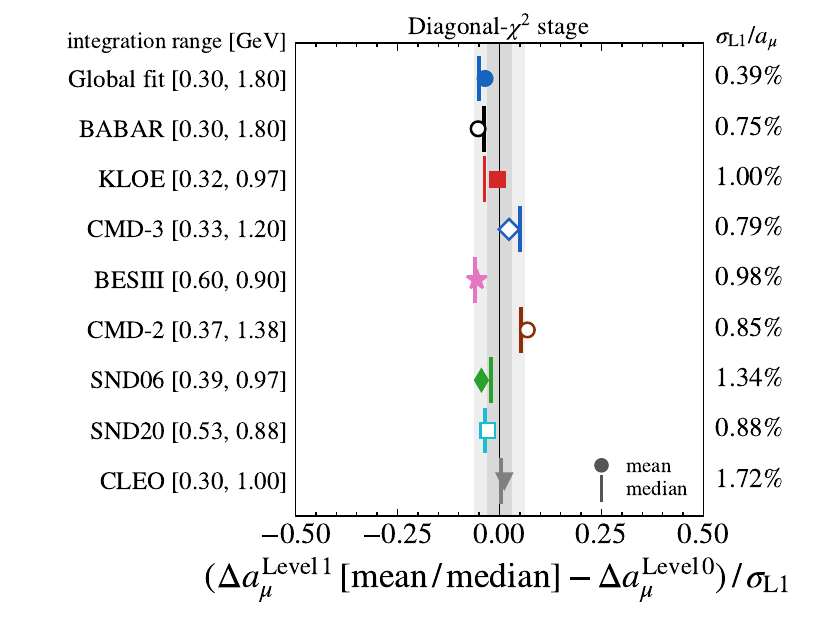}
 \end{subfigure}\\[2mm]
 \begin{subfigure}[t]{0.49\textwidth}
  \centering
  \includegraphics[width=\textwidth]{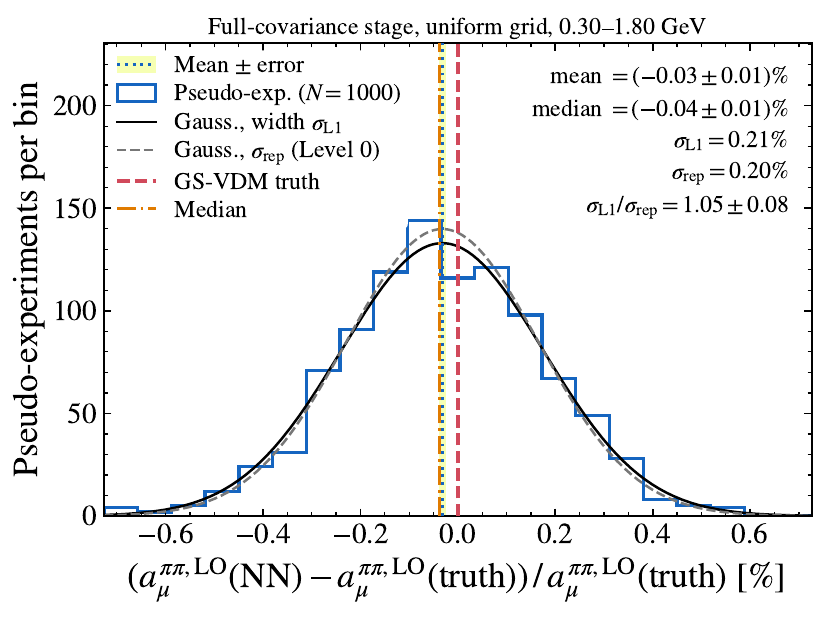}
 \end{subfigure}\hfill
 \begin{subfigure}[t]{0.49\textwidth}
  \centering
  \includegraphics[width=\textwidth]{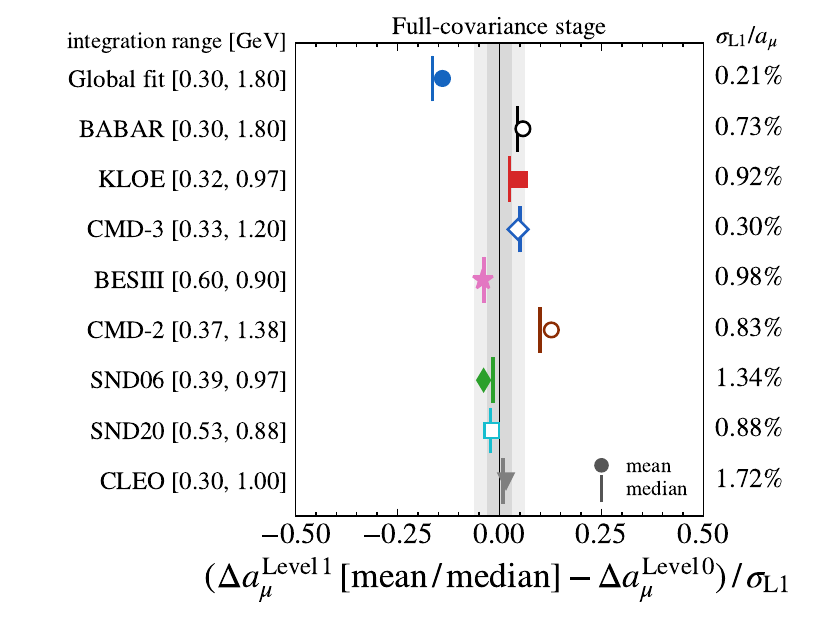}
 \end{subfigure}
 \caption{Level-1 closure from repeated covariance-fluctuated pseudo-experiments, after the diagonal-$\chi^2$ stage (top) and after the full-covariance stage (bottom). Left: global fit, distribution of the relative integral bias for $1000$ pseudo-experiments, integrated on the uniform grid, with Gaussians of width $\sigma_{\rm L1}$, the standard deviation of the $1000$ results (solid), and $\sigma_{\rm rep}$, the Level-0 NN-replica uncertainty (dashed). The band and the dotted line are the mean and its uncertainty from the finite number of pseudo-experiments, and the dash-dotted line is the median. Right: bias induced by the fluctuations, $\Delta a_\mu^{\rm Level\,1}-\Delta a_\mu^{\rm Level\,0}$, for the mean (markers) and the median (vertical lines) of the Level-1 results, in units of $\sigma_{\rm L1}$ for the global and the single-experiment fits. The grey bands, $\pm1/\sqrt{N}$ and $\pm2/\sqrt{N}$, mark the uncertainty from the finite number $N$ of pseudo-experiments, while the $\sigma_{\rm L1}/a_\mu$ is quoted on the right.}
 \label{fig:level1}
\end{figure*}

As at Level~0, the integral of the global fit is evaluated on the uniform grid and those of the single-experiment fits over their fitted observables.
For the global fit, 1000 pseudo-experiments give a mean relative $a_\mu^{\pi\pi,\mathrm{LO}}$ bias of $(-0.02\pm0.01)\%$ after the diagonal-$\chi^2$ stage and $(-0.03\pm0.01)\%$ after the full-covariance stage (with distribution medians of $-0.03\%$ and $-0.04\%$ respectively), small compared with the standard deviations $\sigma_{\rm L1}=0.39\%$ and $0.21\%$ (left panels of Fig.~\ref{fig:level1}).
The bias is not correlated with the $\chi^2$ of the fit to the pseudo-data (correlation coefficients $-0.04$ and $-0.01$).

The right panels show, for all nine fits, the bias induced by the fluctuations, i.e.\ the Level-1 mean and median minus the Level-0 nominal bias, in units of $\sigma_{\rm L1}$.
It is below $0.07\,\sigma_{\rm L1}$ and respectively $0.15\,\sigma_{\rm L1}$ for every fit in the two stages, and $(-0.04\pm0.03)\,\sigma_{\rm L1}$ and $(-0.14\pm0.03)\,\sigma_{\rm L1}$ for the global fit.
The ratio $\sigma_{\rm L1}/\sigma_{\rm rep}$ is $1.01\pm0.08$ and respectively $1.05\pm0.08$ for the global fits, and between $0.84$ and $1.07$ for the single-experiment fits, compatible with unity.
The Level-1 bias is thus negligible compared with the uncertainty in both the diagonal-$\chi^2$ and the full-covariance stages.

\subsection{Level 2: calibration of NN-replica uncertainties}
\label{sec:closure_level2}

Level~2 tests whether the interval reported by the NN replicas has its claimed statistical meaning. 
For each Level-1 pseudo-experiment $D^{(k)}$, we generate data replicas $D^{(k,r)}$ from the covariance and train one NN replica on each, with the same multistart selection procedure. 
Here $k$ labels the outer pseudo-experiment and $r$ labels a data replica of it. 
At each fitted measurement, the central interval with nominal probability $c$, e.g.\ 68\%, is the range between the $(1-c)/2$ and $(1+c)/2$ quantiles of the NN-replica predictions. 
The coverage is the fraction of fitted observables and outer pseudo-experiments for which the known GS--VDM truth lies inside this interval. 
Consequently, a perfectly calibrated 68\% (95\%) interval gives 68\% (95\%) truth coverage, while coverage above the nominal probability corresponds to a conservative, slightly wider interval.

\begin{figure*}[t]
 \centering
 \begin{subfigure}[t]{0.49\textwidth}
  \centering
  \includegraphics[width=\textwidth]{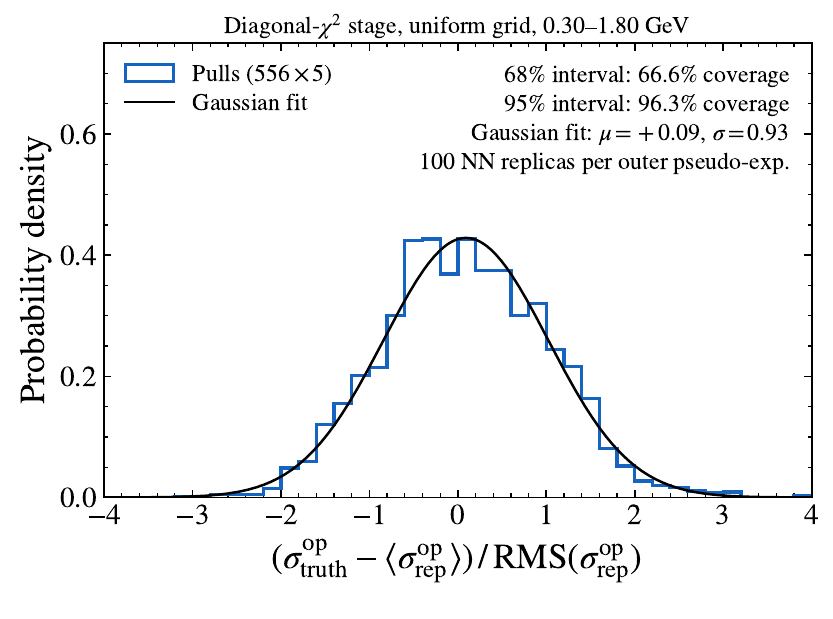}
 \end{subfigure}\hfill
 \begin{subfigure}[t]{0.49\textwidth}
  \centering
  \includegraphics[width=\textwidth]{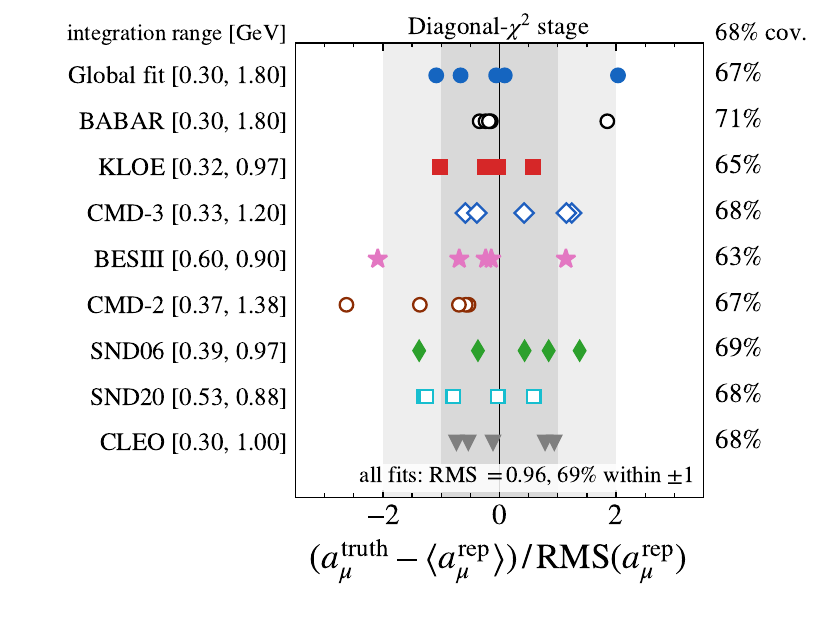}
 \end{subfigure}\\[2mm]
 \begin{subfigure}[t]{0.49\textwidth}
  \centering
  \includegraphics[width=\textwidth]{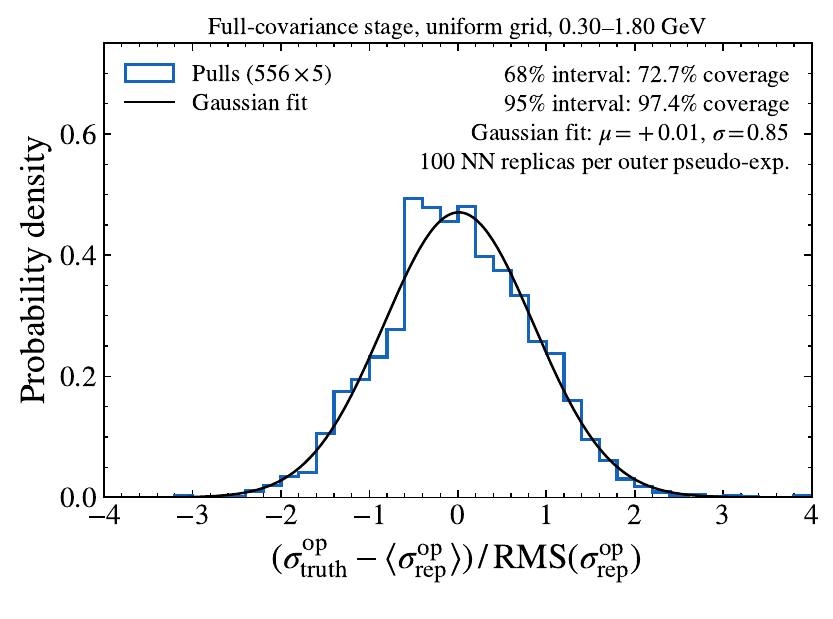}
 \end{subfigure}\hfill
 \begin{subfigure}[t]{0.49\textwidth}
  \centering
  \includegraphics[width=\textwidth]{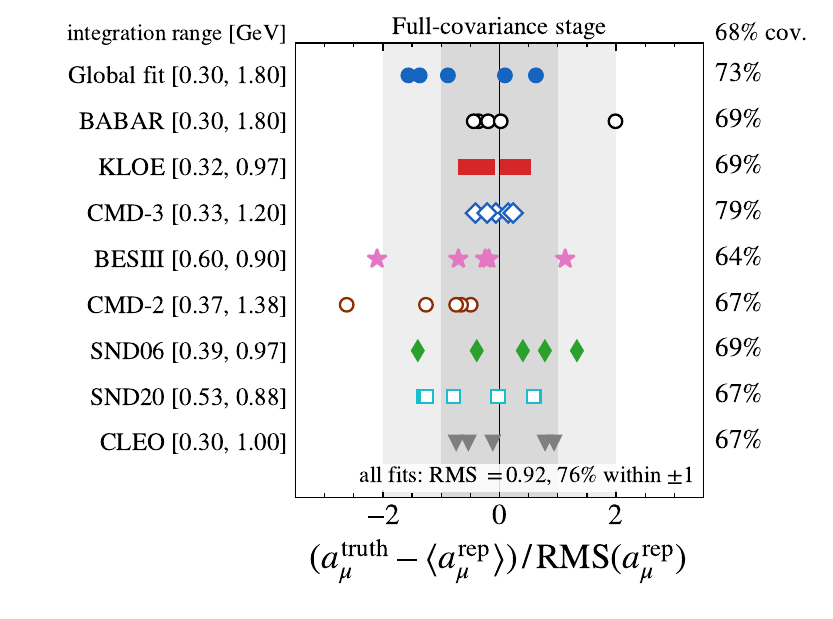}
 \end{subfigure}
 \caption{Level-2 calibration of the NN-replica uncertainties, from five outer pseudo-experiments with 100 NN replicas each, after the diagonal-$\chi^2$ stage (top) and after the full-covariance stage (bottom). Left: global fit, pull of the GS--VDM truth with respect to the NN-replica mean in units of the NN-replica RMS, at the 556 points of the uniform grid for all outer pseudo-experiments, with a binned Gaussian fit whose mean and width are quoted, together with the coverage of the 68\% and 95\% NN-replica intervals. Right: the same pull for $a_\mu^{\pi\pi,\mathrm{LO}}$, one marker per outer pseudo-experiment, for the global and the single-experiment fits; the grey bands mark one and two standard deviations, and the number on the right is the 68\% coverage of the cross-section at the individual energy points/bins of each fit.} 
 \label{fig:level2}
\end{figure*}

The Level-2 study comprises, for the global fit and for each single-experiment fit, five independent outer pseudo-experiments and 100 NN replicas for each. 
For the global fit, at the 556 points of the uniform grid between $0.3$ and $1.8\,\mathrm{GeV}$, the coverage of the 68\% (95\%) interval is 66.6\% (96.3\%) after the diagonal-$\chi^2$ stage and 72.7\% (97.4\%) after the full-covariance stage, while a Gaussian fit to the pulls gives widths of $0.93$ and $0.85$ respectively. 
The corresponding means are $+0.09$ and $+0.01$, compatible with zero within the spread of the five outer pseudo-experiments (left panels of Fig.~\ref{fig:level2}).
The pointwise intervals are thus calibrated after the diagonal stage and mildly conservative after the full-covariance stage. 
The right panels apply the same test to $a_\mu^{\pi\pi,\mathrm{LO}}$ for every fit and outer pseudo-experiment. 
The 45 integral pulls have an RMS of 0.96 and 0.92, with 69\% and respectively 76\% within one standard deviation: the uncertainty of the integral is calibrated in both stages.

In summary, NNxsec passes the three levels of the closure test after both the diagonal-$\chi^2$ and the full-covariance stages: the nominal integrals are unbiased, the bias induced by the fluctuations is below $0.15\,\sigma_{\rm L1}$, and the NN-replica uncertainties of the integral are calibrated. Including the correlations halves the uncertainty of the global-fit integral without changing the closure significantly. 
Without correlations in the loss function, the NN replicas fluctuate coherently over wide energy ranges (Section~\ref{sec:global_diag_cov} and Fig.~\ref{fig:global_diag_cov_corr}), which inflates the uncertainty of the integral, while the pointwise intervals keep their nominal coverage. 
Including the correlations in the loss function suppresses these coherent fluctuations, which reduces the uncertainty of the integral and makes the pointwise intervals slightly conservative, at the cost of a small bias that remains negligible.

\section{NN fits for individual experiments}
\label{sec:fits_per_experiment}

Once the architecture and the training procedure have been validated with the closure tests, the NN-based fitting is applied to the published measurements described in Section~\ref{sec:input_data}. 
The individual fits provide a direct check that the same NN can describe both binned spectra and energy-scan data. 
For every experiment, 1025 correlated data replicas are generated from its total covariance matrix: one NN replica is trained on each of 1000 of them, and the remaining 25 form the common validation set of Section~\ref{sec:architecture_bins}. 
These 1000 NN replicas provide reliable uncertainties and establish the robustness of the method.
The nominal NN is trained on the nominal spectrum, so that it is not affected by the fluctuations of any individual data replica.
The single-experiment fits are trained up to the end of the diagonal-$\chi^2$ stage, before the full-covariance stage starts. 
At this point the NN already gives an excellent description of every spectrum, in training as well as in validation, and the correlations of the measurements are carried by the NN replicas, which are trained on data replicas drawn from the full covariance of each data set. 
The point-to-point correlations of the data are faithfully reproduced by the NN fits, as shown e.g.\ for BABAR, CMD-3 and KLOE in Fig.~\ref{fig:corr_single} (\ref{app:correlations}).

For bins of finite size, both the nominal NN and every NN replica are evaluated with Eq.~\eqref{eq:bin_average}; for scan data they are evaluated at the measured energy. This distinction is essential near rapid variations of the cross-section, where a bin-centre value is not generally the observable measured by the experiment.

\begin{figure*}
    \centering
    \subfloat[$0.30-1.80$\,GeV.]{\includegraphics[width=0.35\linewidth]{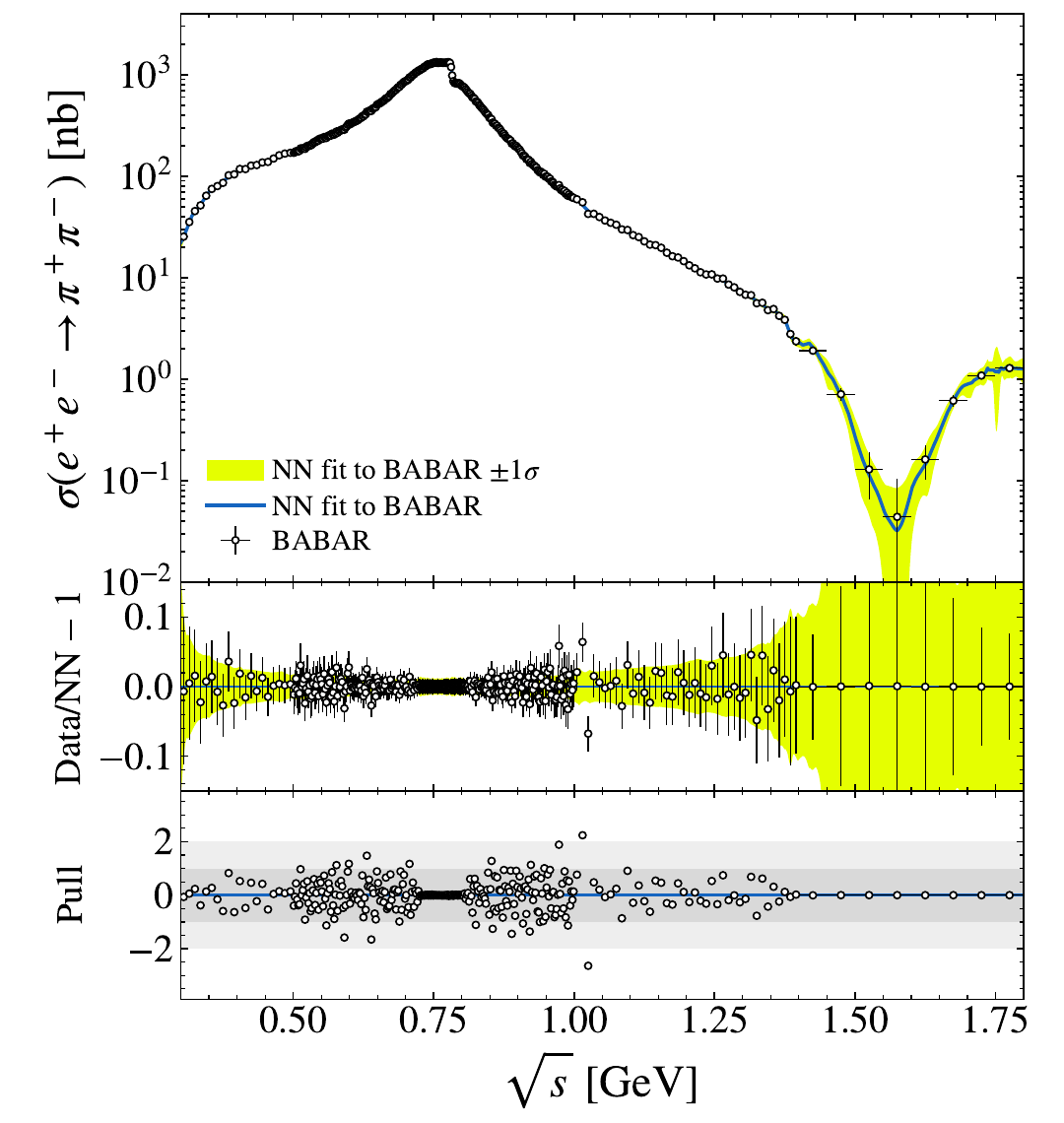}}
    \subfloat[$0.30-0.70$\,GeV.]{\includegraphics[width=0.35\linewidth]{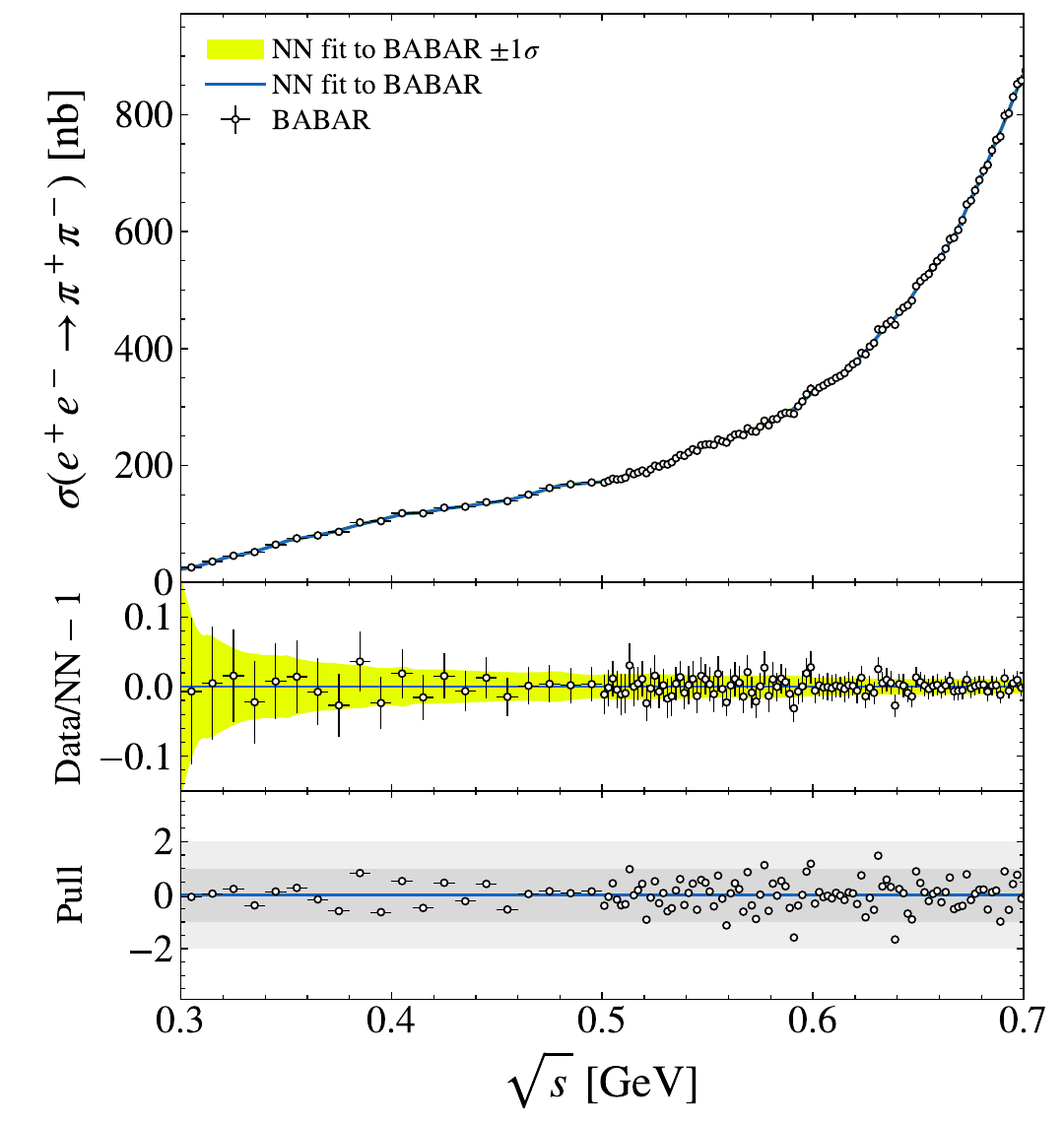}}
    \subfloat[$\rho-\omega$ interference region, $0.70-0.82$\,GeV.]{\includegraphics[width=0.35\linewidth]{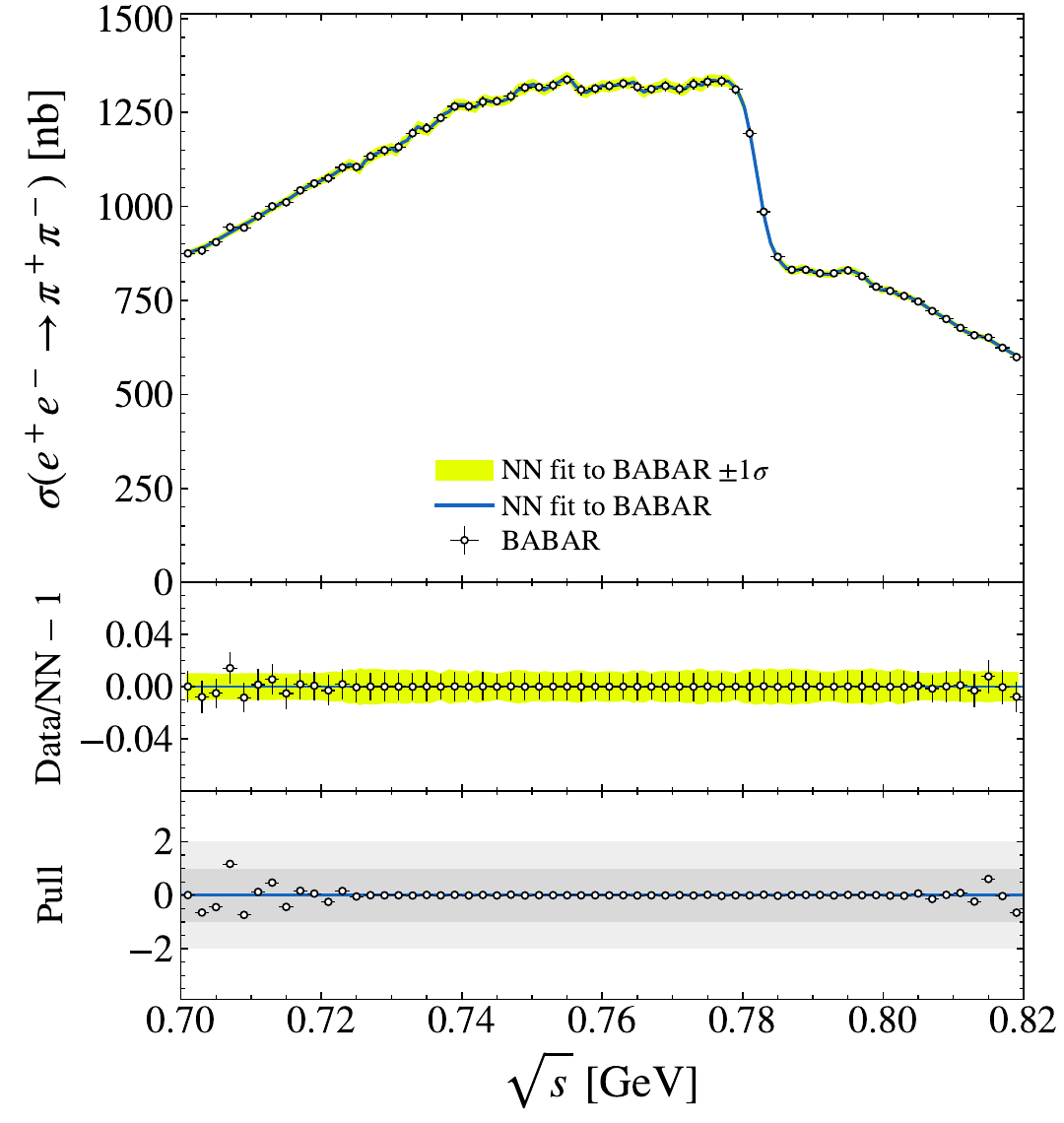}}\\
    \subfloat[$0.82-1.00$\,GeV.]{\includegraphics[width=0.35\linewidth]{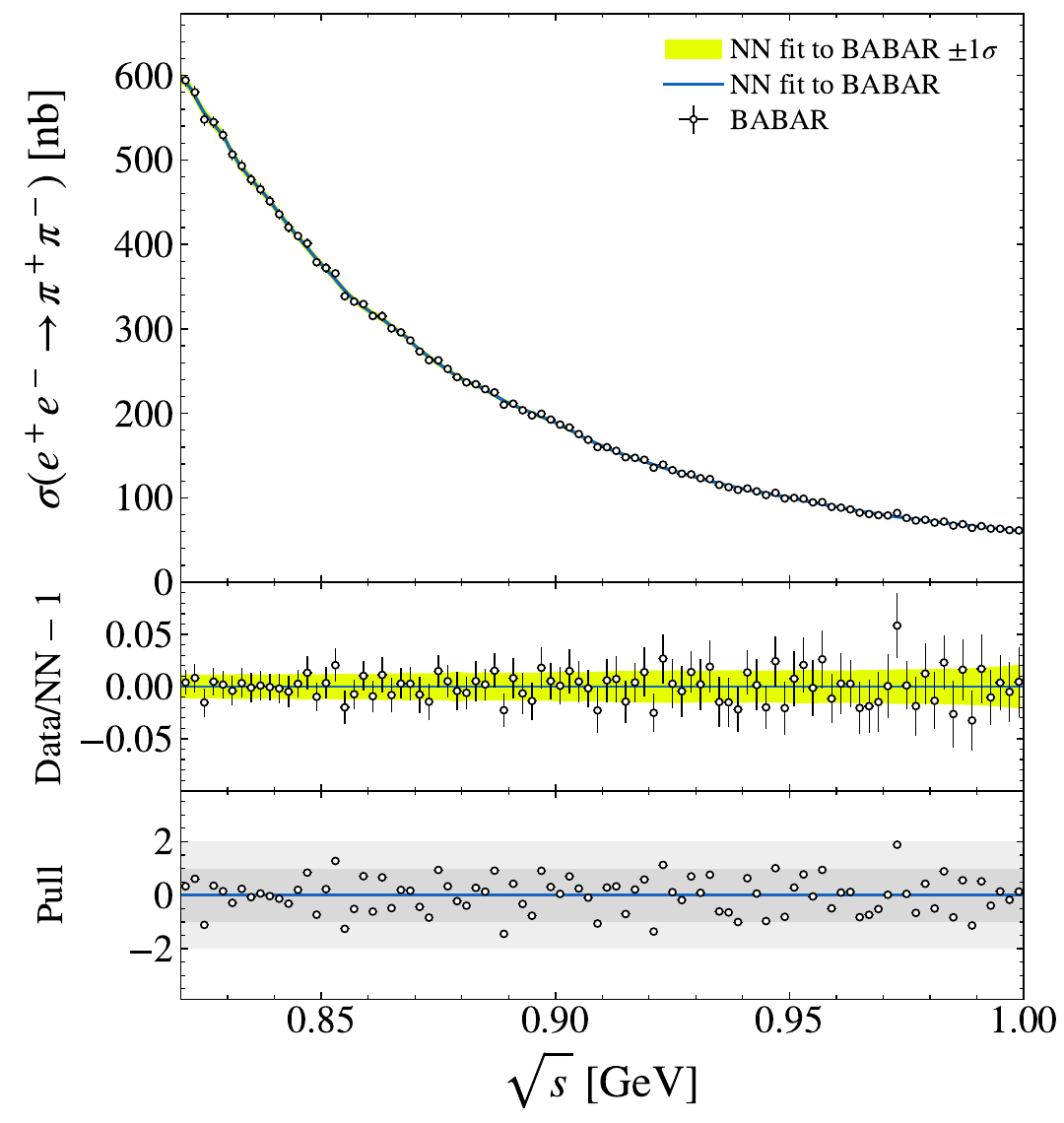}}
    \subfloat[$1.00-1.80$\,GeV.]{\includegraphics[width=0.35\linewidth]{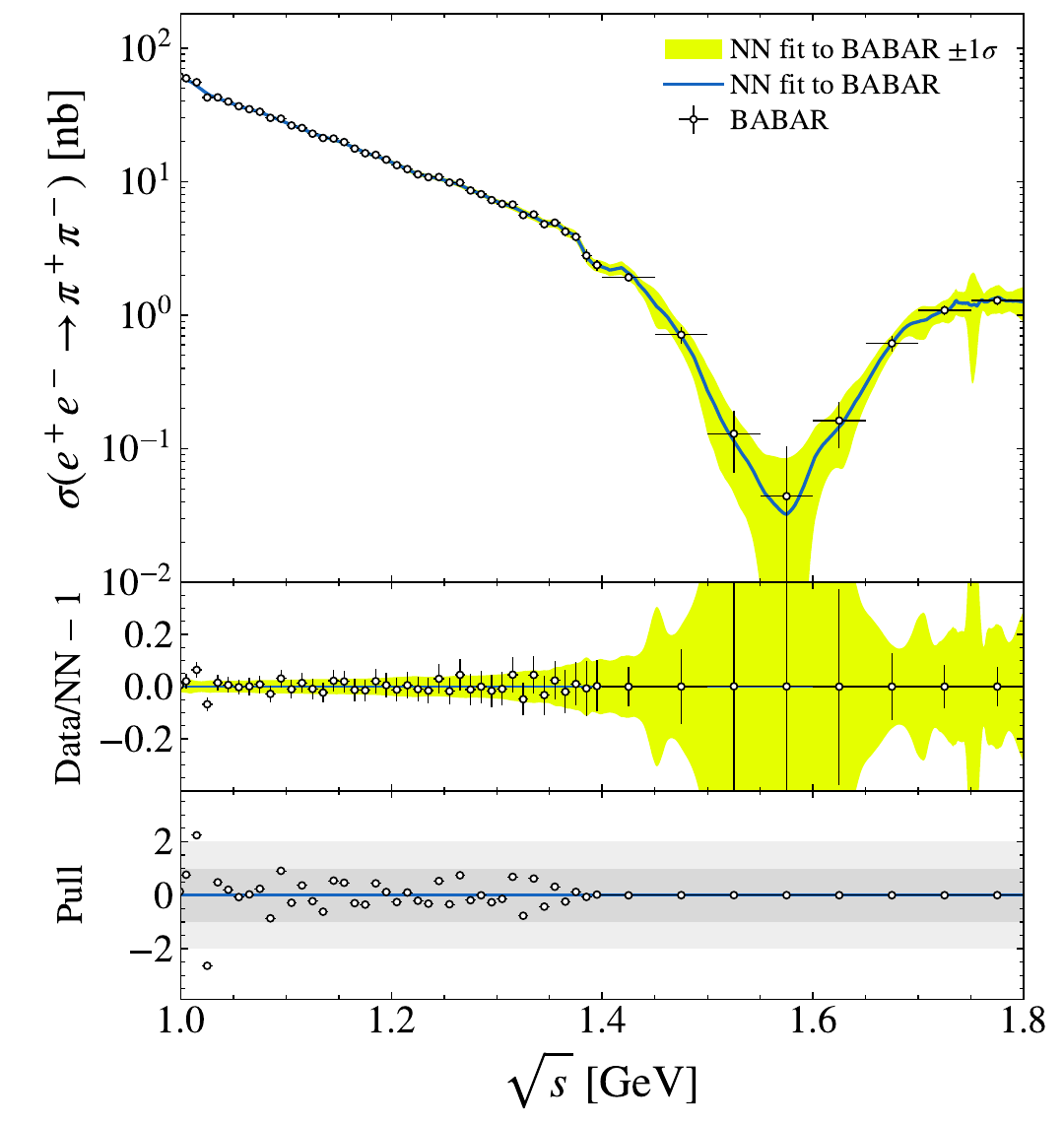}}
    \caption{NN trained on the BABAR 2009 data between 0.3 and 1.8\,GeV. Top panels: measured cross-section values with their uncertainties~(black markers), nominal NN~(blue line) and its one-standard-deviation NN-replica band~(yellow). Middle panels: relative difference between the data and the bin-averaged NN, with the relative NN uncertainty band. Bottom panels: pull $(\sigma_{\rm data}-\sigma_{\rm NN})/\delta\sigma_{\rm data}$, with the $\pm1$ and $\pm2$ intervals shaded. The error bars are the total diagonal uncertainties of the data.}
    \label{fig:nn_babar}
\end{figure*}

\begin{figure}[htbp]
 \centering
 \includegraphics[width=\columnwidth]{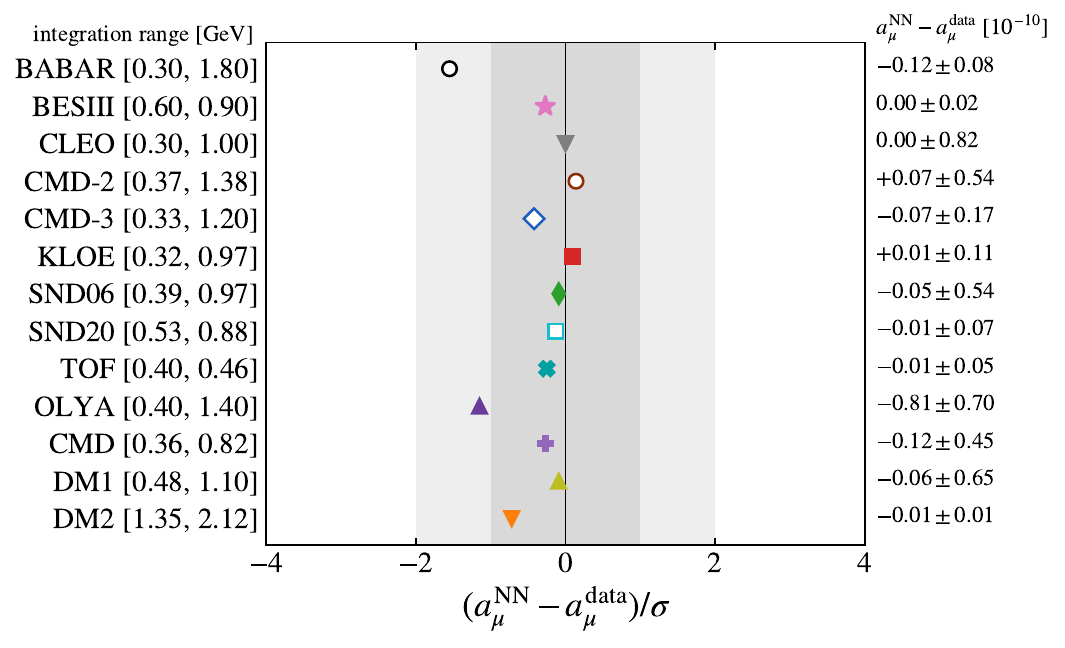}
 \caption{Significance of the difference between the NN and the data integrals of Table~\ref{tab:single_fit_amu_NN} for the thirteen single-experiment fits, in units of the uncertainty $\sigma$ of the replica-paired difference. The shaded bands mark one and two standard deviations. The difference and its uncertainty are quoted on the right, in units of $10^{-10}$.}
 \label{fig:single_fit_significance}
\end{figure}

The quoted uncertainty is the RMS displacement of the NN replicas with respect to the selected nominal NN, as in Eq.~\eqref{eq:level0_toy_band}, and is therefore centred on the nominal prediction. 
This definition is used for every NN uncertainty quoted in this paper. 
With $N$ NN replicas, this RMS is known to a relative precision of $1/\sqrt{2N}$~\cite{ParticleDataGroup:2026mpi}, i.e.\ $\pm2\%$ for the 1000 NN replicas used for the total uncertainties, as well as for the statistical and systematic components. 
The uncertainties of the data integrals are instead computed with a larger set of 10\,000 data replicas generated with the input covariance, which reproduce the published values to within $0.7\%$. 
The NN--data difference and its significance are obtained from the 1000 NN replicas paired with the data replicas they were trained on, so that the common fluctuations of the data replica cancel in the difference. 
The residual and pull distributions diagnose the local agreement with a given data set. 
Figure~\ref{fig:nn_babar} shows the fit to the BABAR 2009 spectrum as an example; the fits to the CMD-3, KLOE and SND20 spectra are shown in Figs.~\ref{fig:nn_cmd3}--\ref{fig:nn_snd20} (\ref{app:single_fits}). 
Table~\ref{tab:single_fit_amu_NN} and Fig.~\ref{fig:single_fit_significance} compare $a_\mu^{\pi\pi,\text{LO}}$ obtained from the data and from the NN on the native energy range of every experiment. 

\begin{table}[htpb]
\caption{Single-fit $a_\mu^{\pi\pi, \text{LO}}$ integrals (in units of $10^{-10}$) from the data and from the trained neural network for all experiments. The columns give the experiment, the integration range (the native energy range of the data set, restricted to 1.8\,GeV for BABAR), the integrals for the data and for the NN, the $\text{NN}-\text{data}$ difference with its replica-paired uncertainty, and its significance in units of that uncertainty. The data uncertainties are computed with 10\,000 data replicas, the NN uncertainties with 1000 NN replicas, and the difference with the 1000 NN replicas paired with their data replicas.}
\resizebox{\columnwidth}{!}{%
\scriptsize
\begin{tabular}{l c c c c c}
\toprule
Experiment & Range [GeV] & $a_\mu^\text{data}$ & $a_\mu^{\text{NN}}$ & $a_\mu^{\text{NN}} - a_\mu^\text{data}$ & Significance \\
\midrule
BABAR & 0.30--1.80 & $513.54 \pm 3.80$ & $513.42 \pm 3.87$ & $-0.12 \pm 0.08$ & $-1.55$ \\
BESIII & 0.60--0.90 & $368.19 \pm 3.60$ & $368.19 \pm 3.68$ & $0.00 \pm 0.02$ & $-0.27$ \\
CLEO & 0.30--1.00 & $500.87 \pm 8.38$ & $500.86 \pm 8.26$ & $0.00 \pm 0.82$ & $0.00$ \\
CMD2 & 0.37--1.38 & $494.05 \pm 4.34$ & $494.13 \pm 4.61$ & $+0.07 \pm 0.54$ & $+0.14$ \\
CMD3 & 0.33--1.20 & $520.27 \pm 4.24$ & $520.20 \pm 4.20$ & $-0.07 \pm 0.17$ & $-0.42$ \\
KLOE & 0.32--0.97 & $489.97 \pm 5.11$ & $489.98 \pm 5.21$ & $+0.01 \pm 0.11$ & $+0.09$ \\
SND06 & 0.39--0.97 & $475.13 \pm 6.68$ & $475.08 \pm 6.56$ & $-0.05 \pm 0.54$ & $-0.09$ \\
SND20 & 0.53--0.88 & $409.82 \pm 3.62$ & $409.82 \pm 3.60$ & $-0.01 \pm 0.07$ & $-0.13$ \\
TOF & 0.40--0.46 & $18.71 \pm 1.79$ & $18.70 \pm 1.81$ & $-0.01 \pm 0.05$ & $-0.25$ \\
OLYA & 0.40--1.40 & $534.97 \pm 30.06$ & $534.16 \pm 31.03$ & $-0.81 \pm 0.70$ & $-1.15$ \\
CMD & 0.36--0.82 & $430.07 \pm 14.72$ & $429.95 \pm 14.57$ & $-0.12 \pm 0.45$ & $-0.27$ \\
DM1 & 0.48--1.10 & $449.25 \pm 17.74$ & $449.19 \pm 18.14$ & $-0.06 \pm 0.65$ & $-0.09$ \\
DM2 & 1.35--2.12 & $1.05 \pm 0.15$ & $1.04 \pm 0.15$ & $-0.01 \pm 0.01$ & $-0.72$ \\
\bottomrule
\end{tabular}}
\label{tab:single_fit_amu_NN}
\end{table}

The NN reproduces the data integrals well: for eleven of the thirteen data sets the statistical significance of the NN--data difference is below $1\sigma$, and for nine of them below $0.3\sigma$, where $\sigma$ is the uncertainty of the paired difference, evaluated taking into account the relevant correlations. 
The largest significance is found for BABAR, $1.6\sigma$, for a difference of only $-0.12\times10^{-10}$, i.e.\ $0.02\%$ of the integral, followed by OLYA with $1.2\sigma$. 
Compared with the uncertainty of the data integral, the shifts are negligible: $|a_\mu^{\rm NN}-a_\mu^{\rm data}|$ is below $3.5\%$ of $\sigma(a_\mu^{\rm data})$ for all data sets, the largest relative shifts corresponding to $3.2\%$ of the uncertainty for BABAR and $2.7\%$ for OLYA. 
The bias introduced by the NN interpolation is therefore very small with respect to the experimental uncertainties.
It could be even further reduced, e.g.\ by employing an adaptive NN architecture, varying depending on the density and number of data points of the various experiments.

The uncertainty of the paired difference is much smaller than the uncertainty of either integral, due to the fact that the data and the NN fluctuate coherently from one data replica to the next; the comparison is therefore a stringent test of the interpolation. 
For the sparse regions of the TOF, CMD, DM1, DM2 and SND scans and the binned CLEO measurement, the NN follows the measured points and bins closely, as expected when the local interpolation regularisation is weak compared with the experimental resolution.

For all experiments, the propagated NN uncertainty is similar to the uncertainty of the data integral within about 6\%, indicating that the effect of the regularisation and NN training noise is relatively small. 
The statistical and systematic components are discussed in Section~\ref{sec:stat_syst}.

\section{Data combination: global fit}
\label{sec:global_fit}

\begin{figure*}[htbp]
 \centering
 \subfloat[$0.30-1.80$\,GeV.]{\includegraphics[width=0.39\textwidth]{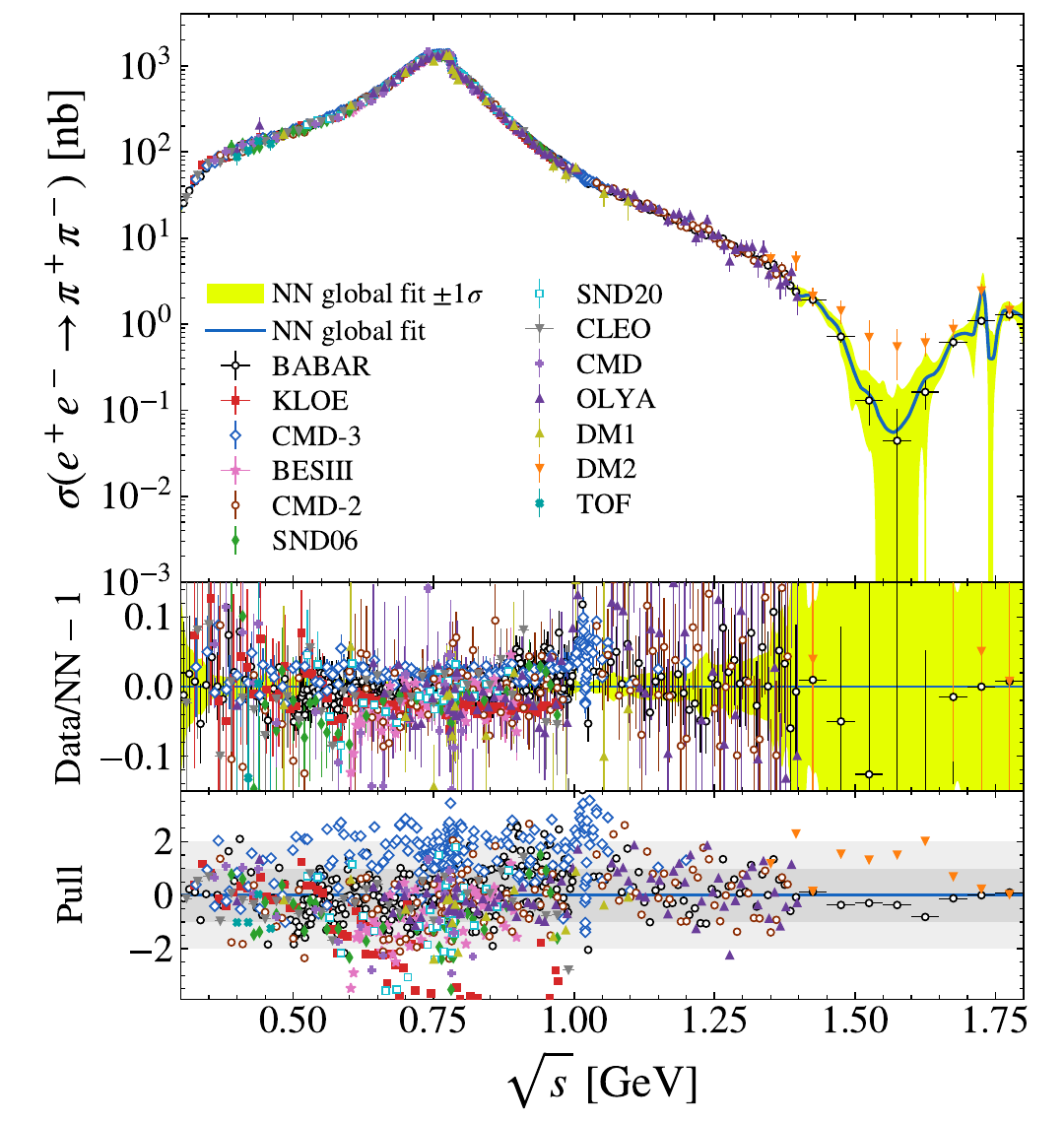}}\\
    \subfloat[$0.30-0.70$\,GeV.]{\includegraphics[width=0.37\textwidth]{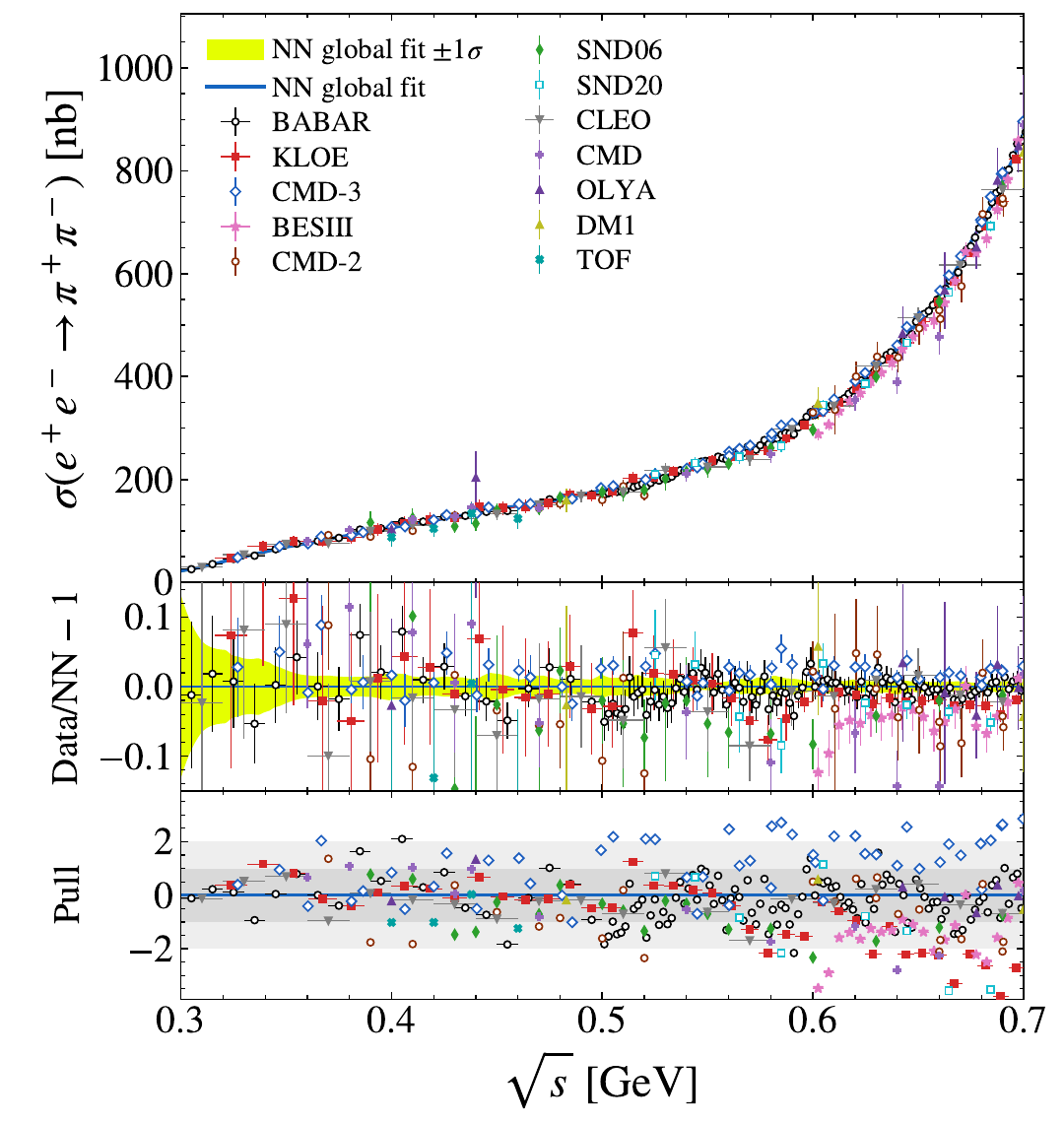}}
    \subfloat[$\rho-\omega$ interference region, $0.70-0.82$\,GeV.]{\includegraphics[width=0.37\textwidth]{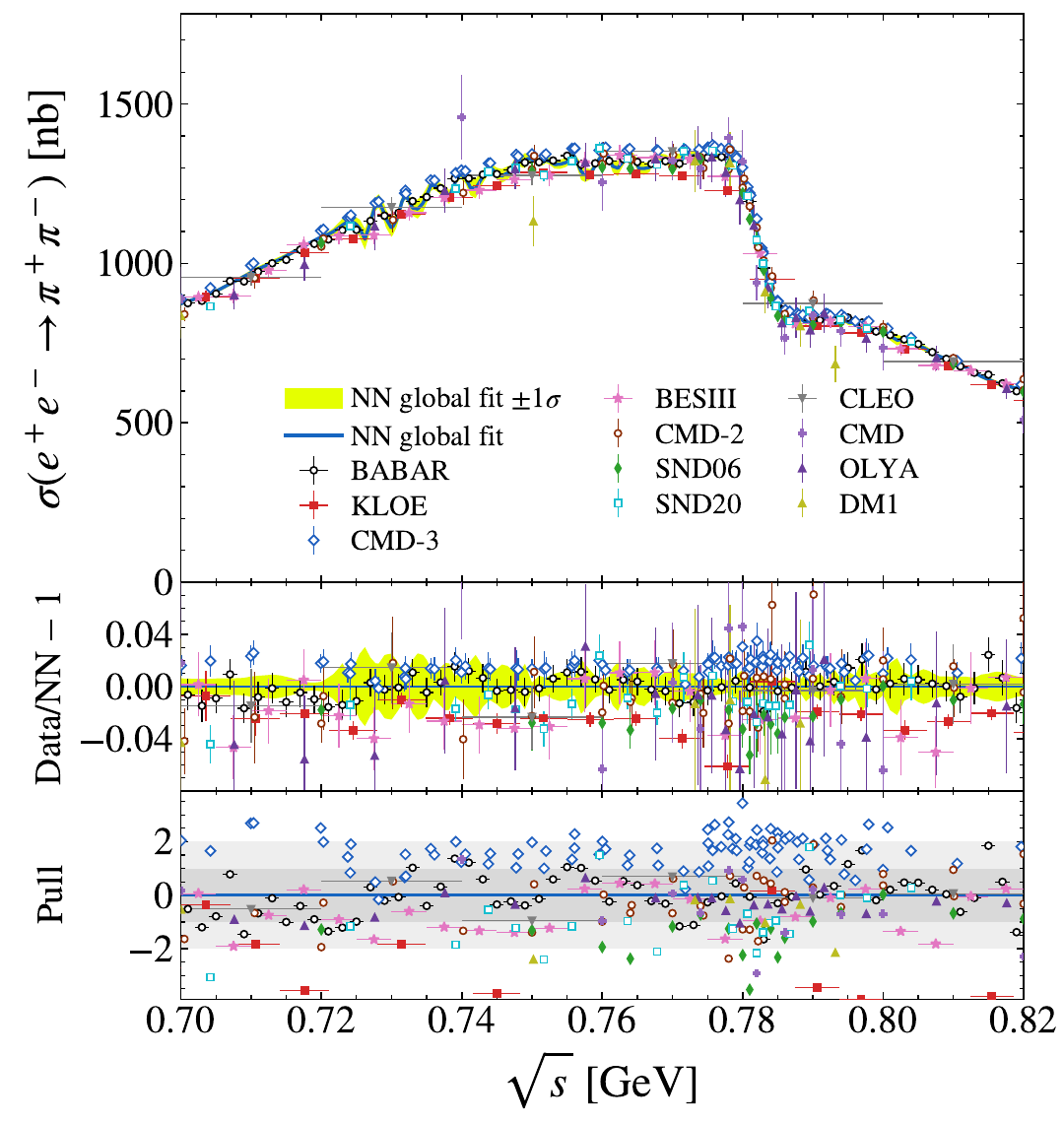}}\\
    \subfloat[$0.82-1.00$\,GeV.]{\includegraphics[width=0.37\textwidth]{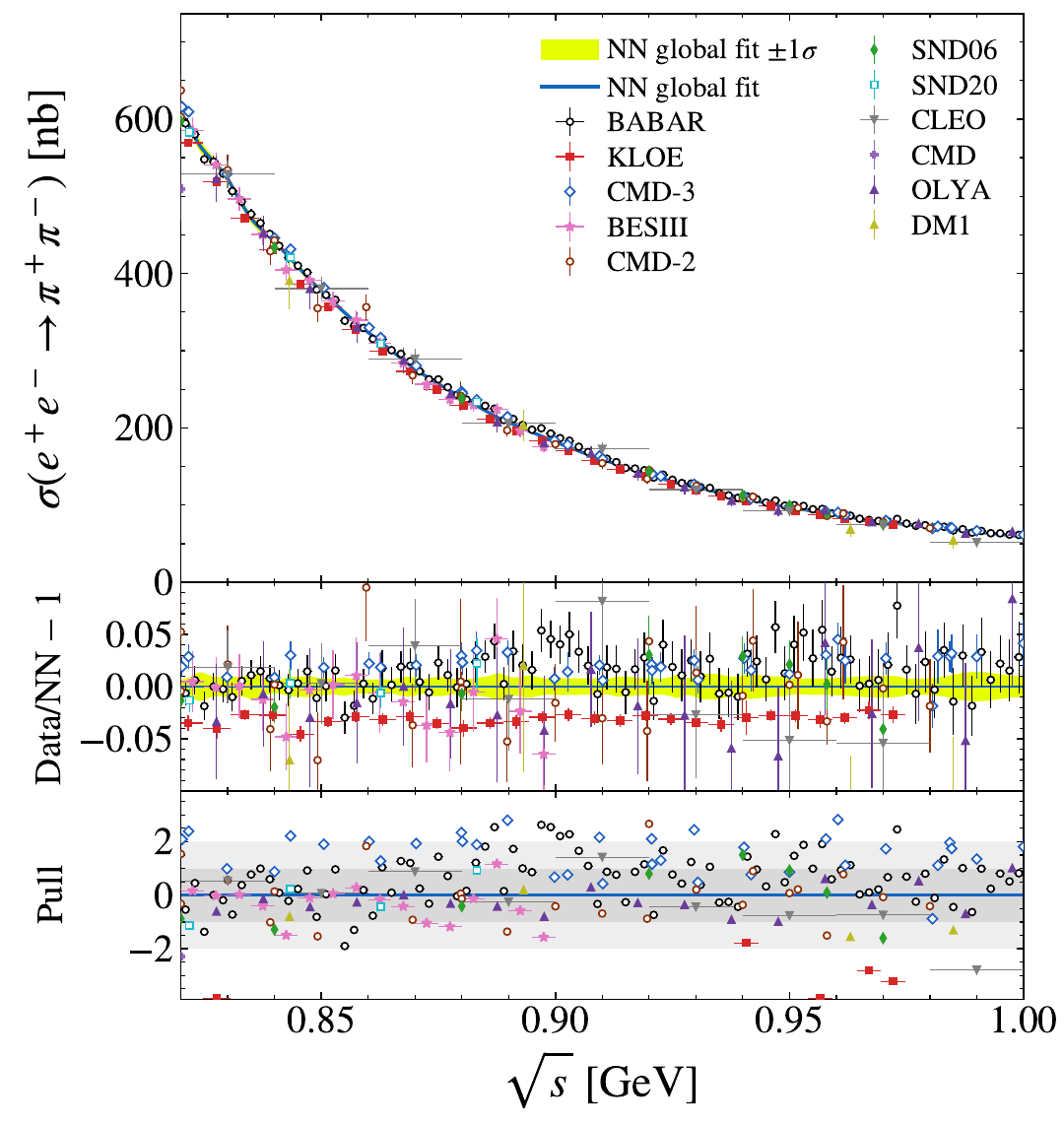}}
    \subfloat[$1.00-1.80$\,GeV.]{\includegraphics[width=0.37\textwidth]{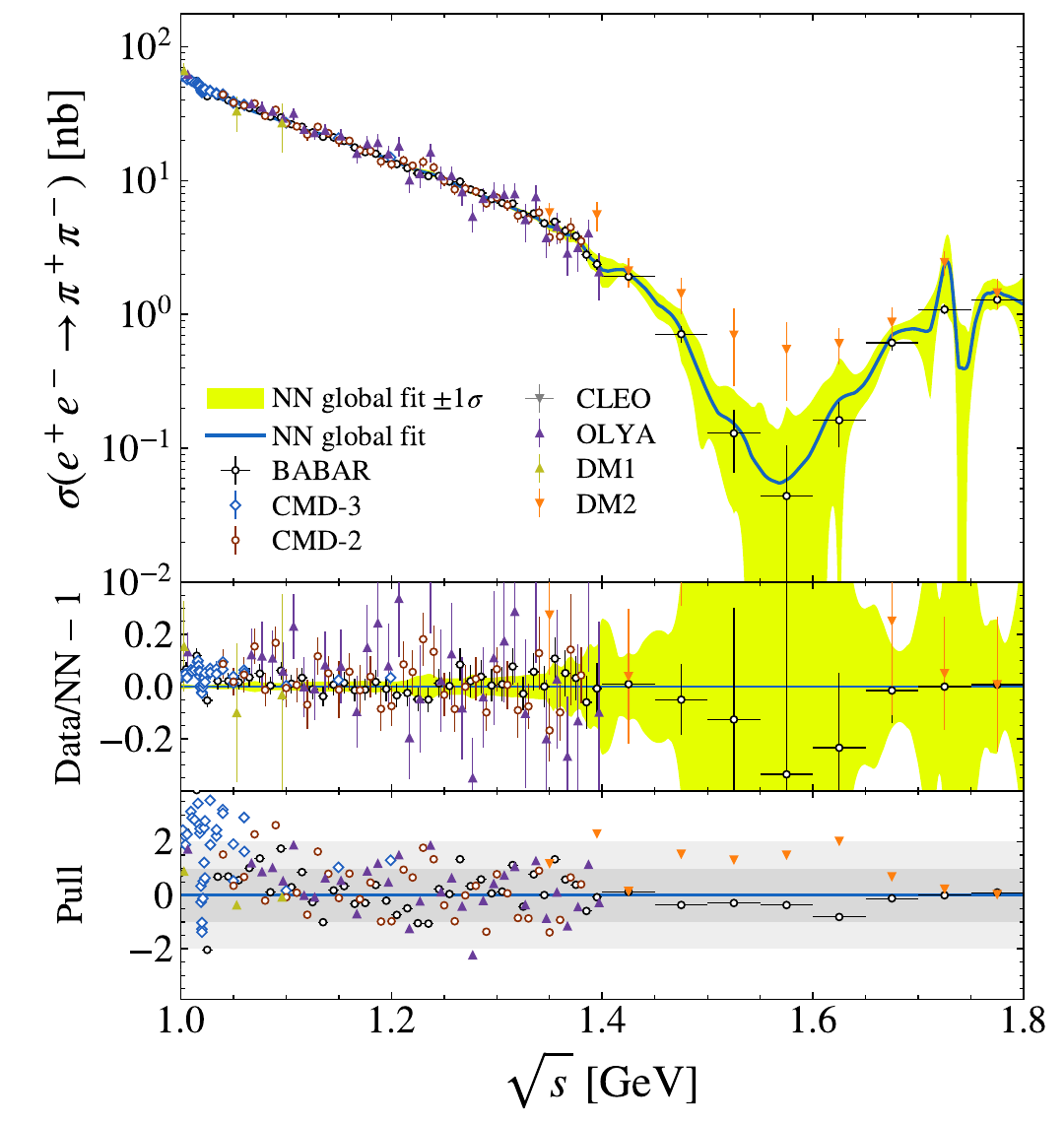}}
 \caption{Global NN fit compared with the experimental data, in various energy regions between 0.3 and 1.8\,GeV. Top panels: measured cross-sections, with the nominal NN~(blue line) and its one-standard-deviation NN-replica band~(yellow) enhanced with the local scale factors described in Section~\ref{sec:tensions_treatment}. Middle panels: relative difference between the data and the NN, with the relative NN band. Bottom panels: pull $(\sigma_{\rm data}-\sigma_{\rm NN})/\delta\sigma_{\rm data}$, with the $\pm1$ and $\pm2$ intervals indicated by the shaded bands. In the lower panels, binned measurements are compared with the bin-averaged NN and scan measurements with the NN at the measured energy. The vertical error bars are the total uncertainties of the data.}
 \label{fig:global_data}
\end{figure*}

The global NN is trained on all the measurements of Section~\ref{sec:input_data}, covering the energy range between $0.3$ and $1.8\,\mathrm{GeV}$. 
The closure tests of Section~\ref{sec:closure_test} are performed over the full energy range of the inputs, in order to prove that the method allows to reproduce well the full measured spectrum. 
The combination employed for $a_\mu^{\pi\pi,\mathrm{LO}}$~(while being relevant for other dispersive integrals too) is instead restricted to the region below $1.8\,\mathrm{GeV}$, the range where exclusive measurements are used. 
In this region of the $2\pi$ channel, the available experimental measurements are also dense and mutually overlapping. 
The global fit shown in this section is trained through the full-covariance stage, with the covariance assembled from the available public data.
It is also compared with the fit obtained after the diagonal-$\chi^2$ stage~(see Section~\ref{sec:global_diag_cov}). 
The full-covariance loss therefore includes the correlations within and between experiments, so that each data set is effectively weighted according to its precision and to the common sources of uncertainty it shares with the others. 
The systematic covariance is reweighted with fixed ratios $r_i$ from a preliminary nominal fit, as described in Section~\ref{sec:architecture_bins}. Figure~\ref{fig:global_data} compares the resulting nominal NN and its NN-replica band with the experimental inputs over the full range and in four energy regions. 
The markers identify the various experiments, but the training treats all data as a single ensemble, with no experiment label supplied to the NN. 
The lower panels show the relative difference and pull of every measurement with respect to the average of the NN predictions. 
The uncertainty bands of the global fit shown in this section include a local rescaling that accounts for the tensions between the data sets: the uncertainty is enlarged where the measurements are locally inconsistent.
The scale factors are determined from the local compatibility of the single-experiment fits and are defined in Section~\ref{sec:tensions_treatment}.

\subsection{Diagonal and full-covariance training}
\label{sec:global_diag_cov}

The NN training procedure of Section~\ref{sec:architecture_bins} allows the global fit to be concluded either after the diagonal-$\chi^2$ stage, as for the single-experiment fits, or after the full-covariance stage.

\begin{figure*}[htbp]
 \centering
 \includegraphics[width=\textwidth]{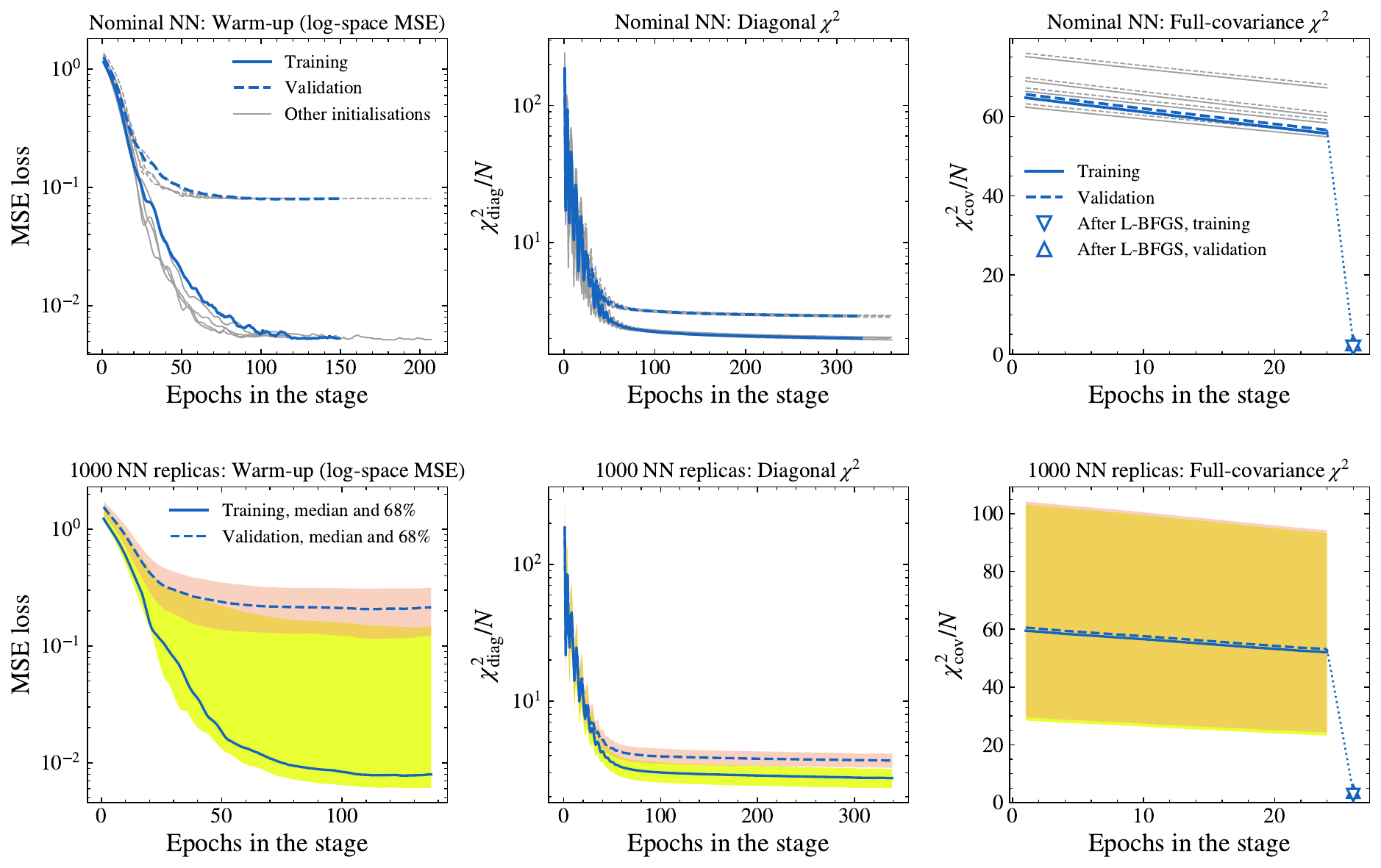}
 \caption{Training of the global fit in the three stages: log-space MSE warm-up (left), diagonal $\chi^2$ (centre) and full-covariance $\chi^2$ (right), as a function of the epochs in each stage. The losses are divided by the number of training or validation measurements. Upper panels: training (solid) and validation (dashed) losses of the five initialisations of the nominal NN; the selected one is shown in blue. The blue circular markers show the full-covariance $\chi^2/N$ after the L-BFGS refinement, which yields the final result of this training stage. Lower panels: median and central 68\% interval of the 1000 NN replicas, displayed in the range where at least half of the replicas are still in the corresponding training stage; the marker gives the median after L-BFGS, $\chi^2/N=2.65$, whose $68\%$ interval, $2.51-2.79$, is narrower than the marker size.}
 \label{fig:training_history}
\end{figure*}

Figure~\ref{fig:training_history} shows the convergence of the global fit through the three stages. 
The upper panels show the training and validation losses of the five initialisations of the nominal NN, and the lower panels the median and the central 68\% interval of the 1000 NN replicas. 
The warm-up is stopped on the basis of the validation loss, so its length differs between trainings, and the diagonal-$\chi^2$ stage reaches a plateau well before its end, with $\chi^2/N\approx2.0$ for the nominal NN. 
At the start of the full-covariance stage, the diagonal solution gives a large $\chi^2$ once the correlations are included. 
The Adam steps reduce it only slowly, and most of the minimisation is done by the L-BFGS refinement, which brings the $\chi^2/N$ of the nominal NN to $1.72$~($2.78$) for the training~(validation).

\begin{figure}[htbp]
 \centering
 \includegraphics[width=\columnwidth]{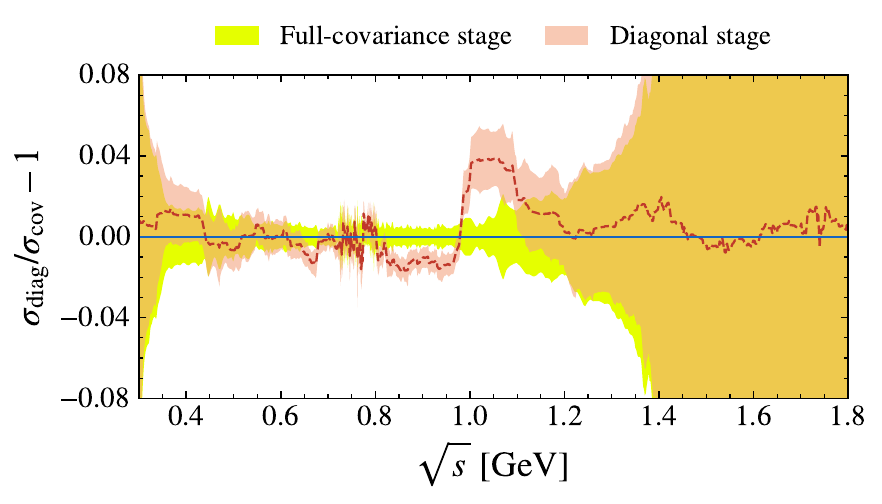}
 \caption{Global fit trained up to the diagonal-$\chi^2$ stage relative to the global fit trained through the full-covariance stage, displayed on the 1\,MeV grid. The bands show the relative uncertainties of the two fits evaluated on the basis of their 1000 NN replicas.}
 \label{fig:global_diag_cov_ratio}
\end{figure}

Figure~\ref{fig:global_diag_cov_ratio} compares the global fits concluded after either the diagonal or the full-covariance stages, each with 1000 NN replicas trained on the same data replicas. 
The two curves agree within their uncertainties over most of the range: the diagonal-stage result lies about $0.6\%$ below the full-covariance one in the $\rho$ region, and the largest difference, about $4\%$, appears between 1.0 and 1.1\,GeV, where the contribution to $a_\mu^{\pi\pi,\text{LO}}$ is small. 
The corresponding integrals are given in Table~\ref{tab:global_diag_cov}. 
Between 0.3 and 1.8\,GeV, the diagonal stage gives $(512.18\pm1.98)\times10^{-10}$ and the full-covariance stage $(513.38\pm1.04)\times10^{-10}$, with a difference of $(-1.21\pm1.79)\times10^{-10}$, evaluated taking into account the correlations.

The full-covariance stage reduces the uncertainty of the integral by almost a factor of two, while the local uncertainty of the cross-section changes by at most about $20\%$. 
The extra uncertainty reduction for the integrals originates from the change of the bin-to-bin correlations, as shown in Fig.~\ref{fig:global_diag_cov_corr} (\ref{app:correlations}). 
Indeed, at the diagonal stage, the NN replicas fluctuate coherently over wide energy ranges, with an average correlation of $+0.31$ between the grid points of the $\rho$ peak region. 
Once the correlations of the measurements enter the loss function itself, these coherent fluctuations of the trained NN are reduced and the average correlation in the same mass region drops to $+0.15$. 
Since the integral consists in a weighted sum of the cross-section over the full range, its uncertainty is particularly sensitive to such coherent fluctuations.

The data replicas are always drawn from the full covariance, such that the correlations of the measurements propagate to the uncertainties of the combined spectra and of its integrals, whether or not these correlations enter the loss function definition. 
Due to the fact that the NN is flexible enough to follow the measurements closely, the nominal result depends little on this choice: for the single-experiment fits, the integrals obtained after the diagonal and after the full-covariance stage agree within a third of their experimental uncertainty, and for the global fit within 0.7 standard deviations (Table~\ref{tab:global_diag_cov}). 
The full-covariance stage matters mainly when data sets in tension overlap, where the correlations determine the relative weight of the experiments and reduce the uncertainty of the combination. 
However, a special treatment of the uncertainty evaluation is necessary in presence of such tensions, as discussed below.

As explained in Section~\ref{sec:introduction} for other combination methods, here it is also important to note that the NN trainings performed at either the diagonal or the full-covariance stages have different degrees of sensitivity to the uncertainties on uncertainties and on correlations~(see the related discussion in Refs.~\cite{Davier:2019can,Aoyama:2020ynm}).
Indeed, employing methods with weaker/stronger assumptions on the precision of the knowledge of the input uncertainties and correlations has direct consequences for the resulting uncertainties of the combined spectra and their integrals, as observed above for the diagonal/full-covariance NN trainings.

\begin{table}[htpb]
\caption{$a_\mu^{\pi\pi,\text{LO}}$ of the global fit, in units of $10^{-10}$, trained through the full-covariance stage ($a_\mu^{\rm cov}$) and up to the diagonal-$\chi^2$ stage ($a_\mu^{\rm diag}$), in the full range, as well as in four restricted energy intervals, with the significance of their difference evaluated taking into account the correlations. The uncertainties are obtained from 1000 NN replicas, while the difference is evaluated with the NN replicas paired by their data replica. Values in brackets, including the significance, are obtained with the local uncertainty scaling of Section~\ref{sec:tensions_treatment}.}
\label{tab:global_diag_cov}
\resizebox{\columnwidth}{!}{%
\begin{tabular}{l c c c c}
\toprule
Range [GeV] & $a_\mu^{\rm cov}$ & $a_\mu^{\rm diag}$ & $a_\mu^{\rm diag}-a_\mu^{\rm cov}$ & Significance \\
\midrule
0.3--1.8 & $513.38 \pm 1.04\,[1.53]$ & $512.18 \pm 1.98\,[2.89]$ & $-1.21 \pm 1.79\,[2.61]$ & $-0.67\,[-0.46]$ \\
\midrule
0.3--0.6 & $111.12 \pm 0.46\,[0.53]$ & $111.37 \pm 0.71\,[0.86]$ & $+0.25 \pm 0.60\,[0.73]$ & $+0.42\,[+0.34]$ \\
0.6--0.9 & $376.93 \pm 0.75\,[1.19]$ & $375.37 \pm 1.33\,[2.09]$ & $-1.56 \pm 1.20\,[1.89]$ & $-1.31\,[-0.82]$ \\
0.9--1.2 & $23.36 \pm 0.07\,[0.10]$ & $23.45 \pm 0.13\,[0.17]$ & $+0.10 \pm 0.12\,[0.15]$ & $+0.81\,[+0.62]$ \\
1.2--1.8 & $1.98 \pm 0.04\,[0.05]$ & $1.99 \pm 0.04\,[0.05]$ & $+0.01 \pm 0.03\,[0.03]$ & $+0.37\,[+0.31]$ \\
\bottomrule
\end{tabular}
}
\end{table}

\subsection{Compatibility of the data sets with the global fit}
\label{sec:global_compatibility}

\begin{figure*}[htbp]
 \centering
 \includegraphics[width=0.98\textwidth]{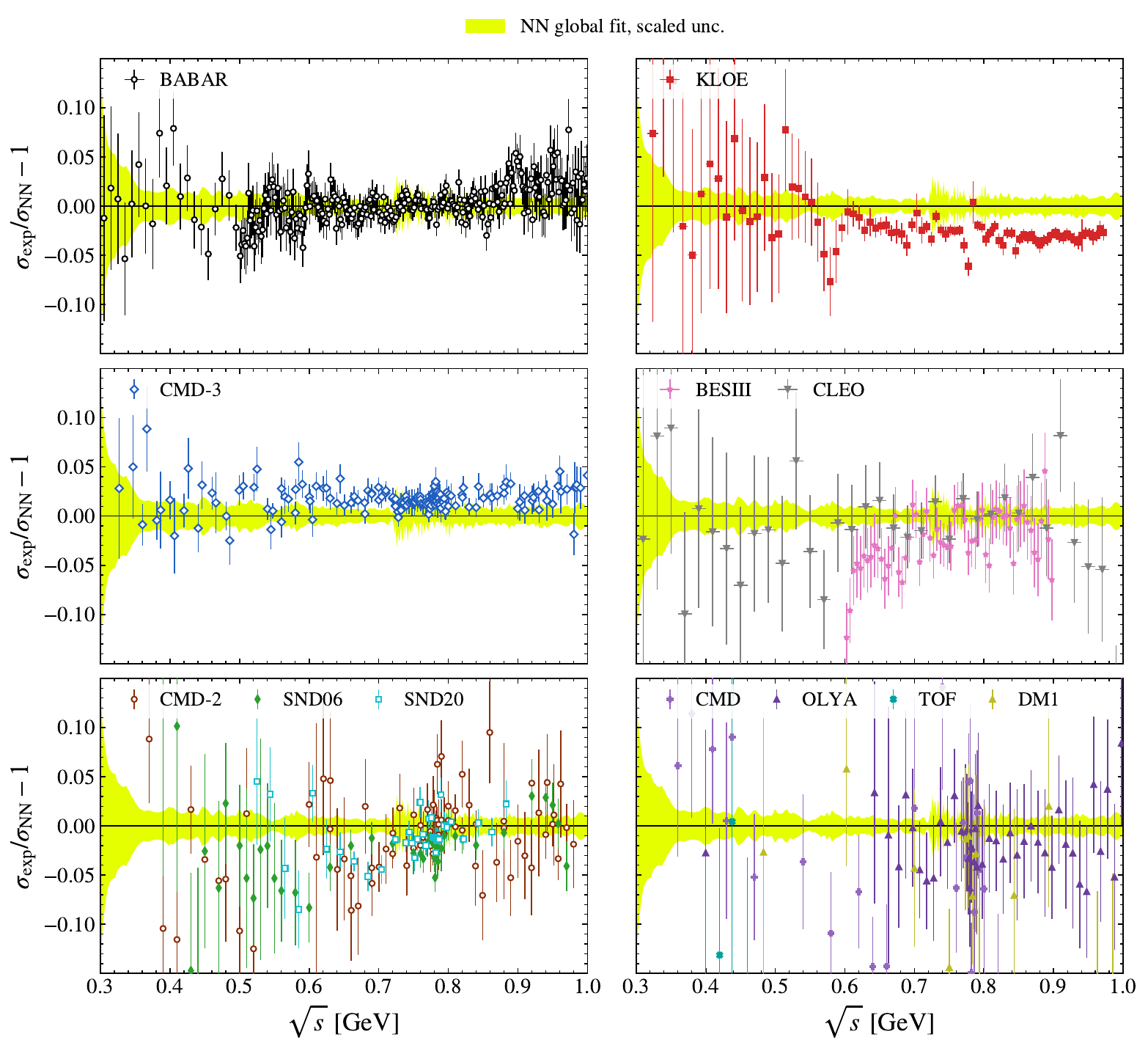}
 \caption{Relative difference between the measured cross-sections, with the data grouped by experiment, and the global NN fit~(trained through the full-covariance stage), displayed in the region between 0.3 and 1.0\,GeV. Binned measurements are compared with the bin-averaged NN and scan measurements with the NN at the measured energy. The error bars are the total diagonal uncertainties of the data. The band is the uncertainty of the global fit, including the local scale factors.}
 \label{fig:ratio_global}
\end{figure*}

Figure~\ref{fig:ratio_global} shows the relative difference between every measurement, with the data sets grouped by experiment, and the global NN trained through the full-covariance stage. 
For binned measurements the reference is the bin-averaged NN of Eq.~\eqref{eq:bin_average}; for scan measurements it is the NN at the measured energy. 
The band is the uncertainty of the global fit, including the local scaling introduced in Section~\ref{sec:tensions_treatment}.

In the dominant $\rho$ region the data sets separate into coherent groups. 
Between 0.6 and 0.9\,GeV, the weighted average of the residual with respect to the global fit is $+1.6\%$ for CMD-3, $0.0\%$ for BABAR, $-0.7\%$ for CMD-2, $-1.3\%$ for SND 2020, $-2.2\%$ for SND 2006, $-2.4\%$ for BESIII and $-2.8\%$ for KLOE. 
The offsets are much larger than the statistical scatter of the points and correspond mainly to differences in the overall normalisation of the measurements, with also some local shape differences. 
The global fit lies between the two most discrepant data sets, CMD-3 and KLOE, and close to BABAR. 
A visible energy-dependent pattern remains for BABAR, whose ratio to the global fit rises by about 3\% between 0.85 and 1.0\,GeV, and for BESIII, which lies about 5\% below the fit near 0.6\,GeV and approaches it towards 0.9\,GeV.

\section{Combination: local BLUE of single-experiment fits}
\label{sec:blue}

The global fit determines one function from all data simultaneously. 
An alternative, closer to the spline-based data combination method employed in Refs.~\cite{Davier:2010fmf,Davier:2010rnx,Davier:2010nc,Davier:2017zfy,Davier:2019can,Davier:2023fpl}, is to combine bin-by-bin the single-experiment NN fits of Section~\ref{sec:fits_per_experiment}, employing the Best Linear Unbiased Estimator (BLUE)~\cite{Valassi:2003mu, Pinto:2023yob}. 
The two approaches use the same input data and covariance, but differ in how the information of different experiments is merged, so their comparison is interesting from the perspective of the combination procedures themselves. 
The method presented here shows that NN fits can serve as inputs to a BLUE combination, with a local treatment of tensions among the experiments.

\subsection{Method}
\label{sec:blue_method}

All 13 single-experiment fits are evaluated in a common series of fine bins (with widths of 1\,MeV), between 0.3 and 1.8\,GeV. 
At each bin centre $E_k$, only the experiments whose measurements cover $E_k$ are active. 
With $x_k$ the vector of the $n_k$ active nominal NN predictions and $V_k$ their covariance, the local BLUE is
\begin{equation}
 \hat\sigma(E_k)=w_k^T x_k,\qquad {\rm with~the~weights }~ w_k=\frac{V_k^{-1}\mathbf{1}}{\mathbf{1}^TV_k^{-1}\mathbf{1}},
 \label{eq:local_blue}
\end{equation}
where $\mathbf{1}$ is a vector of unit entries. 
The covariance $V_k$ is computed from the NN replicas. 
Since the data replicas are indexed consistently across experiments, NN replicas with the same index are trained on the same draw of the input covariance for every data set. 
The cross-experiment blocks of $V_k$ include therefore the correlations of the input compilation. 
The covariance between any two bins of the combined spectrum is obtained by propagating the full NN-replica covariance, convoluted with the local combination weights. 
The combined $a_\mu^{\pi\pi,\text{LO}}$ is the integral of $\hat\sigma(E)$ with the kernel of Eq.~\eqref{eq:amu_dispersion}, and its uncertainty is propagated with the same integration weights. 
The correlation matrices of the combined spectrum are shown in Fig.~\ref{fig:corr_blue} (\ref{app:correlations}).

\subsection{Treatment of local tensions among input datasets}
\label{sec:tensions_treatment}

The global fit is optimised to find one curve that passes as close as possible to all data points in order to minimise the loss function. 
However, some experiments are in tension at the level of $\approx 3-5$ standard deviations~\cite{Davier:2023fpl}, and such inconsistencies limit the precision of the combination in the dominant $\pi^+\pi^-$ channel.
To account for them, the compatibility of the active inputs is tested locally with
\begin{equation}
 \chi^2_k=(x_k-\hat\sigma(E_k)\mathbf{1})^TV_k^{-1}(x_k-\hat\sigma(E_k)\mathbf{1}),\qquad \nu_k=n_k-1,
 \label{eq:local_chi2}
\end{equation}
and, following the PDG prescription~\cite{ParticleDataGroup:2026mpi}, the covariance of the combined spectrum is rescaled as $C^{\rm scaled}_{kl}=S_kS_lC_{kl}$, with $S_k=\max(1,\sqrt{\chi^2_k/\nu_k})$. 
The nominal values of the combined spectrum are unchanged in this procedure. 
The same local scale factors are applied to the NN-replica fluctuations of the global fit, so that both combinations are compared with a common treatment of the observed experimental tensions. 

A method allowing to account for the coherent tensions among experiments is discussed in Section~\ref{sec:results_leaveout}.

\subsection{Results of the local combination}
\label{sec:blue_results}

\begin{figure*}[htbp]
 \centering
 \includegraphics[width=\textwidth]{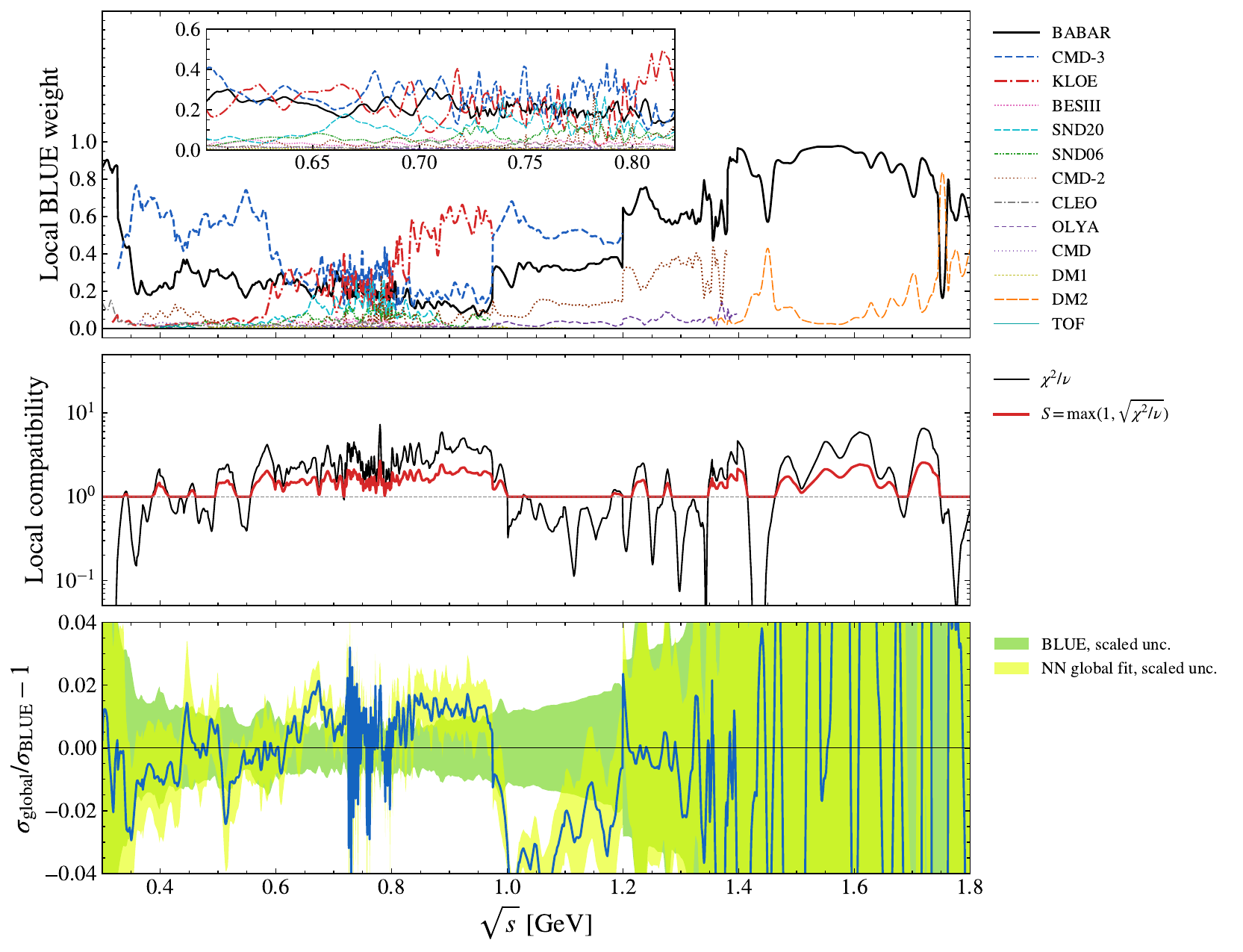}
 \caption{Local BLUE combination of the 13 single-experiment NN fits in bins of 1\,MeV. Top: local BLUE weights of the experiments. Middle: local $\chi^2/\nu$ of the active inputs and the corresponding scale factor $S$. Bottom: global NN fit~(trained through the full-covariance stage) relative to the local BLUE, with the scaled uncertainties for both combinations.}
 \label{fig:blue_diagnostics}
\end{figure*}

Figure~\ref{fig:blue_diagnostics} summarises the local combination. 
The weights of Eq.~\eqref{eq:local_blue} are determined from the covariance of the NN fits in each of the fine common bins. 
This choice does not explicitly compensate for the differences among the inputs in terms of point-spacing and bin sizes. 
Bin-wise weights can therefore ``penalise'' some measurements for their choice of binning or point-spacing. 
Established combinations avoid this by employing in the determination of the weights an intermediate-step with wider averaging regions, which contain at least one full bin of every binned measurement, followed by interpolations used to fill the fine bins within which the weights are derived~\cite{Davier:2010rnx}. 
A bin-aware weighting of this kind is expected to enhance somewhat the weights of measurements with fine bins or point-spacing.
However, for flexible NN parametrisations this effect is expected to be weaker compared to spline-based interpolations, and its implementation with NN inputs is left for future work. 
The weights from Fig.~\ref{fig:blue_diagnostics} follow the precision and the energy coverage of the inputs. 
CMD-3 carries about half of the weight below 0.6\,GeV and between 1.0 and 1.2\,GeV, and KLOE about 45\% between 0.82 and 1.0\,GeV. 
In the $\rho$ region, between 0.6 and 0.82\,GeV, CMD-3, KLOE and BABAR have comparable average weights of around 27, 23 and 22\%, followed by SND20 (11\%) and SND06 (7\%). 
Above 1.2\,GeV, where the CMD-3 data end, BABAR dominates. 
The step at 1.2\,GeV in $\chi^2_k/\nu_k$ and in the uncertainty is a direct consequence of the end of the CMD-3 coverage.

The local compatibility is poor across the whole $\rho$ region. 
Between 0.6 and 0.9\,GeV the scale factor exceeds unity in 99\% of the energy range, with a median $\chi^2/\nu$ of 2.5, a mean scale factor of 1.6 and a maximum of 2.7, reached in the $\rho-\omega$ interference region at 0.78\,GeV. 
Over the full integration range, 62\% of the averaging bins have rescaled uncertainties. 
The tension is therefore not localised in a narrow structure, but extends over the energy range that provides about 73\% of the integral, in agreement with the normalisation offsets observed in Fig.~\ref{fig:ratio_global}.

\begin{figure*}[htbp]
 \centering
 \includegraphics[width=0.98\textwidth]{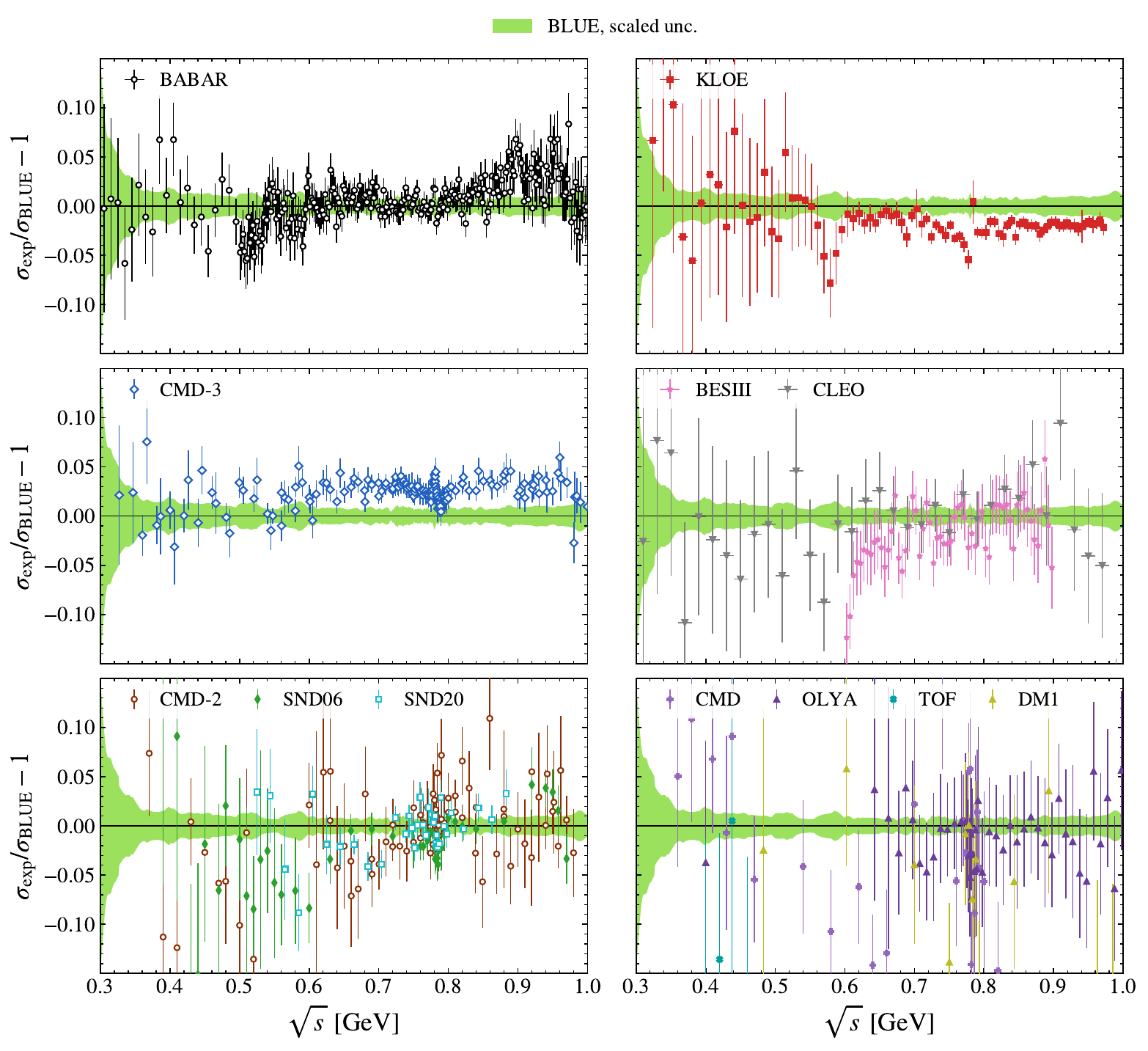}
 \caption{Relative difference between the measured cross-sections and the local BLUE combination between 0.3 and 1.0\,GeV. Binned measurements are compared with the BLUE averaged over the bin and scan measurements with its value at the measured energy. The error bars are the total diagonal uncertainties of the data. The band is the BLUE uncertainty after applying the local scale factors.}
 \label{fig:ratio_blue}
\end{figure*}

The data are compared with the BLUE combination in Fig.~\ref{fig:ratio_blue}. 
The pattern is similar to that of the global fit: the ordering of the data sets is the same, while the mean offsets between 0.6 and 0.9\,GeV are shifted by $+0.6$ to $+1.0\%$ with respect to those of 
Section~\ref{sec:global_compatibility}, since in this region the BLUE lies about $0.6\%$ below the global fit trained through the full-covariance stage. 
Both combinations therefore lead to the same picture of the experimental tensions. 
Their difference, shown in the bottom panel of Fig.~\ref{fig:blue_diagnostics}, is of order $1-2\%$ between 0.65 and 1\,GeV, comparable with the scaled uncertainties. 
Between 1.0 and 1.2\,GeV, the global fit lies mostly below the BLUE, by up to about 5\%. 
Above 1.2\,GeV it oscillates by several percent around the BLUE, inside its own uncertainty band. 
In these regions above 1\,GeV the data are sparse and the cross-section drops, so the contribution to $a_\mu$ is small. 
The high-mass behaviour of the global fit, as well as the NN fits of individual experiments employed in the BLUE approach, can nevertheless benefit from further regularisation studies foreseen in the future.

\section[Results for the LO contribution to the muon g-2]{Results for $a_\mu^{\pi\pi,\text{LO}}$}
\label{sec:results}

\subsection{Global fit and BLUE combination}
\label{sec:results_amu}

\begin{figure*}[htbp]
 \centering
 \includegraphics[width=\textwidth]{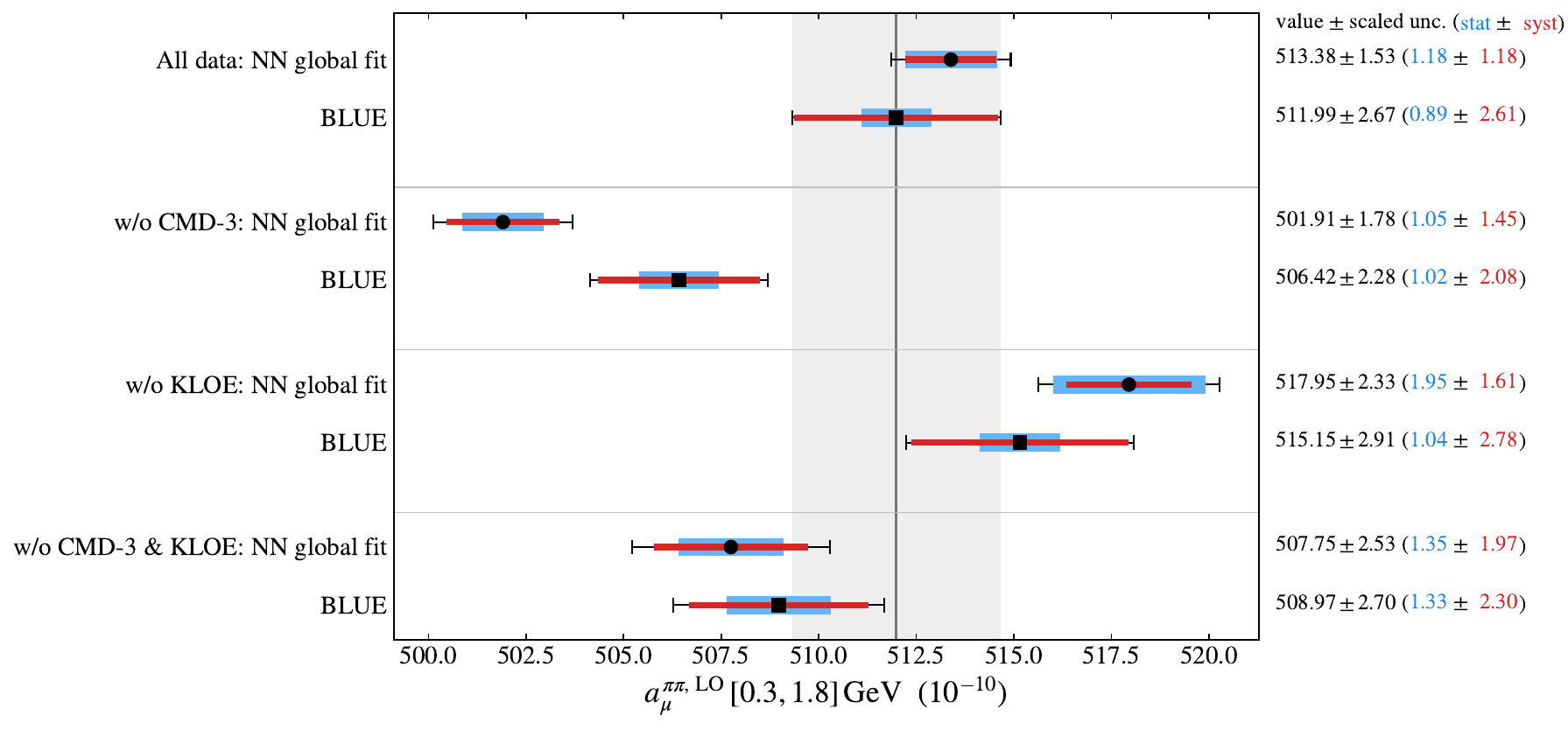}
 \caption{$a_\mu^{\pi\pi,\text{LO}}$ integrals with scaled uncertainties, for the energy range between 0.3 and 1.8\,GeV, for the NN global fit (circles) and the BLUE combination~(squares), with all data and with CMD-3, KLOE, or both removed. Black: total uncertainty; blue: statistical; red: systematic component. Grey band: BLUE with all data.}
 \label{fig:amu_summary}
\end{figure*}

Table~\ref{tab:combined_amu} gives $a_\mu^{\pi\pi,\text{LO}}$ integrals evaluated between 0.3 and 1.8\,GeV for both the global NN fit~(trained through the full-covariance stage) and the BLUE combination, while Fig.~\ref{fig:amu_summary} shows the corresponding results with scaled uncertainties and their statistical and systematic components, discussed in Section~\ref{sec:stat_syst}. 
With all data sets, the global fit gives $(513.38\pm1.04)\times10^{-10}$ and the local BLUE $(511.99\pm1.84)\times10^{-10}$. 
The difference between the BLUE and the global fit, $(-1.40\pm1.72)\times10^{-10}$, is evaluated with the 1000 paired NN replicas of the two methods and corresponds to $0.8$ standard deviations, or $0.6$ standard deviations with the scaled uncertainties. 
The scaling increases the uncertainties by factors of 1.47 for the global fit and 1.45 for the BLUE, to $1.53$ and $2.67\times10^{-10}$ respectively. 
At this level, the uncertainty of the combination evaluated by propagating the experimental uncertainties is hence strongly impacted by the tensions among the inputs.

\begin{table}[htpb]
\caption{Combined $a_\mu^{\pi\pi, \text{LO}}$ integrals for the energy range between 0.3 and 1.8\,GeV, in units of $10^{-10}$, for the NN global fit and for the local BLUE combination of the single-experiment NN fits, with all data and with CMD-3, KLOE, or both removed~(see text). Each entry gives the nominal value with the propagated uncertainty and, in brackets, the uncertainty after the local scaling. All uncertainties are obtained with 1000 NN replicas.}
\label{tab:combined_amu}
\resizebox{\columnwidth}{!}{%
\begin{tabular}{l c c}
\toprule
Data sets & NN global fit & BLUE \\
\midrule
All & $513.38 \pm 1.04\,[1.53]$ & $511.99 \pm 1.84\,[2.67]$ \\
w/o CMD-3 & $501.91 \pm 1.53\,[1.78]$ & $506.42 \pm 1.97\,[2.28]$ \\
w/o KLOE & $517.95 \pm 1.71\,[2.33]$ & $515.15 \pm 2.18\,[2.91]$ \\
w/o CMD-3 \& KLOE & $507.75 \pm 2.25\,[2.53]$ & $508.97 \pm 2.42\,[2.70]$ \\
\bottomrule
\end{tabular}
}
\end{table}

\subsection{Impact of CMD-3 and KLOE}
\label{sec:results_leaveout}

\begin{figure*}[htbp]
 \centering
 \includegraphics[width=0.92\textwidth]{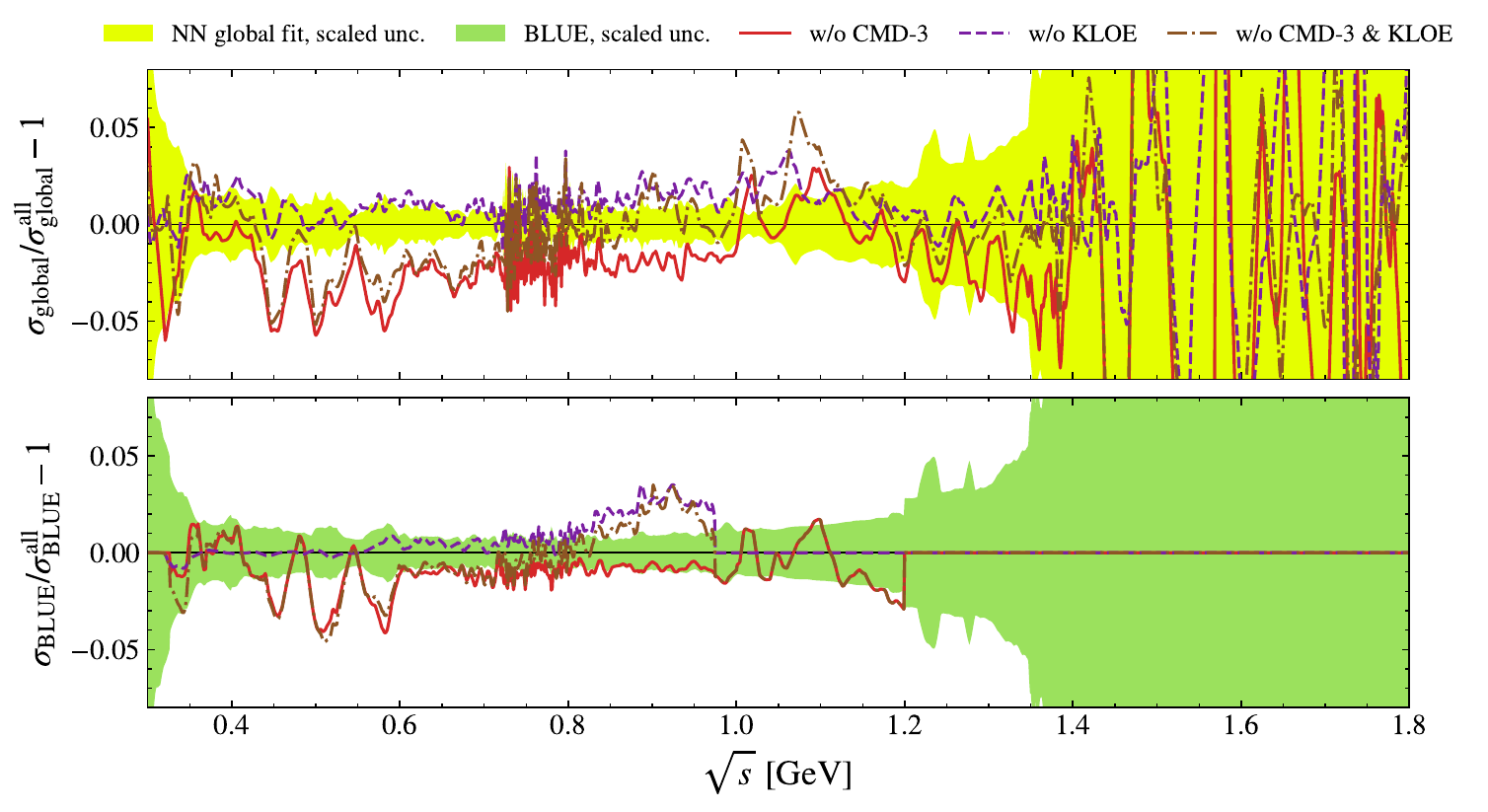}
 \caption{Combined cross-section without CMD-3 (solid), without KLOE (dashed), and without both (dash-dotted), relative to the combination with all data sets, for the NN global fit trained through the full-covariance stage~(top) and the local BLUE (bottom). The bands show the scaled uncertainty of the combination with all data sets.}
 \label{fig:leaveout_curves}
\end{figure*}

The coherent tensions among the most extreme precise measurements are further studied following the approach introduced in Ref.~\cite{Davier:2019can}, repeating both combinations either without CMD-3, without KLOE, or without both. 
The corresponding spectra, relative to the combinations with all data sets, are shown in Fig.~\ref{fig:leaveout_curves}. 
Removing CMD-3 lowers the cross-section over most of the range below 1\,GeV, by about 2\% for the global fit and about 1\% for the BLUE. 
Removing KLOE raises it by up to 3\% above 0.8\,GeV, where KLOE data are most precise. 
Removing both gives an intermediate result, dominated by BABAR and the older scan experiments.

The leave-out shifts of $a_\mu^{\pi\pi,\text{LO}}$ are large compared with the uncertainties of the combinations~(see Table~\ref{tab:combined_amu}). 
Without CMD-3, the result decreases by $11.5\times10^{-10}$ for the global fit and by $5.6\times10^{-10}$ for the BLUE. 
Without KLOE, it increases by $4.6$ and $3.2\times10^{-10}$ respectively. 
These shifts are larger than the scaled uncertainties of the nominal combinations, confirming that the local scaling accounts for the local scatter of the inputs, but not for the coherent shifts among the data sets entering the combination.

The two methods agree within their uncertainties when CMD-3 is kept, and when both CMD-3 and KLOE are removed. 
The largest difference appears when only CMD-3 is removed, $(4.5\pm1.3)\times10^{-10}$ between the BLUE and the global fit, from the 1000 paired NN replicas: the global fit moves further than the BLUE. 
In the global fit, removing one experiment changes the fitted shape everywhere through the full covariance, including the cross-experiment correlations and the reweighted systematic covariance of the remaining data. 
In the local BLUE, the change is confined to the energies covered by the removed experiment. 
The spread between the two methods in the leave-out configurations, therefore, indicates how sensitive the combined result is to the combination procedure in the presence of inconsistent inputs.
It is also worth noting that, with all data sets, the result of the global NN fit trained at the diagonal stage is closer to the BLUE combination, compared to the outcome of the full-covariance NN training.
This again reflects the relevance of the different treatment of long-range correlations in these methods, and of the different degrees of sensitivity to the uncertainties on uncertainties and on correlations, as discussed e.g.\, in Refs.~\cite{Davier:2019can,Aoyama:2020ynm}.

\subsection{Statistical and systematic uncertainty components}
\label{sec:stat_syst}

The data replicas used so far are generated from the total covariance of each experiment. 
To separate the statistical and systematic uncertainty components, all fits were repeated on data replicas generated from either the statistical covariance only or from the systematic covariance respectively. 
The nominal fits and the covariance entering the loss function are identical in the three cases; only the data replicas, and therefore the NN replicas, change. 
For the global fit, the RMS of the NN-replica integrals gives the two components directly. 
For the BLUE combination, the local weights obtained from the total-uncertainty NN replicas are applied to the NN replicas trained on the statistical and on the systematic data replicas, while the RMS of the combined integrals gives the two uncertainty components.

\begin{table}[htpb]
\caption{Statistical and systematic components of the $a_\mu^{\pi\pi,\text{LO}}$ integrals in the energy range between 0.3 and 1.8\,GeV, expressed in units of $10^{-10}$, for the single-experiment fits and for the combinations with all data and with CMD-3, KLOE, or both removed. ``Total'' is obtained from NN replicas trained on data replicas of the total covariance. The ``stat'' and ``syst'' components are obtained from NN replicas trained on data replicas of the statistical and systematic covariances respectively, while ``stat$\,\oplus\,$syst'' is their sum in quadrature. For the BLUE combination, the uncertainty components are obtained with the same weights as the total. For the combinations, values in brackets include the local uncertainty scaling, with the same scale factors for the total and its sub-components. For the single-experiment fits, the data-integration uncertainty values in parentheses are computed with 10\,000 data replicas. All entries are obtained with 1000 NN replicas.}
\label{tab:stat_syst}
\resizebox{\columnwidth}{!}{%
\begin{tabular}{l c c c c}
\toprule
Fit & Total & stat & syst & stat$\,\oplus\,$syst \\
\midrule
\multicolumn{5}{l}{\itshape Single-experiment fits: NN (data)}\\
BABAR & $3.87\,(3.80)$ & $2.30\,(2.22)$ & $3.21\,(3.11)$ & $3.95\,(3.82)$ \\
CMD-3 & $4.20\,(4.24)$ & $0.58\,(0.52)$ & $4.31\,(4.17)$ & $4.35\,(4.21)$ \\
KLOE & $5.21\,(5.11)$ & --- & $5.20\,(5.18)$ & $5.20\,(5.18)$ \\
BESIII & $3.68\,(3.60)$ & $1.49\,(1.49)$ & $3.30\,(3.39)$ & $3.62\,(3.70)$ \\
CMD-2 & $4.61\,(4.34)$ & $3.14\,(3.12)$ & $2.99\,(3.01)$ & $4.34\,(4.33)$ \\
SND 2006 & $6.56\,(6.68)$ & $2.66\,(2.50)$ & $6.19\,(6.21)$ & $6.74\,(6.69)$ \\
SND 2020 & $3.60\,(3.62)$ & $1.41\,(1.41)$ & $3.35\,(3.32)$ & $3.63\,(3.61)$ \\
CLEO & $8.26\,(8.38)$ & $3.69\,(3.60)$ & $7.54\,(7.55)$ & $8.39\,(8.36)$ \\
\midrule
\multicolumn{5}{l}{\itshape All data}\\
NN global fit & $1.04\,[1.53]$ & $0.81\,[1.18]$ & $0.78\,[1.18]$ & $1.13\,[1.66]$ \\
BLUE & $1.84\,[2.67]$ & $0.63\,[0.89]$ & $1.79\,[2.61]$ & $1.90\,[2.76]$ \\
\multicolumn{5}{l}{\itshape w/o CMD-3}\\
NN global fit & $1.53\,[1.78]$ & $0.92\,[1.05]$ & $1.23\,[1.45]$ & $1.54\,[1.79]$ \\
BLUE & $1.97\,[2.28]$ & $0.90\,[1.02]$ & $1.79\,[2.08]$ & $2.00\,[2.32]$ \\
\multicolumn{5}{l}{\itshape w/o KLOE}\\
NN global fit & $1.71\,[2.33]$ & $1.43\,[1.95]$ & $1.18\,[1.61]$ & $1.86\,[2.53]$ \\
BLUE & $2.18\,[2.91]$ & $0.77\,[1.04]$ & $2.08\,[2.78]$ & $2.22\,[2.97]$ \\
\multicolumn{5}{l}{\itshape w/o CMD-3 \& KLOE}\\
NN global fit & $2.25\,[2.53]$ & $1.21\,[1.35]$ & $1.75\,[1.97]$ & $2.13\,[2.39]$ \\
BLUE & $2.42\,[2.70]$ & $1.18\,[1.33]$ & $2.05\,[2.30]$ & $2.37\,[2.66]$ \\
\bottomrule
\end{tabular}
}
\end{table}

\begin{figure*}[htbp]
 \centering
 \includegraphics[width=0.92\textwidth]{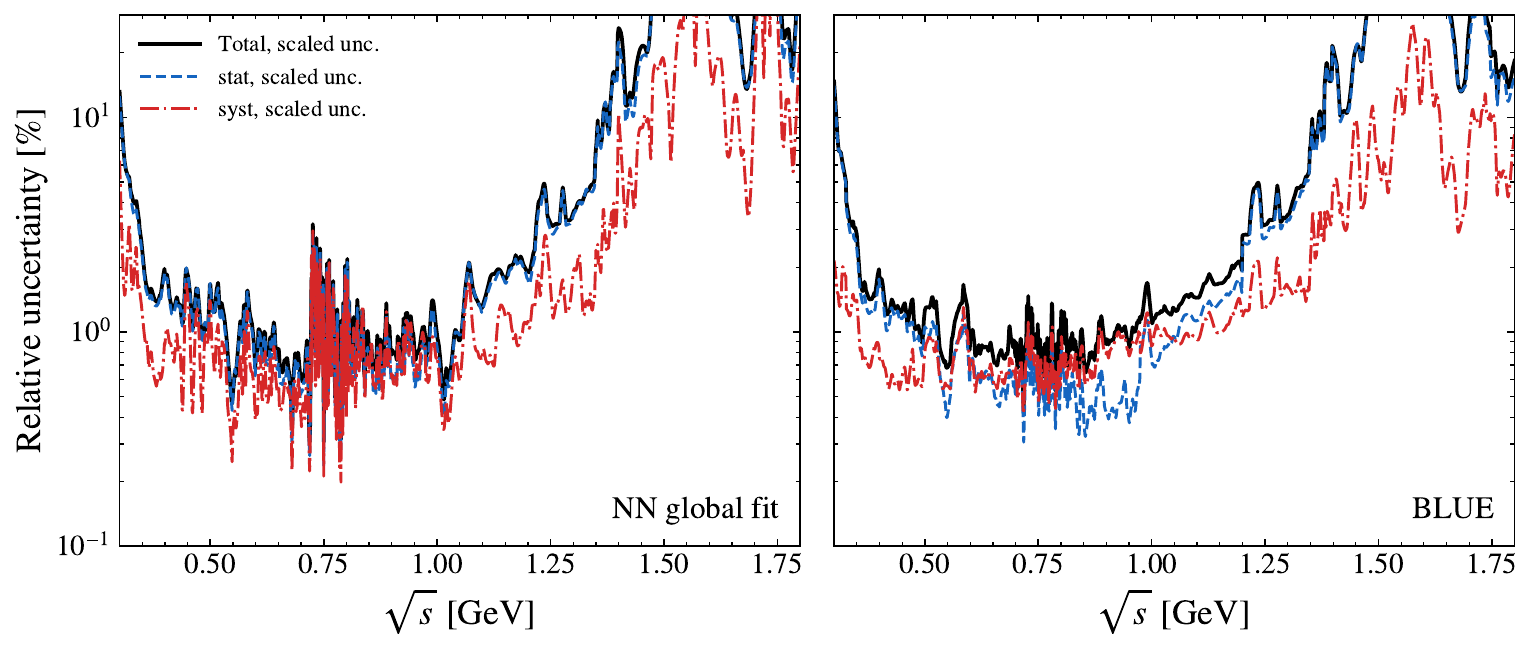}
 \caption{Relative uncertainty of the combined cross-section as a function of energy for the NN global fit trained through the full-covariance stage~(left) and the local BLUE (right), after the local scaling: total uncertainty from NN replicas trained on data replicas of the total covariance (black, solid), and statistical (blue, dashed) and systematic (red, dash-dotted) components from NN replicas trained on data replicas of the corresponding covariances. The total and the components use 1000 NN replicas each.}
 \label{fig:uncertainty_breakdown}
\end{figure*}

The results for the $a_\mu^{\pi\pi,\text{LO}}$ integrals are given in Table~\ref{tab:stat_syst}, while the energy-dependent uncertainties of the combined spectra are displayed in Fig.~\ref{fig:uncertainty_breakdown}. 
The purpose of this decomposition is to show that the uncertainty propagation is internally consistent: the components obtained from NN replicas trained on statistical and systematic data replicas must add up, in quadrature, to the uncertainty obtained from data replicas of the total covariance. 
In the case of little contributions from the stochastic noise of the NN training itself, this closure is only expected within the statistical precision of the NN-replica ensembles. The total, statistical and systematic NN replicas are three independent ensembles of 1000, each giving an uncertainty known to $\pm2.2\%$, so the ratio $(\text{stat}\oplus\text{syst})/\text{total}$ fluctuates by about $\pm3\%$. 
The same limitation applies to the data replicas themselves: for the 1000 data replicas used in the fits, this ratio of the data integrals ranges from 0.95 to 1.03 across the experiments, with an RMS deviation from unity of about $2.6\%$, which decreases to $1.0\%$ when all 10\,000 data replicas are used.

For the single-experiment fits, the $(\text{stat}\oplus\text{syst})/\text{total}$ uncertainty ratio lies between 0.94 and 1.04, with a spread of the deviations from unity of the size of the expected precision. 
The two largest deviations, 0.94 for CMD-2 and 1.04 for CMD-3, are also present in the data replicas these fits were trained on, 0.95 and 1.03. 
The NN follows closely the data replicas it was trained on and reproduces the ratio of its own data replicas within 2\% for all data sets; the residual difference is therefore the reflection of a stochastic fluctuation of the data-replica samples themselves. 
The components themselves agree with those of the data integrals within 7\% for all data sets, the only larger relative deviation being the small statistical component of CMD-3, $0.58$ compared with $0.52\times10^{-10}$. 
For BABAR, the data components reproduce the published values, $2.22$ (stat) and $3.11\times10^{-10}$ (syst)~\cite{BaBar:2012bdw}. With 1000 NN replicas, the NN reproduces the total uncertainty of the data integral within $3.5\%$ for twelve of the thirteen data sets, the exception being CMD-2, which is $6\%$ high. 
The KLOE measurements enter through their combined covariance eigenvectors, which do not separate the statistical part, so the full KLOE uncertainty appears as systematic.

For the global fit, the two components are of similar size, $0.81$ and $0.78\times10^{-10}$. 
Their sum in quadrature, $1.13\times10^{-10}$, exceeds the total-covariance result, $1.04\times10^{-10}$, by 8\%. 
The closure of the combinations is more demanding than that of the single fits, because it also depends on how the tensions between the inputs and, for the BLUE, the weights are treated. 
The BLUE weights are computed from a covariance matrix that is itself estimated from the NN replicas, with cross-experiment blocks obtained from NN replicas paired by their data replica. 
The sampled correlations between the integrals of different experiments fluctuate by about $1/\sqrt{N}$, whereas the correlations of the input covariance between different experiments are relatively small here~(about $0.02$); weights that minimise the variance computed with such an estimate are sensitive to these fluctuations, while the ``stat$\,\oplus\,$syst'' variance is subject to different fluctuations. 
With 1000 NN replicas this effect is small: the total-covariance BLUE uncertainty, $1.84\times10^{-10}$, agrees within 3\% with the sum in quadrature of its two sub-components, $1.90\times10^{-10}$, a level of agreement also observed for the three BLUE leave-out studies. 
For the three global-fit leave-outs, the $(\text{stat}\oplus\text{syst})/\text{total}$ uncertainty ratio lies between 0.95 and 1.09. 
The sampling part of these deviations decreases as $1/\sqrt{N}$ and can be reduced with a larger number of NN replicas, at the cost of more computing resources. 
A second contribution does not decrease with $N$: each NN replica carries a training noise, from the random initialisation and the minimisation, that is independent of the data replica. 
It enters each of the three ensembles, such that it impacts twice the stat$\,\oplus\,$syst evaluation and once the total, which gives a small positive excess for the former, even when employing a large number of NN replicas. 
For the single-experiment fits, the paired NN--data differences limit this effect to below 2\%. For the global fit, the tensions between the data sets also enter the training and deserve dedicated attention; reducing the training noise through improvements of the architecture and of the minimisation, and a dedicated treatment of these tensions in the training, are natural directions for future work. 
As a first result, the separation into statistical and systematic components closes well, within the precision of the NN-replica ensembles for the single-experiment fits and the BLUE, and within 9\% for the global fit and its leave-outs. 
The method therefore provides a reliable decomposition of the uncertainty into its components, and a reduction of the training noise through improvements of the architecture shall further improve the closure. 

The same procedure can be applied for individual systematic sources, to evaluate the contributions of the corresponding uncertainty components in an analysis, as described in Ref.~\cite{Pinto:2023yob}.
Doing so gives access to the correlations among hadronic channels: sources common to several final states, as e.g.\, the luminosity, radiative corrections or the vacuum-polarisation, are typically correlated among different channels. 
Generating data replicas of all channels with a common fluctuation of each such source allows to propagate these correlations to the sum of the channel contributions to quantities of interest. 
Indeed, these inter-channel correlations, accounted for in the dispersive integrals and R-ratio evaluations performed in Refs.~\cite{Davier:2010nc,Davier:2017zfy,Davier:2019can}, do yield a necessary enhancement of the propagated uncertainties, compared to approaches that would ignore the existence of such correlations.

\section{Conclusion}
\label{sec:conclusion}

We have presented a neural-network description of the $e^+e^-\to\pi^+\pi^-$ cross-section driven by the data, where no physics model constraint is imposed.
Binned and energy-scan measurements are compared with the NN averaged over each bin or evaluated at each point, and their full covariance information is accounted for in the procedure. 
The closure programme, based on a known truth, shows that the NN-based combination procedures do not introduce a bias and that the uncertainties obtained from NN replicas trained on data replicas are statistically meaningful. 
The method can therefore provide both the nominal value and the uncertainty of the combined cross-section and of its dispersive integrals.

The same network architecture allows to describe individual data sets and all measurements in a global fit. 
The single-experiment fits are continuous curves with propagated uncertainties, which makes them natural inputs to weighted-average combinations such as the BLUE. 
Both combination approaches give consistent results and expose the same tensions between the data sets, which can be accounted for by a local rescaling of the uncertainties, leading to more conservative results. 
Furthermore, coherent tensions among input measurements, covering relatively wide energy ranges, are accounted for by performing alternative combinations employing subsets of inputs.

The replica-based approach also provides an uncertainty decomposition into sub-components: NN replicas trained on data replicas of individual covariance components separate the statistical and systematic contributions consistently with the total uncertainty.
The same procedure naturally extends to individual sources of systematic uncertainty, allowing to account for correlations among different hadronic channels. 
Improvements of the architecture and of the minimisation procedure are still possible,  in order to further reduce the training noise of individual fits, while also enabling a faster production of NN replicas.
The methods described in this paper are suitable for precision combinations of hadronic cross-section data in view of their use for phenomenological studies.

\subsection*{Acknowledgments}

We thank Anja BUTTER for interesting discussions on the machine-learning aspects of this work. 
We acknowledge the fruitful collaboration and useful discussions with Michel DAVIER, Andreas HOECKER, Anne-Marie LUTZ, Leonard POLAT, Zhiqing ZHANG, and with the BMW lattice QCD collaboration.
We gratefully acknowledge the continuous support from LPNHE, CNRS/IN2P3, Sorbonne Université and Université de Paris Cité. 
This project has received funding from the European Research Council (ERC) under the European Union's Horizon Europe research and innovation programme (Grant agreement No.~101142600)
and from the French National Research Agency under contract ANR-22-CE31-0011.

\clearpage

\appendix
\addtocontents{toc}{\protect\appendixtocnumber}
\section{Level-0 closure of single-experiment fits}
\label{app:closure_single}

\begin{figure*}[htbp]
    \centering
    \subfloat[BABAR, $0.30-3.00$\,GeV.]{\includegraphics[width=0.5\linewidth]{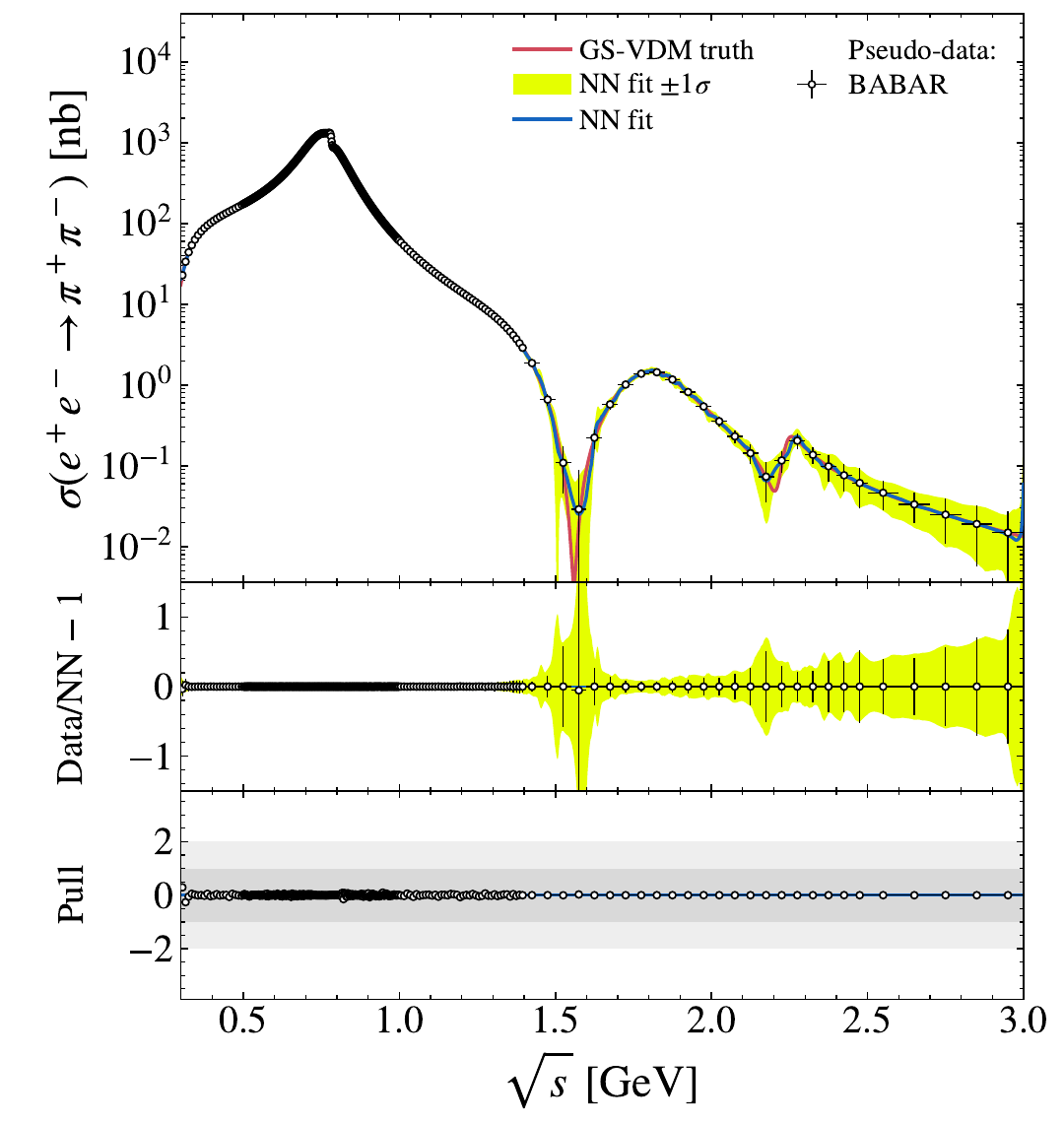}}
    \subfloat[CMD-3, $0.33-1.20$\,GeV.]{\includegraphics[width=0.5\linewidth]{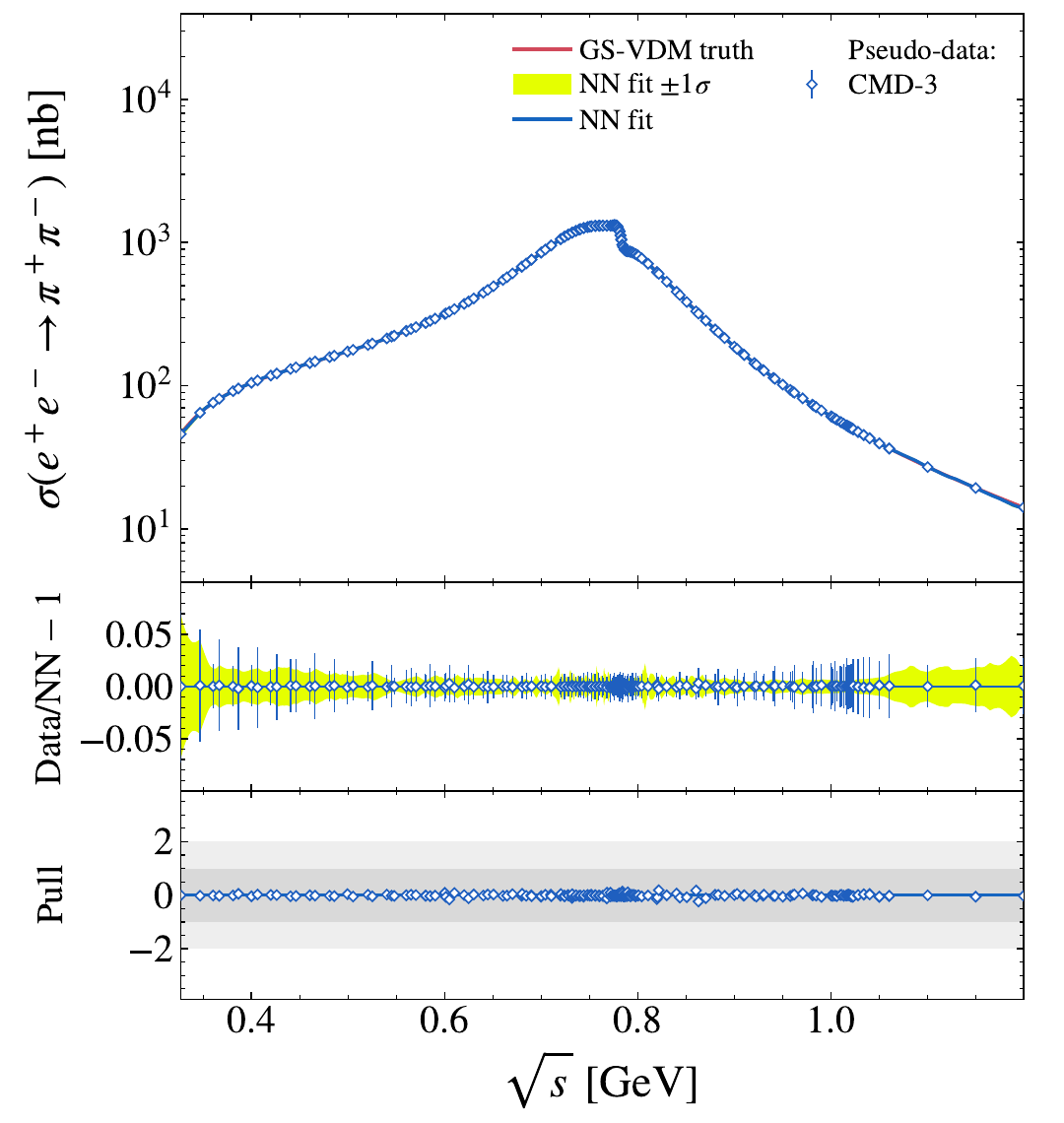}}\\
    \subfloat[KLOE, $0.32-0.97$\,GeV.]{\includegraphics[width=0.5\linewidth]{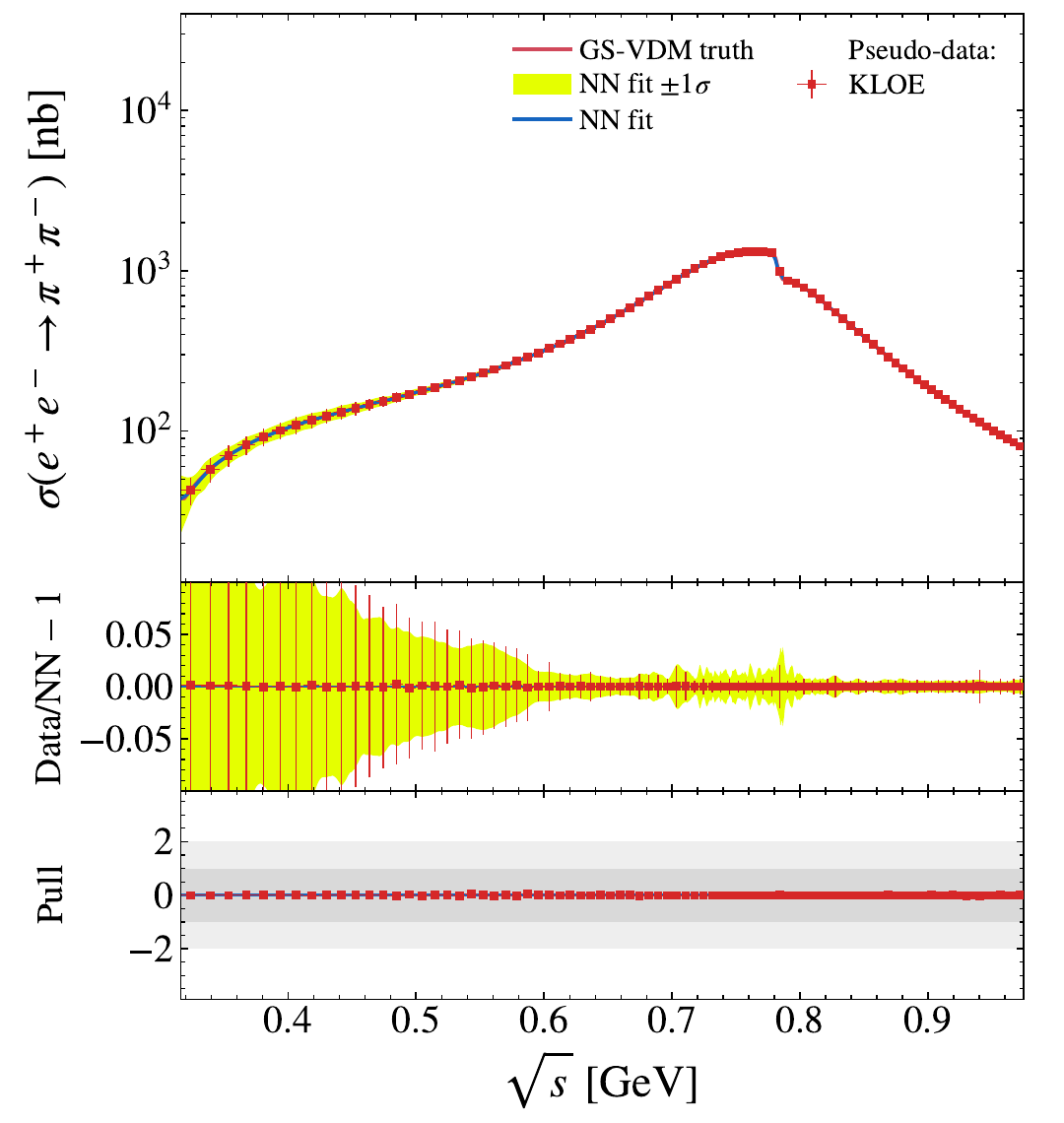}}
    \subfloat[SND20, $0.53-0.88$\,GeV.]{\includegraphics[width=0.5\linewidth]{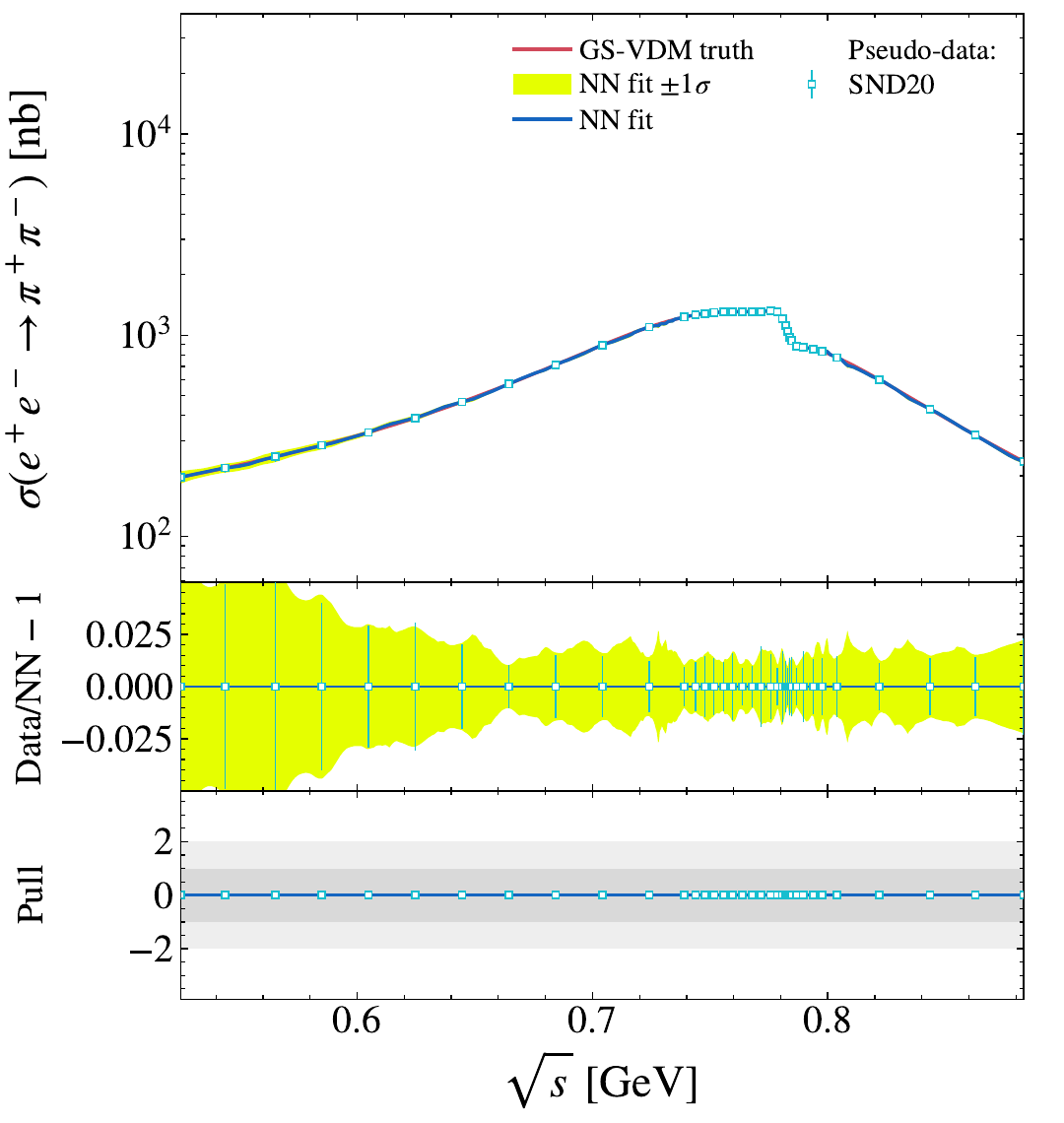}}
    \caption{Level-0 closure of the single-experiment fits to BABAR, CMD-3, KLOE and SND20, over the energy range of each data set, with the same panels and conventions as in Fig.~\ref{fig:level0_global}. The pseudo-data are the GS--VDM truth averaged over every bin, or evaluated at every point, of the data set.}
    \label{fig:level0_single}
\end{figure*}

Figure~\ref{fig:level0_single} shows the Level-0 closure of the single-experiment fits to BABAR, CMD-3, KLOE and SND20, with the same panels and conventions as the global fit of Fig.~\ref{fig:level0_global}. 
The pseudo-data are the GS--VDM truth averaged over every bin, or evaluated at every point, of each data set. 
In all four cases the NN reproduces the pseudo-data well within their uncertainties, with pulls below $0.3$\,.
The corresponding $a_\mu^{\pi\pi,\mathrm{LO}}$ integrals are compared with the truth in panels (c) and (d) of Fig.~\ref{fig:level0_amu}.

\section{Correlation matrices}
\label{app:correlations}

\begin{figure*}[htbp]
    \centering
    \includegraphics[width=0.92\textwidth]{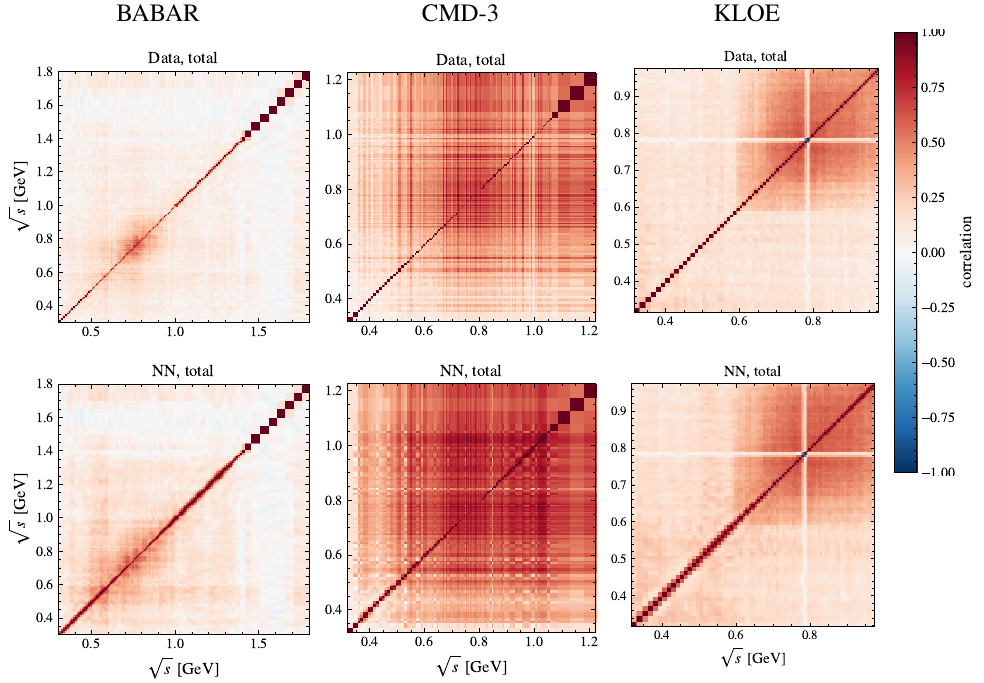}
    \caption{Point-to-point correlation matrices of the total uncertainty of the BABAR (left), CMD-3 (centre) and KLOE (right) measurements at the measured energies. Top: data, from the 1000 data replicas of the total covariance on which the NN replicas are trained. Bottom: single-experiment NN fits, from their 1000 NN replicas.}
    \label{fig:corr_single}
\end{figure*}

Figure~\ref{fig:corr_single} compares the total-uncertainty correlation matrices of the data and of the single-experiment NN fits to BABAR, CMD-3 and KLOE. 
The NN replicas reproduce the main features of the input correlations: the statistical correlations of BABAR in the $\rho$ region, the block structure of its systematic uncertainties, the almost fully correlated systematic component of CMD-3, and the pattern of the KLOE total covariance. 
Two differences are visible. First, neighbouring points are more strongly correlated in the NN than in the data, since a fluctuation of one measurement changes the smooth NN curve over a finite energy range. 
Second, fully correlated components appear slightly decorrelated, with thin stripes of lower correlation. They are caused by the training noise of the individual NN replicas, which is independent of the data replica and therefore reduces the correlation where the systematic fluctuation is small. Neither effect changes the uncertainty of the integrals, which agree with those of the data within 6\% (Table~\ref{tab:single_fit_amu_NN}).

\begin{figure*}[htbp]
 \centering
 \includegraphics[width=1.0\textwidth]{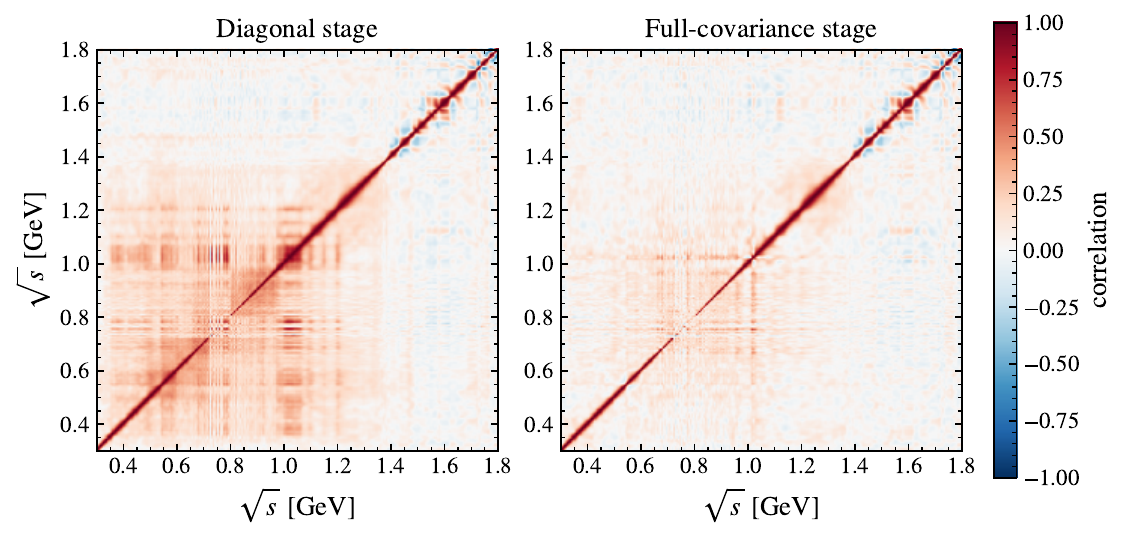}
 \caption{Correlation matrices of the total uncertainty of the global-fit spectrum on the 1\,MeV grid between 0.3 and 1.8\,GeV, from 1000 NN replicas, for the training result after the diagonal-$\chi^2$ stage (left) and after the full-covariance stage (right).}
 \label{fig:global_diag_cov_corr}
\end{figure*}

\begin{figure*}[htbp]
    \centering
    \includegraphics[width=1.0\textwidth]{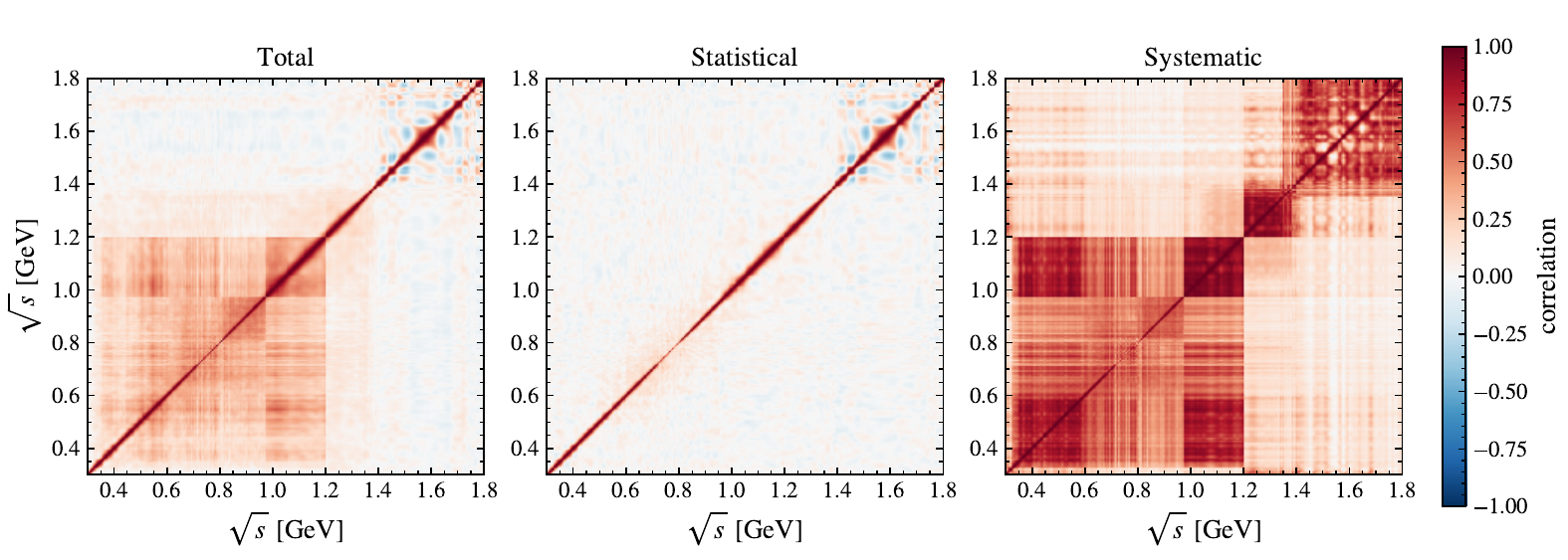}
    \caption{Correlation matrices of the local BLUE combined spectrum in the 1\,MeV-width bins, between 0.3 and 1.8\,GeV, for the total~(left), statistical~(centre) and systematic~(right) uncertainties, evaluated on the basis of the corresponding sets of 1000 NN replicas.
    }
    \label{fig:corr_blue}
\end{figure*}

\begin{figure*}[htbp]
    \centering
    \includegraphics[width=1.0\textwidth]{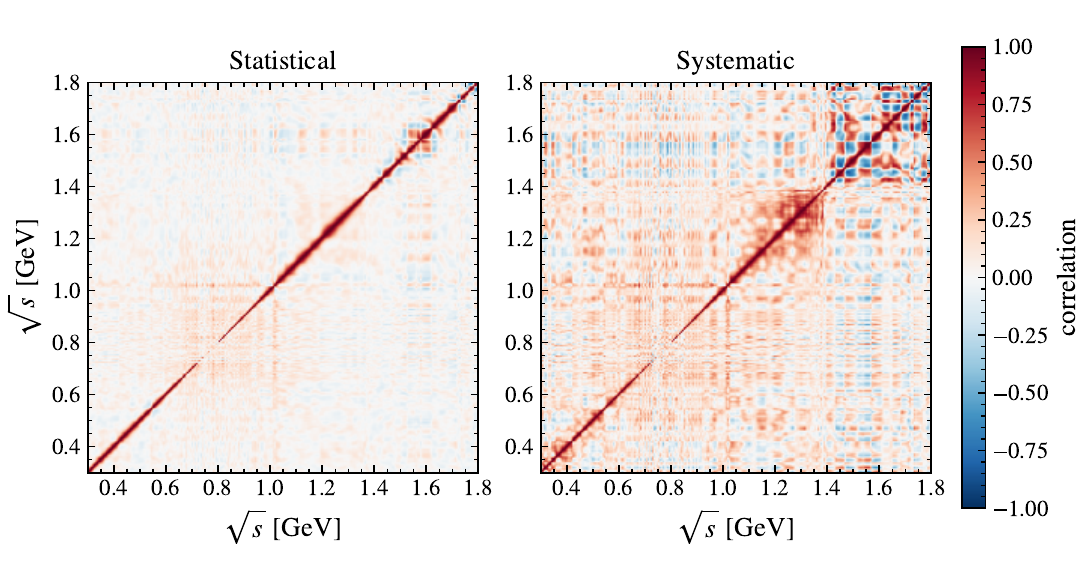}
    \caption{Correlation matrices of the global-fit spectrum on the 1\,MeV grid between 0.3 and 1.8\,GeV, for the statistical (left) and systematic (right) uncertainties, from the 1000 NN replicas trained on the statistical and systematic data replicas. The correlation matrix of the total uncertainty is shown in Fig.~\ref{fig:global_diag_cov_corr} (right).}
    \label{fig:corr_global}
\end{figure*}

Figure~\ref{fig:global_diag_cov_corr} compares the total-uncertainty correlation matrices of the global fit trained up to the diagonal-$\chi^2$ stage and through the full-covariance stage (Section~\ref{sec:global_diag_cov}). 
Figs.~\ref{fig:corr_blue} and~\ref{fig:corr_global} show the correlation matrices of the local BLUE combination and of the global fit respectively.

\section{Single-experiment fits to CMD-3, KLOE and SND20}
\label{app:single_fits}

\begin{figure*}[htbp]
    \centering
    \subfloat[$0.33-1.20$\,GeV.]{\includegraphics[width=0.39\linewidth]{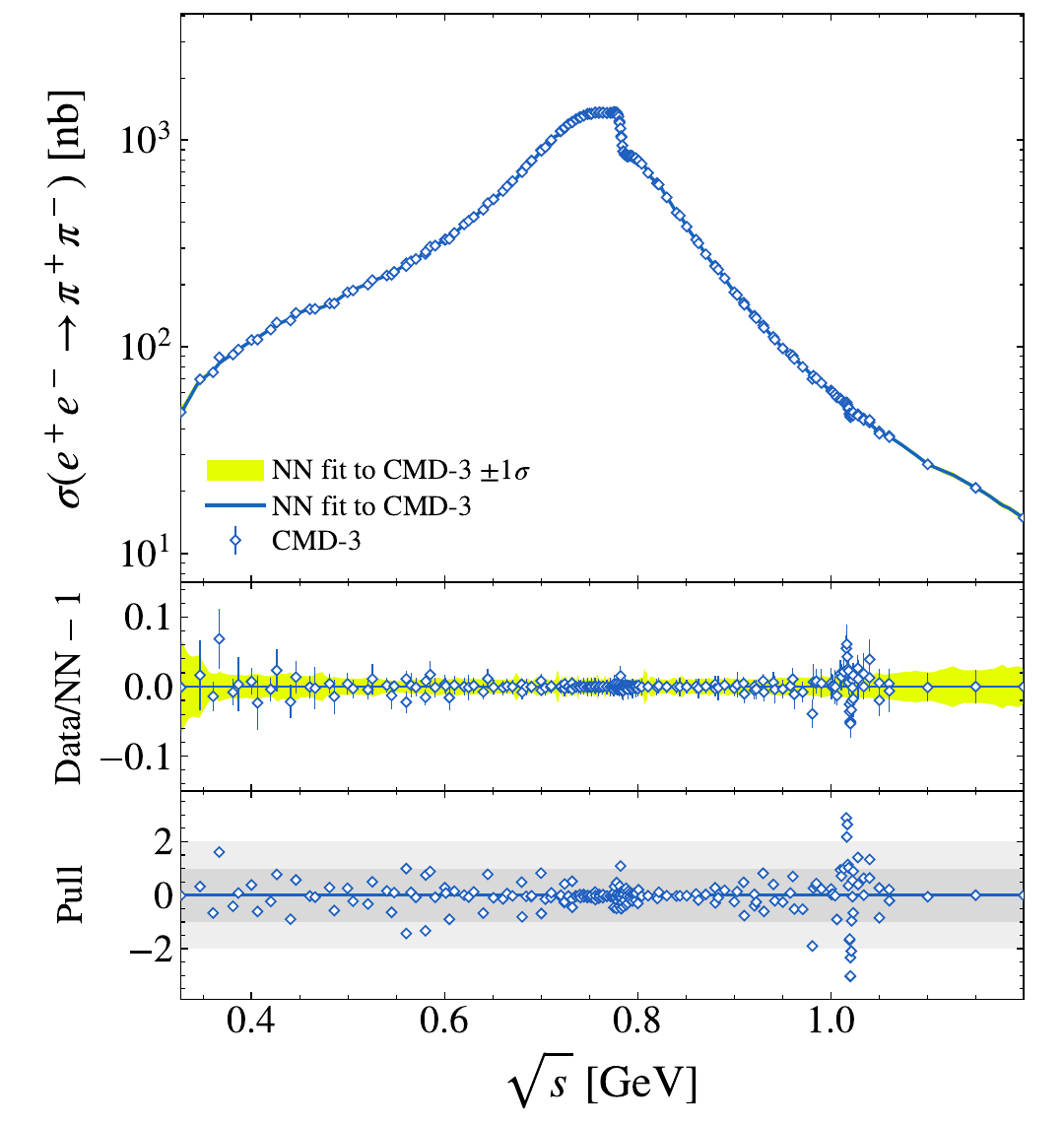}} \\
    \subfloat[$0.33-0.70$\,GeV.]{\includegraphics[width=0.37\linewidth]{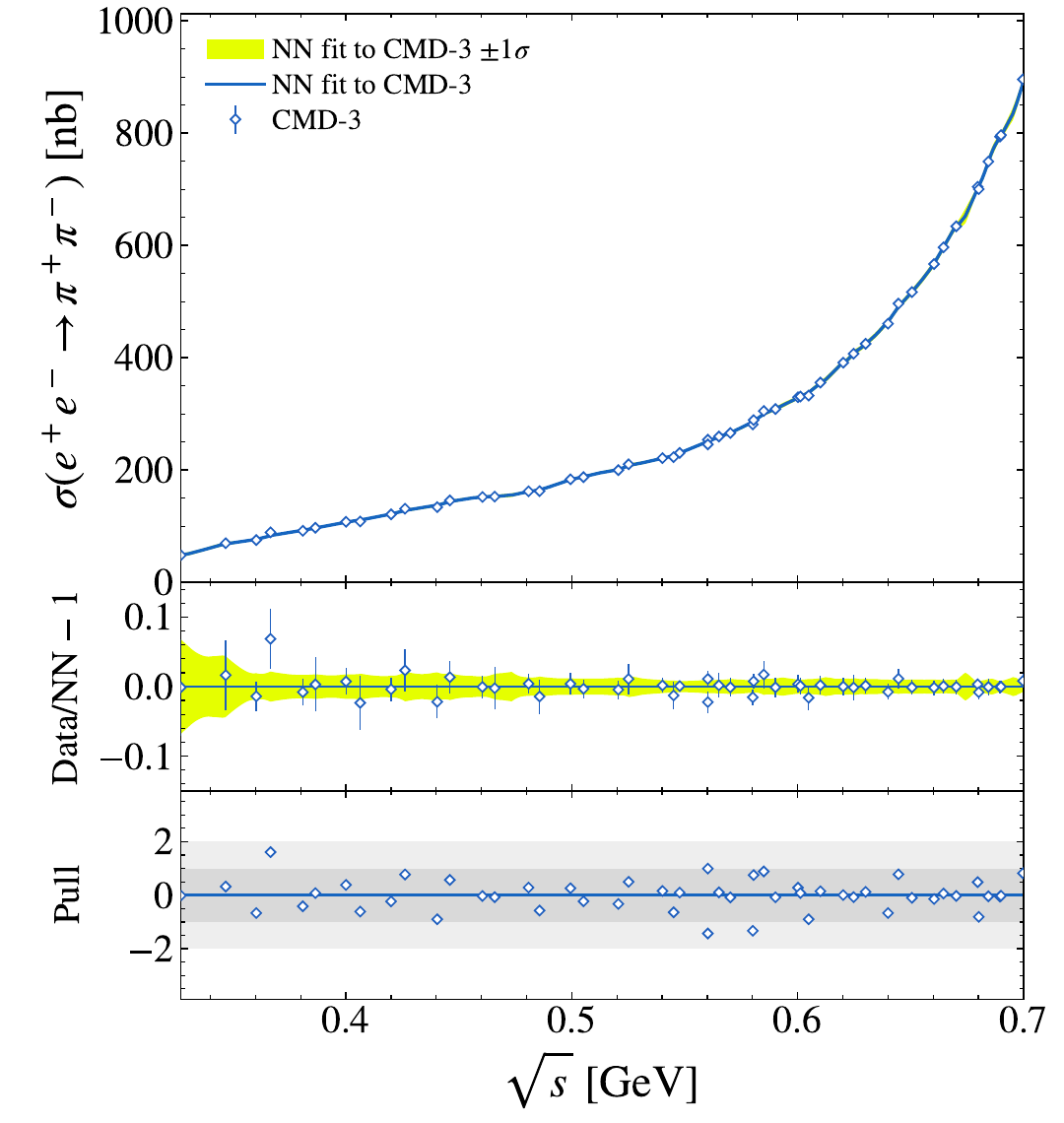}}
    \subfloat[$\rho-\omega$ interference region, $0.70-0.82$\,GeV.]{\includegraphics[width=0.37\linewidth]{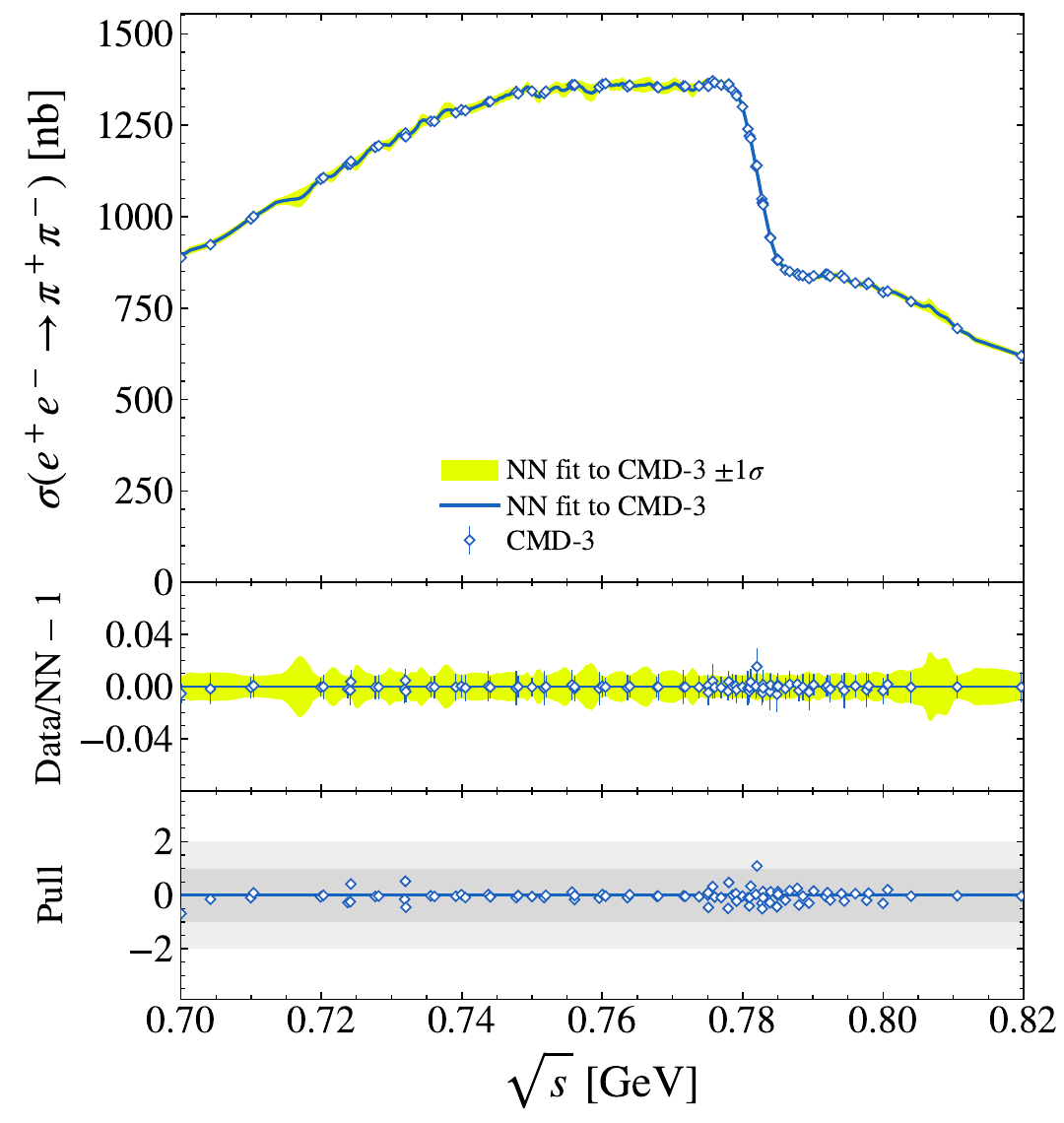}}\\
    \subfloat[$0.82-1.00$\,GeV.]{\includegraphics[width=0.37\linewidth]{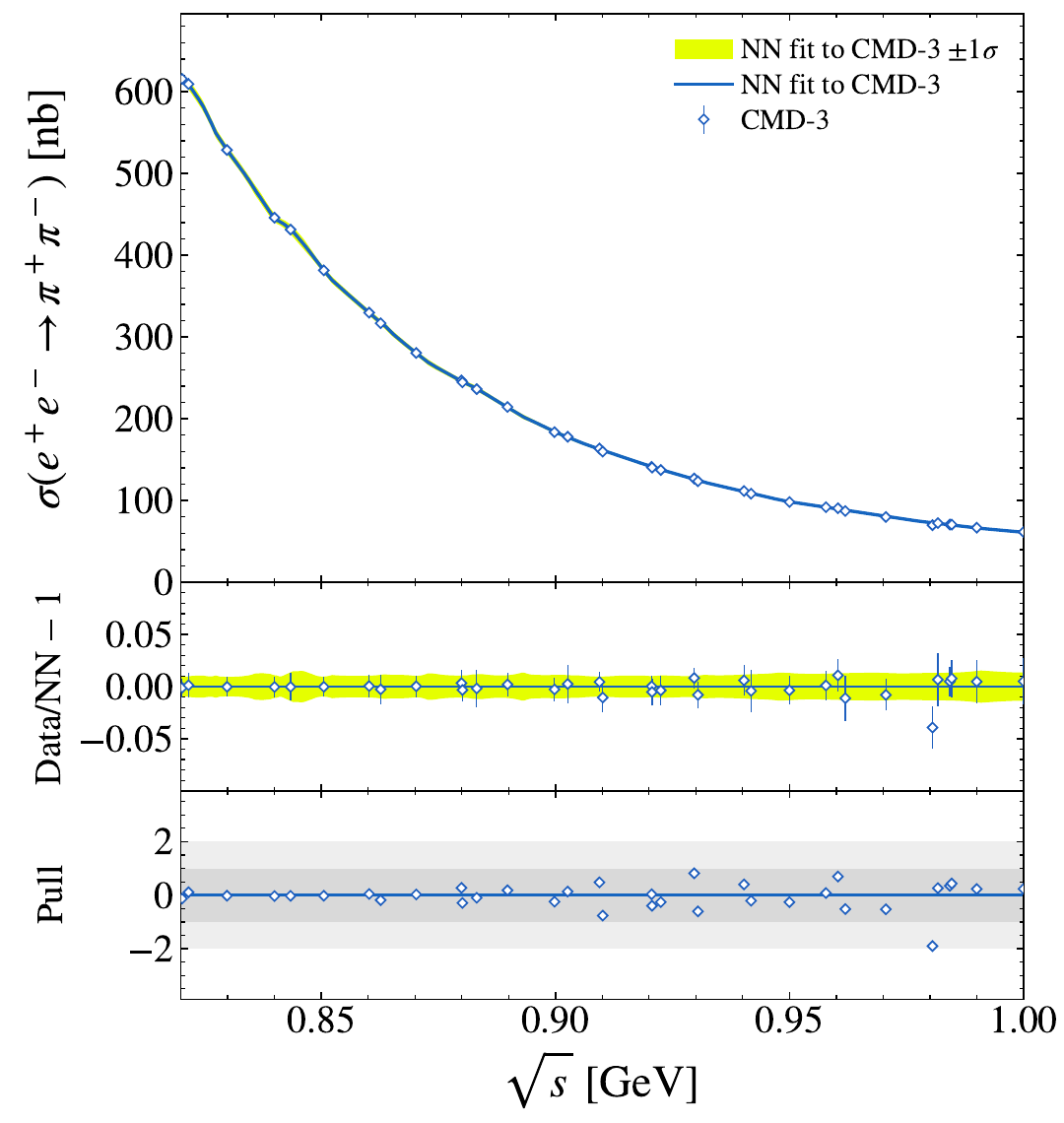}}
    \subfloat[$1.00-1.20$\,GeV.]{\includegraphics[width=0.37\linewidth]{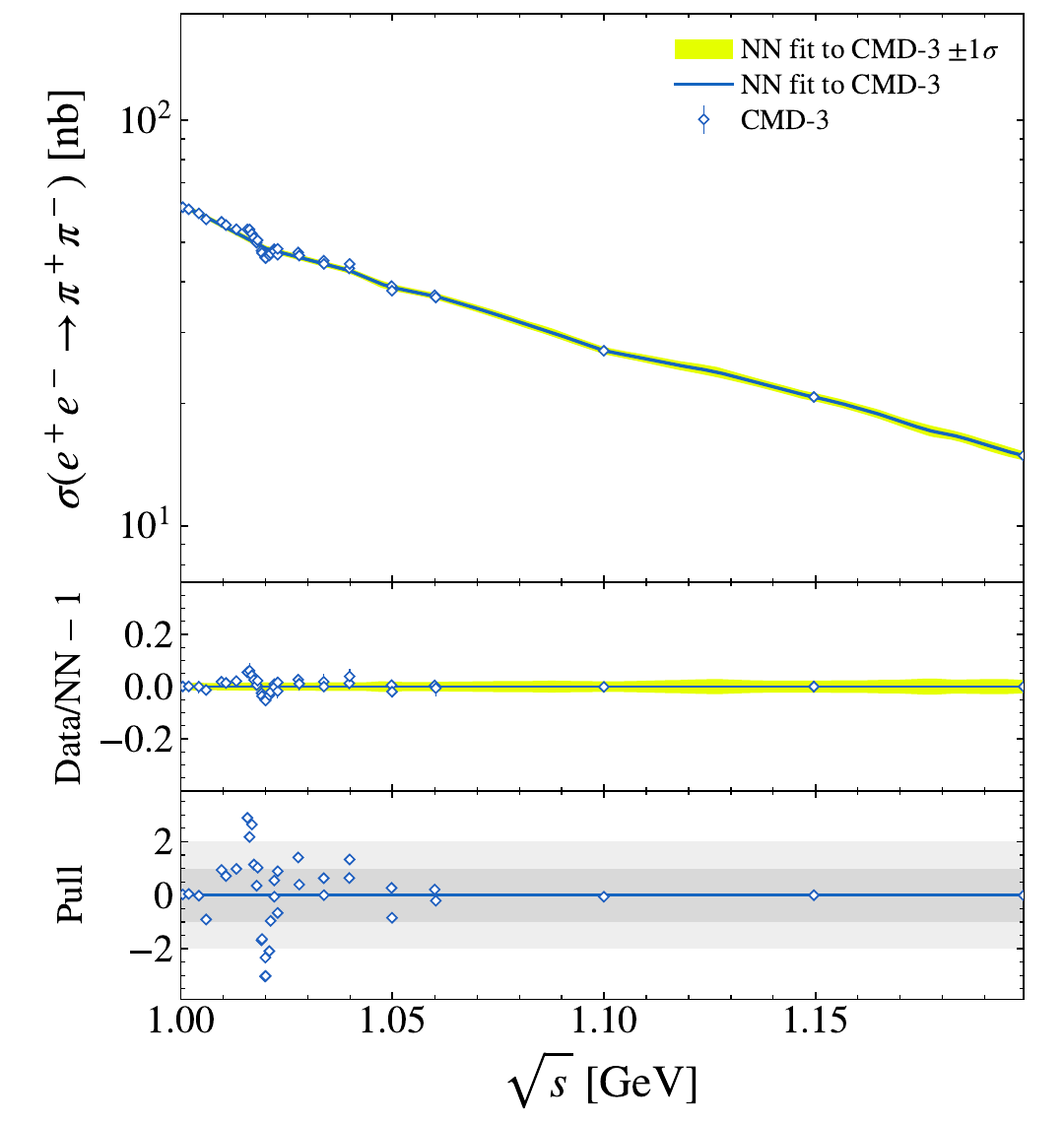}}
    \caption{NN trained on the CMD-3 data. Top panels: measured cross-section, nominal NN (blue line) and its one-standard-deviation NN-replica band (yellow). Middle panels: relative difference between the data and the NN, with the relative NN band. Bottom panels: pull $(\sigma_{\rm data}-\sigma_{\rm NN})/\delta\sigma_{\rm data}$, with the $\pm1$ and $\pm2$ intervals shaded. The error bars are the total diagonal uncertainties of the data.}
    \label{fig:nn_cmd3}
\end{figure*}

\begin{figure*}[htbp]
    \centering
    \subfloat[$0.32-0.97$\,GeV.]{\includegraphics[width=0.39\linewidth]{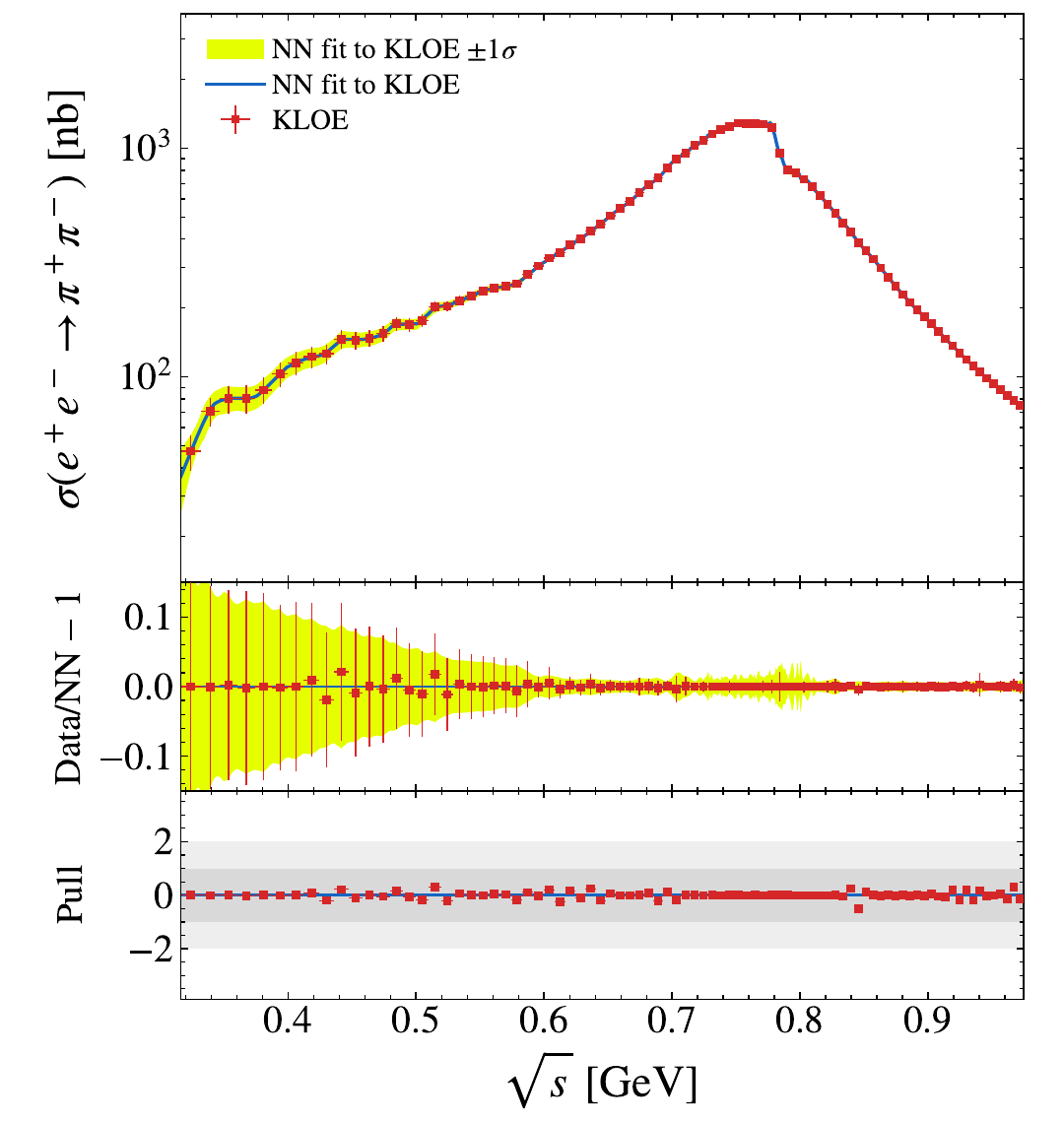}}
    \subfloat[$0.32-0.70$\,GeV.]{\includegraphics[width=0.39\linewidth]{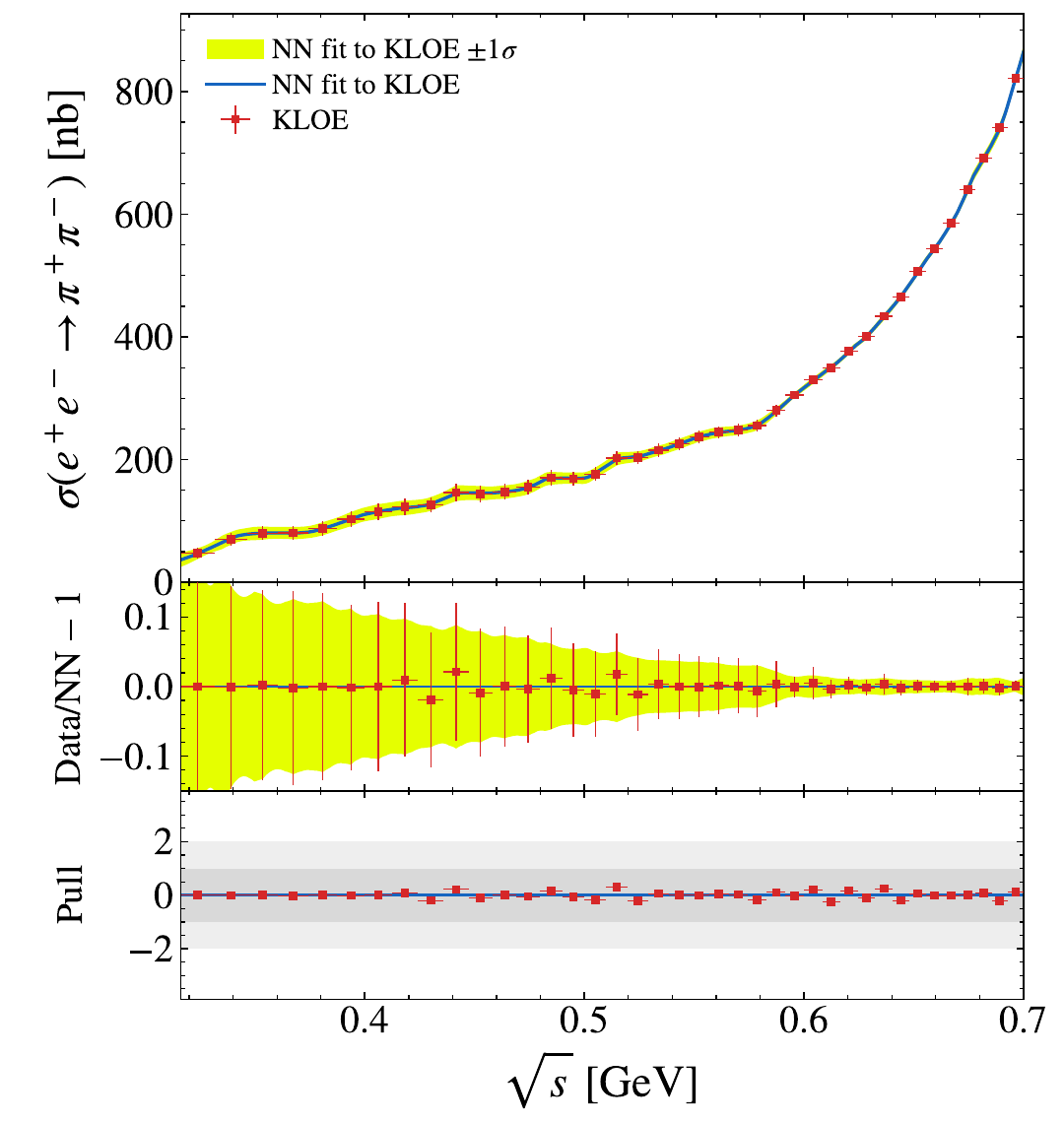}}\\
    \subfloat[$\rho-\omega$ interference region, $0.70-0.82$\,GeV.]{\includegraphics[width=0.39\linewidth]{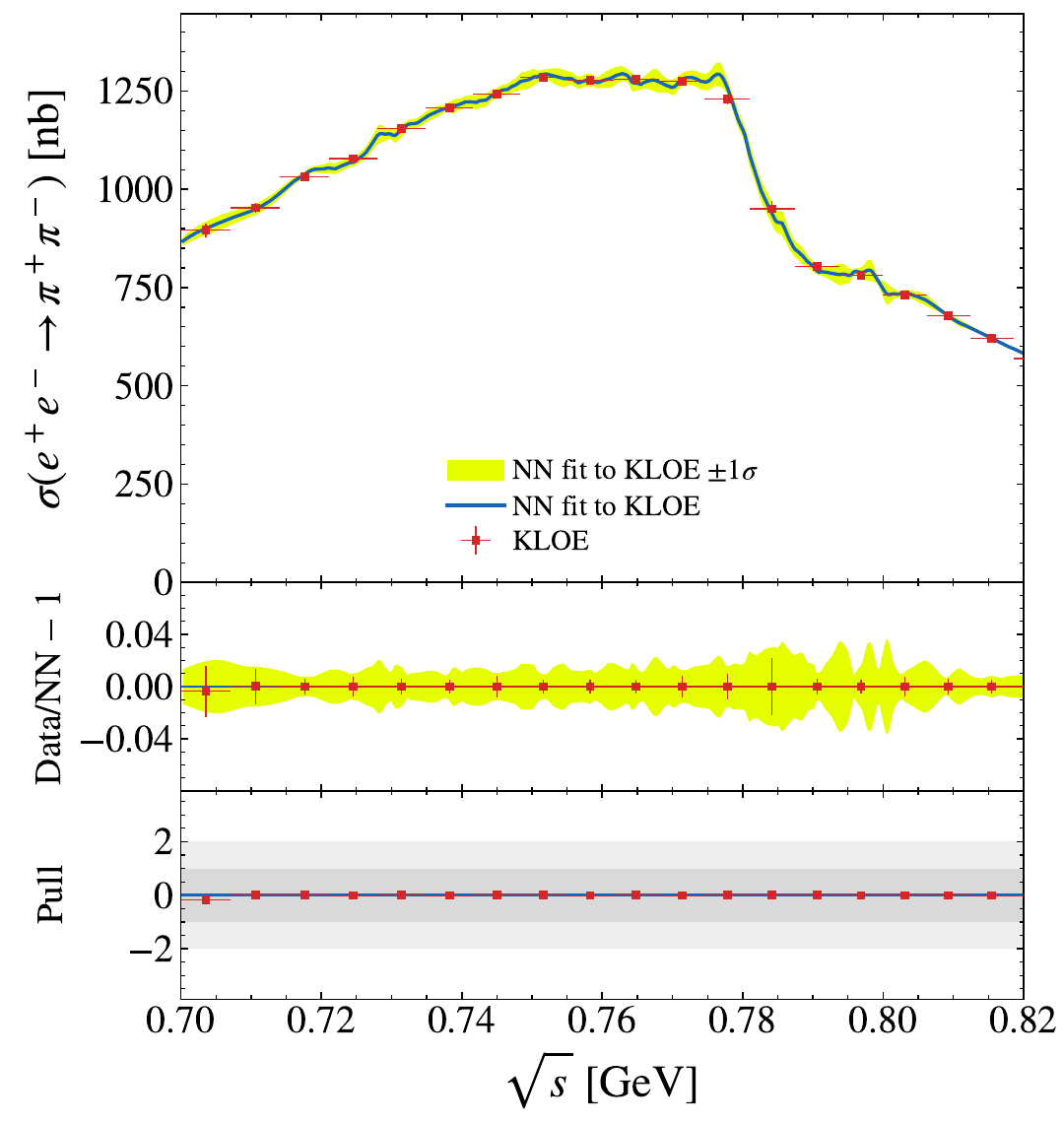}}
    \subfloat[$0.82-0.97$\,GeV.]{\includegraphics[width=0.39\linewidth]{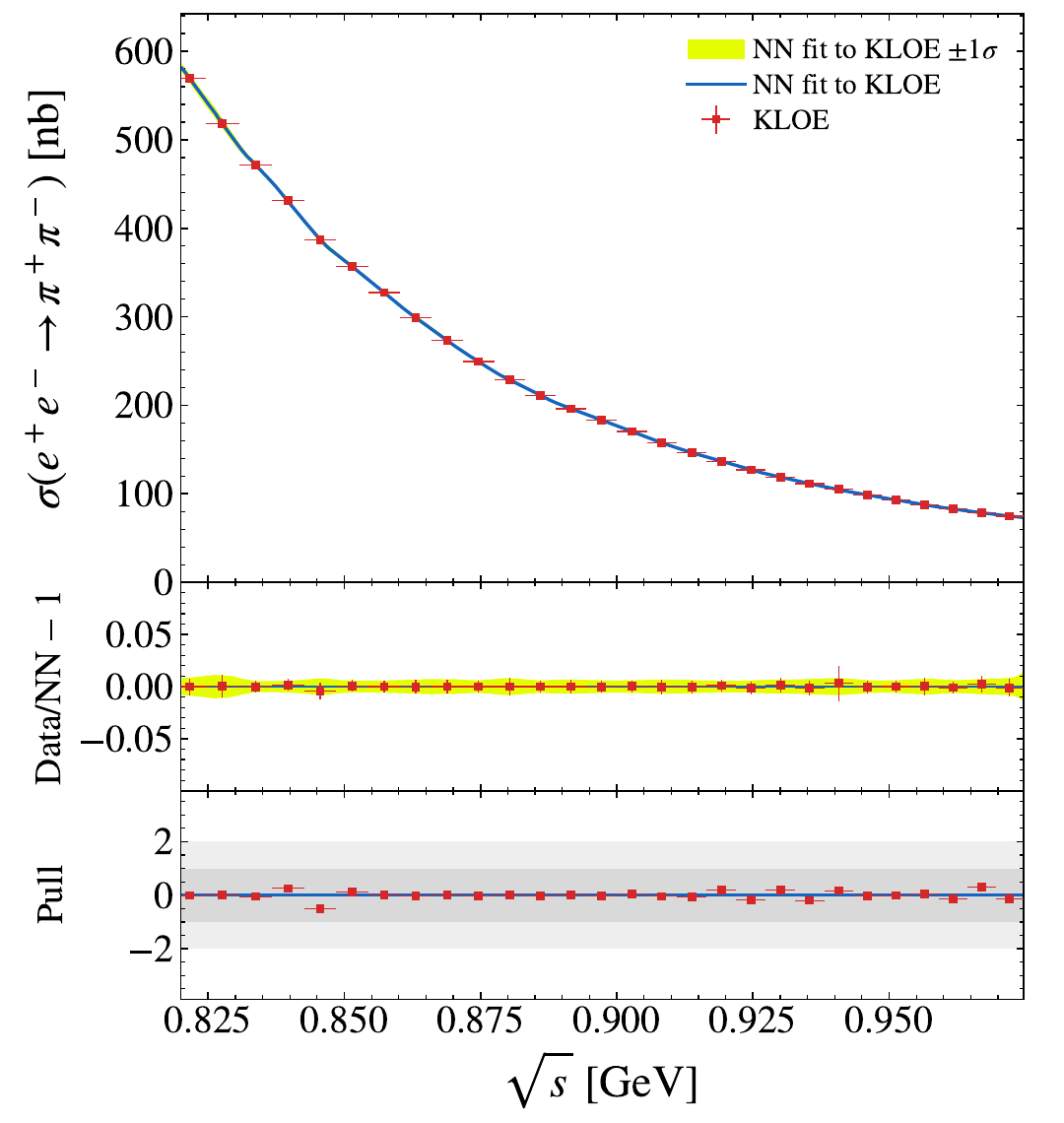}}
    \caption{NN trained on the KLOE data, with the same panels and conventions as in Fig.~\ref{fig:nn_cmd3}. The binned measurements are compared with the bin-averaged NN.}
    \label{fig:nn_kloe}
\end{figure*}

\begin{figure*}[htbp]
    \centering
    \subfloat[$0.53-0.88$\,GeV.]{\includegraphics[width=0.39\linewidth]{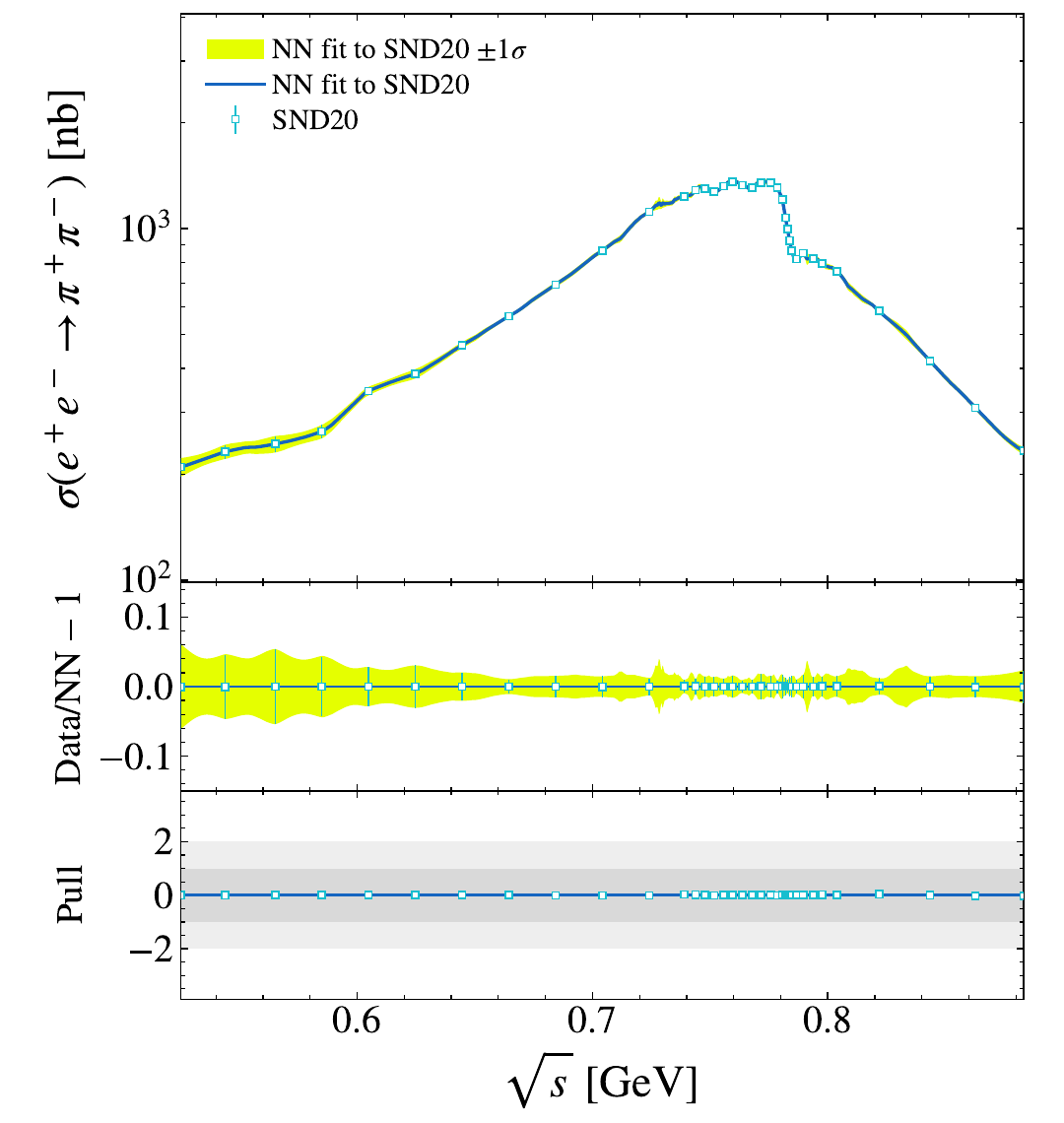}} \\
    \subfloat[$0.53-0.70$\,GeV.]{\includegraphics[width=0.39\linewidth]{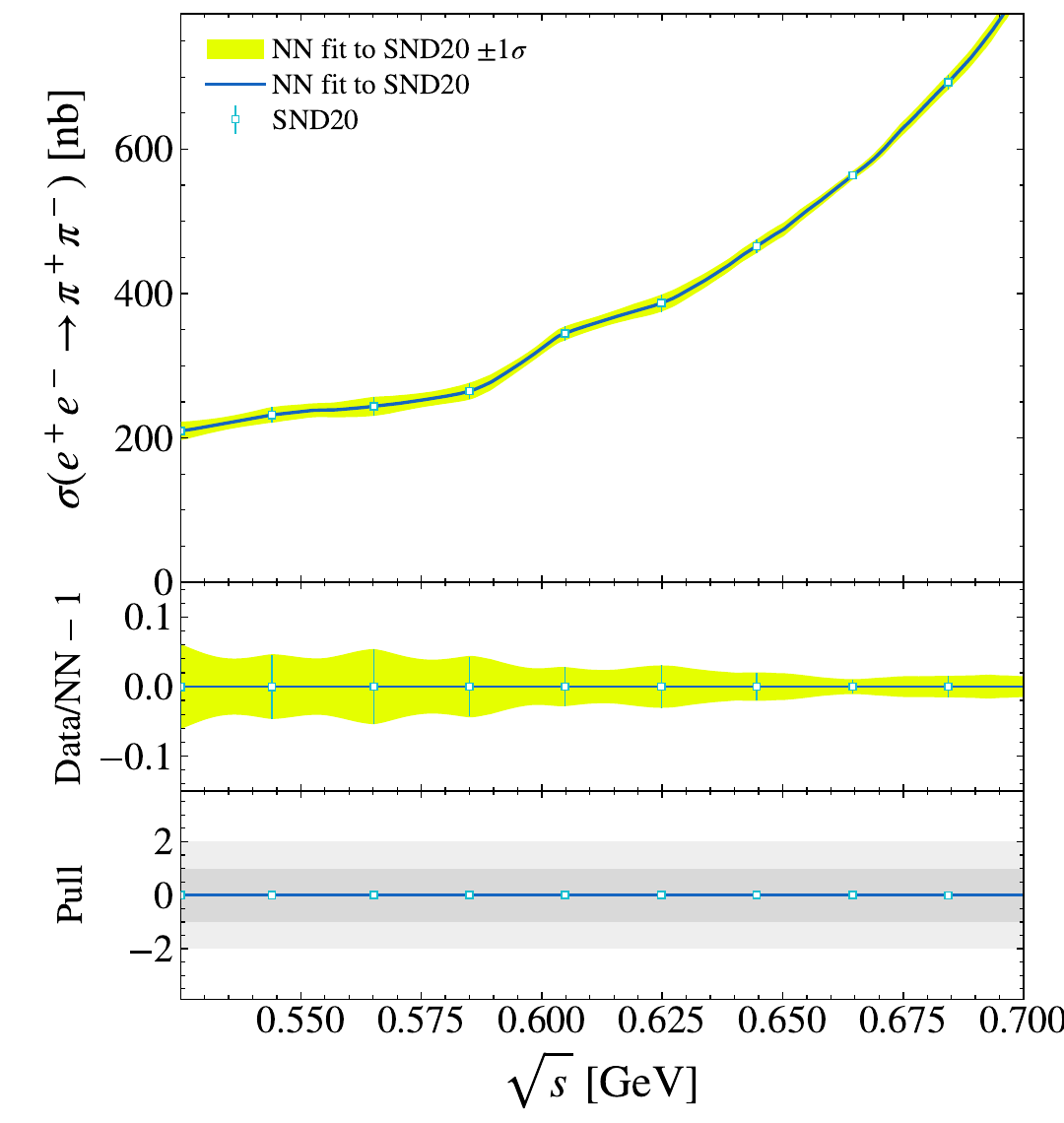}}
    \subfloat[$\rho-\omega$ interference region, $0.70-0.82$\,GeV.]{\includegraphics[width=0.39\linewidth]{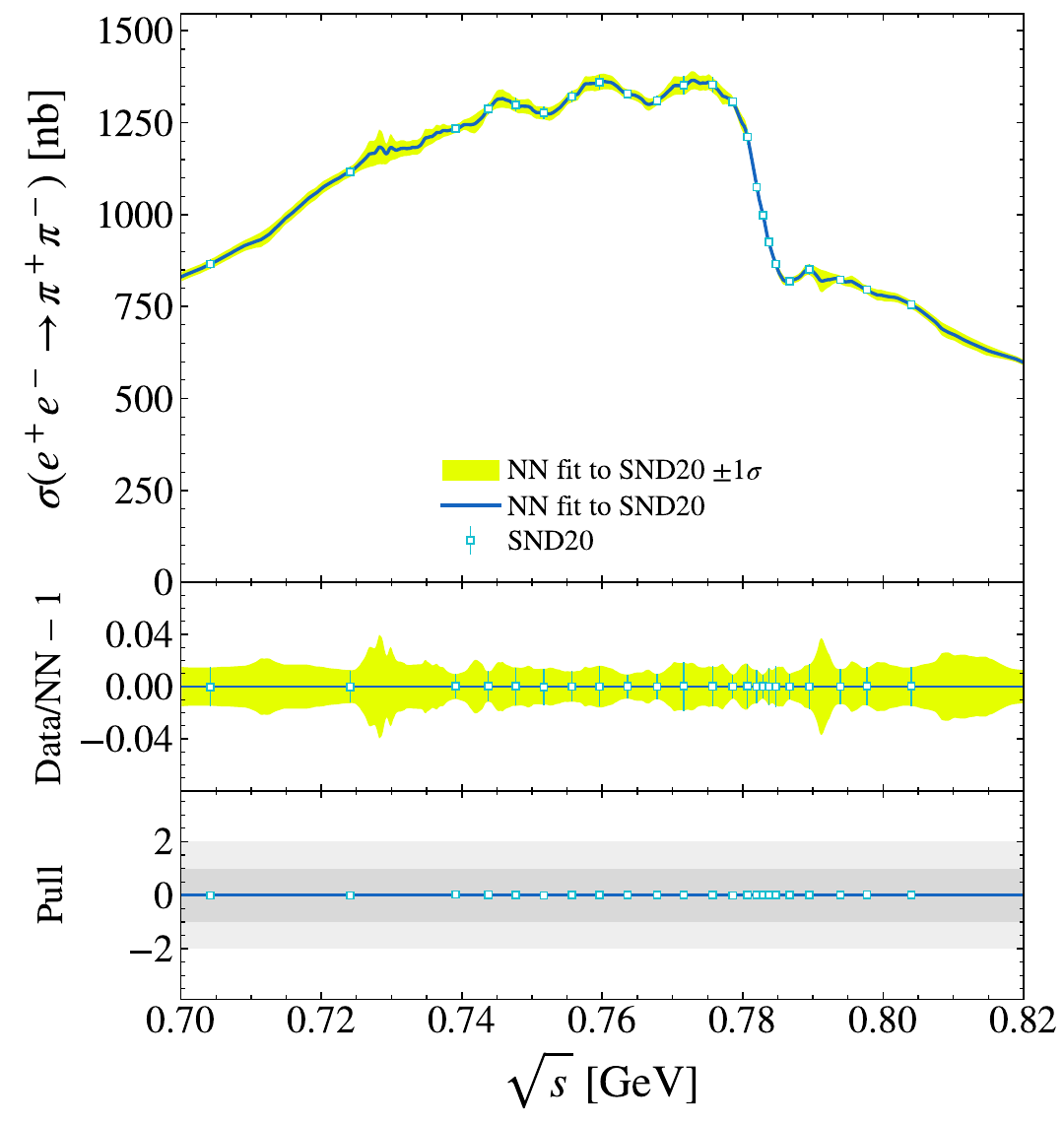}}
    \caption{NN trained on the SND20 data, with the same panels and conventions as in Fig.~\ref{fig:nn_cmd3}.}
    \label{fig:nn_snd20}
\end{figure*}

Figures~\ref{fig:nn_cmd3}, \ref{fig:nn_kloe} and~\ref{fig:nn_snd20} show the single-experiment fits to the CMD-3 scan, to the binned KLOE measurements and to the SND20 scan, with the same panels and conventions as the BABAR fit of Fig.~\ref{fig:nn_babar}. 
Each panel is restricted to the energy range covered by the measurement. 
As for BABAR, the NN follows the data within their uncertainties over the whole range, including the $\rho-\omega$ interference region; the corresponding integrals are compared with the data in Table~\ref{tab:single_fit_amu_NN}.

\clearpage

\bibliographystyle{spphys}
\bibliography{EPJC}

\end{document}